\documentclass{aa}  

\usepackage{graphicx}
\usepackage{txfonts}
\usepackage{natbib}
\usepackage{hyperref}
\usepackage{booktabs}
\usepackage{mathtools}
\usepackage{multirow}

\newcommand\gaia{\text{\textit{Gaia}}\xspace}

\makeatletter
\renewcommand*\aa@pageof{, page \thepage{} of \pageref*{LastPage}}
\makeatother

\newcommand{\orcit}[1]{\protect\href{https://orcid.org/#1}{\protect\includegraphics[width=8pt]{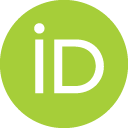}}}

\makeatletter
\renewcommand*\maketitle{%
  \thispagestyle{firstpage}
\begingroup
    \if@wideboxfn
    \setlength\bibindent{1.4\parindent}
    \else
    \setlength\bibindent{\parindent}
    \fi
    \renewcommand*\thefootnote{\@fnsymbol\c@footnote}%
    \renewcommand\@makefntext[1]{%
    \ifaa@longfn\hsize\textwidth\fi
    \noindent
    \hb@xt@\bibindent{\hss\@makefnmark\enspace}##1}
  \ifaa@twocolumn
  \begingroup
    \begin{aa@strip}
          \aa@maketitle
    \end{aa@strip}
    \@thanks            
  \endgroup
  \else
    \begingroup
      \let\thanks\footnote
      \aa@maketitle
    \endgroup
  \fi
\endgroup
  \setcounter{footnote}{0}%
}
\makeatother

\begin{document}

\title{\gaia Data Release 4:}
\subtitle{Asteroid families as seen by \gaia}

\author{
{\it Gaia} Collaboration
\and F.~Spoto\orcit{0000-0001-7319-5847}\inst{\ref{inst:0001}}
\and M.~Galinier\orcit{0000-0001-7920-0133}\inst{\ref{inst:0002}}
\and L.~Galluccio\orcit{0000-0002-8541-0476}\inst{\ref{inst:0003},\ref{inst:0004}}
\and A.~Cellino\orcit{0000-0002-6645-334X}\inst{\ref{inst:0005}}
\and M.~Delbo\orcit{0000-0002-8963-2404}\inst{\ref{inst:0003}}
\and P.~Tanga\orcit{0000-0002-2718-997X}\inst{\ref{inst:0003},\ref{inst:0006}}
\and F.~Mignard\orcit{0000-0002-9525-6505}\inst{\ref{inst:0003}}
\and T.~Pauwels\inst{\ref{inst:0007}}
\and F.~De Angeli\orcit{0000-0003-1879-0488}\inst{\ref{inst:0008}}
\and B.~Carry\orcit{0000-0001-5242-3089}\inst{\ref{inst:0003}}
\and A.~Barbieri\orcit{0009-0004-8303-0076}\inst{\ref{inst:0009},\ref{inst:0010},\ref{inst:0011}}
\and J.~Berthier\orcit{0000-0003-1846-6485}\inst{\ref{inst:0012}}
\and P.~David\inst{\ref{inst:0012}}
\and A.~Dell'Oro\orcit{0000-0003-1561-9685}\inst{\ref{inst:0006}}
\and C.~Fouron\inst{\ref{inst:0013}}
\and M.~Granvik\orcit{0000-0002-5624-1888}\inst{\ref{inst:0014},\ref{inst:0015}}
\and D.~Hestroffer\orcit{0000-0003-0472-9459}\inst{\ref{inst:0012}}
\and S.A.~Klioner\orcit{0000-0003-4682-7831}\inst{\ref{inst:0016}}
\and V.~Lainey\orcit{0000-0003-1618-4281}\inst{\ref{inst:0012}}
\and L.~Liberato\orcit{0000-0003-3433-6269}\inst{\ref{inst:0003}}
\and Z.~Liu\orcit{0009-0004-6815-5794}\inst{\ref{inst:0012}}
\and K.~Muinonen\orcit{0000-0001-8058-2642}\inst{\ref{inst:0014},\ref{inst:0017}}
\and C.~Ordenovic\inst{\ref{inst:0003}}
\and I.~Oreshina-Slezak\inst{\ref{inst:0003}}
\and A.~Polidoro\inst{\ref{inst:0018}}
\and W.~Roux\orcit{0000-0002-7816-1950}\inst{\ref{inst:0019}}
\and L.~Siltala\orcit{0000-0002-6938-794X}\inst{\ref{inst:0014},\ref{inst:0020}}
\and W.~Thuillot\orcit{0000-0002-5203-6932}\inst{\ref{inst:0012}}
\and A.G.A.~Brown\orcit{0000-0002-7419-9679}\inst{\ref{inst:0021}}
\and A.~Vallenari\orcit{0000-0003-0014-519X}\inst{\ref{inst:0010}}
\and J.~Sahlmann\orcit{0000-0001-9525-3673}\inst{\ref{inst:0022}}
\and J.H.J.~de Bruijne\orcit{0000-0001-6459-8599}\inst{\ref{inst:0023}}
\and T.~Prusti\orcit{0000-0003-3120-7867}\inst{\ref{inst:0024},\ref{inst:0023}}
\and F.~Arenou\orcit{0000-0003-2837-3899}\inst{\ref{inst:0025},\ref{inst:0026}}
\and C.~Babusiaux\orcit{0000-0002-7631-348X}\inst{\ref{inst:0027}}
\and J.~Bakker\inst{\ref{inst:0022}}
\and A.~Barbier\orcit{0009-0004-0983-931X}\inst{\ref{inst:0019}}
\and M.~Biermann\orcit{0000-0002-5791-9056}\inst{\ref{inst:0028}}
\and O.L.~Creevey\orcit{0000-0003-1853-6631}\inst{\ref{inst:0003}}
\and C.~Ducourant\orcit{0000-0003-4843-8979}\inst{\ref{inst:0029}}
\and D.W.~Evans\orcit{0000-0002-6685-5998}\inst{\ref{inst:0008}}
\and L.~Eyer\orcit{0000-0002-0182-8040}\inst{\ref{inst:0011}}
\and C.~Jordi\orcit{0000-0001-5495-9602}\inst{\ref{inst:0030},\ref{inst:0031},\ref{inst:0032}}
\and U.~Lammers\orcit{0000-0001-8309-3801}\inst{\ref{inst:0022}}
\and L.~Lindegren\orcit{0000-0002-5443-3026}\inst{\ref{inst:0033}}
\and X.~Luri\orcit{0000-0001-5428-9397}\inst{\ref{inst:0030},\ref{inst:0034},\ref{inst:0031}}
\and S.~Randich\orcit{0000-0003-2438-0899}\inst{\ref{inst:0006}}
\and P.~Sartoretti\orcit{0000-0002-6574-7565}\inst{\ref{inst:0025},\ref{inst:0026}}
\and R.~Smiljanic\orcit{0000-0003-0942-7855}\inst{\ref{inst:0035}}
\and D.~Teyssier\orcit{0000-0002-6261-5292}\inst{\ref{inst:0022},\ref{inst:0036}}
\and N.A.~Walton\orcit{0000-0003-3983-8778}\inst{\ref{inst:0008}}
\and C.~Aerts\orcit{0000-0003-1822-7126}\inst{\ref{inst:0037},\ref{inst:0038},\ref{inst:0039}}
\and C.A.L.~Bailer-Jones\inst{\ref{inst:0039}}
\and U.~Bastian\orcit{0000-0002-8667-1715}\inst{\ref{inst:0028}}
\and M.~Cropper\orcit{0000-0003-4571-9468}\inst{\ref{inst:0040}}
\and R.~Drimmel\orcit{0000-0002-1777-5502}\inst{\ref{inst:0005}}
\and A.~Hutton\inst{\ref{inst:0022}}
\and F.~Jansen\inst{\ref{inst:0041}}
\and D.~Katz\orcit{0000-0001-7986-3164}\inst{\ref{inst:0026}}
\and C.~Nicolas\inst{\ref{inst:0019}}
\and C.~Soubiran\orcit{0000-0003-3304-8134}\inst{\ref{inst:0029}}
\and F.~Th\'{e}venin\orcit{0000-0002-5032-2476}\inst{\ref{inst:0003}}
\and F.~van Leeuwen\orcit{0000-0003-1781-4441}\inst{\ref{inst:0008}}
\and R.~Andrae\orcit{0000-0001-8006-6365}\inst{\ref{inst:0039},\ref{inst:0042}}
\and M.~Audard\orcit{0000-0003-4721-034X}\inst{\ref{inst:0011}}
\and R.~Blomme\orcit{0000-0002-2526-346X}\inst{\ref{inst:0007}}
\and J.~Casta\~{n}eda\orcit{0000-0001-7820-946X}\inst{\ref{inst:0043},\ref{inst:0030},\ref{inst:0031}}
\and C.~Fabricius\orcit{0000-0003-2639-1372}\inst{\ref{inst:0031},\ref{inst:0030},\ref{inst:0034}}
\and M.~Fouesneau\orcit{0000-0001-9256-5516}\inst{\ref{inst:0039}}
\and Y.~Fr\'{e}mat\orcit{0000-0002-4645-6017}\inst{\ref{inst:0007}}
\and A.~Guerrier\orcit{0009-0009-8218-5670}\inst{\ref{inst:0019}}
\and U.~Heiter\orcit{0000-0001-6825-1066}\inst{\ref{inst:0044}}
\and E.~Masana\orcit{0000-0002-4819-329X}\inst{\ref{inst:0031},\ref{inst:0030},\ref{inst:0034}}
\and R.~Messineo\inst{\ref{inst:0045}}
\and K.~Nienartowicz\orcit{0000-0001-5415-0547}\inst{\ref{inst:0046},\ref{inst:0047}}
\and F.~Pailler\orcit{0000-0002-4834-481X}\inst{\ref{inst:0019}}
\and P.~Panuzzo\orcit{0000-0002-0016-8271}\inst{\ref{inst:0025},\ref{inst:0026}}
\and G.M.~Seabroke\orcit{0000-0003-4072-9536}\inst{\ref{inst:0040}}
\and R.~Sordo\orcit{0000-0003-4979-0659}\inst{\ref{inst:0010}}
\and G.~Gracia-Abril\orcit{0009-0002-3537-2982}\inst{\ref{inst:0048},\ref{inst:0028}}
\and A.~Mora\inst{\ref{inst:0036}}
\and J.~Portell\orcit{0000-0002-8886-8925}\inst{\ref{inst:0043},\ref{inst:0030},\ref{inst:0031}}
\and M.~Altmann\orcit{0000-0002-0530-0913}\inst{\ref{inst:0028},\ref{inst:0012}}
\and K.~Benson\inst{\ref{inst:0040}}
\and P.W.~Burgess\orcit{0009-0002-6668-4559}\inst{\ref{inst:0008}}
\and D.~Busonero\orcit{0000-0002-3903-7076}\inst{\ref{inst:0005}}
\and G.~Busso\orcit{0000-0003-0937-9849}\inst{\ref{inst:0008}}
\and H.~C\'{a}novas\orcit{0000-0001-7668-8022}\inst{\ref{inst:0036}}
\and J.M.~Carrasco\orcit{0000-0002-3029-5853}\inst{\ref{inst:0034},\ref{inst:0030},\ref{inst:0031}}
\and N.~Cheek\inst{\ref{inst:0049}}
\and G.~Clementini\orcit{0000-0001-9206-9723}\inst{\ref{inst:0050}}
\and Y.~Damerdji\orcit{0000-0002-3107-4024}\inst{\ref{inst:0051},\ref{inst:0052},\ref{inst:0053}}
\and M.~Davidson\orcit{0000-0001-9271-4411}\inst{\ref{inst:0054}}
\and P.~de Teodoro\inst{\ref{inst:0022}}
\and L.~Delchambre\orcit{0000-0003-2559-408X}\inst{\ref{inst:0052}}
\and E.~Fraile Garcia\orcit{0000-0001-7742-9663}\inst{\ref{inst:0055}}
\and D.~Garabato\orcit{0000-0002-7133-6623}\inst{\ref{inst:0056},\ref{inst:0057}}
\and P.~Garc\'{i}a-Lario\orcit{0000-0003-4039-8212}\inst{\ref{inst:0022}}
\and N.~Garralda Torres\inst{\ref{inst:0058}}
\and P.~Gavras\orcit{0000-0002-4383-4836}\inst{\ref{inst:0055}}
\and R.~Haigron\inst{\ref{inst:0025},\ref{inst:0026}}
\and N.C.~Hambly\orcit{0000-0002-9901-9064}\inst{\ref{inst:0054}}
\and D.L.~Harrison\orcit{0000-0001-8687-6588}\inst{\ref{inst:0008}}
\and D.~Hatzidimitriou\orcit{0000-0002-5415-0464}\inst{\ref{inst:0059}}
\and J.~Hern\'{a}ndez\orcit{0000-0002-0361-4994}\inst{\ref{inst:0022}}
\and S.T.~Hodgkin\orcit{0000-0002-5470-3962}\inst{\ref{inst:0008}}
\and B.~Holl\orcit{0000-0001-6220-3266}\inst{\ref{inst:0011},\ref{inst:0047}}
\and S.~Jamal\orcit{0000-0002-3929-6668}\inst{\ref{inst:0039}}
\and G.~Jevardat de Fombelle\orcit{0000-0001-6166-8221}\inst{\ref{inst:0011}}
\and S.~Jordan\orcit{0000-0001-6316-6831}\inst{\ref{inst:0028}}
\and A.~Krone-Martins\orcit{0000-0002-2308-6623}\inst{\ref{inst:0060},\ref{inst:0061}}
\and A.C.~Lanzafame\orcit{0000-0002-2697-3607}\inst{\ref{inst:0062},\ref{inst:0063}}
\and A.~Lobel\orcit{0000-0001-5030-019X}\inst{\ref{inst:0007}}
\and W.~L\"{o}ffler\orcit{0009-0003-1319-5601}\inst{\ref{inst:0028}}
\and A.~Lorca\orcit{0000-0002-7985-250X}\inst{\ref{inst:0064}}
\and O.~Marchal\orcit{0000-0001-7461-8928}\inst{\ref{inst:0065}}
\and P.M.~Marrese\orcit{0000-0002-8162-3810}\inst{\ref{inst:0004},\ref{inst:0066}}
\and A.~Moitinho\orcit{0000-0003-0822-5995}\inst{\ref{inst:0067},\ref{inst:0068}}
\and P.~Montegriffo\orcit{0000-0001-5013-5948}\inst{\ref{inst:0050}}
\and M.~Nu\~{n}ez Campos\inst{\ref{inst:0064}}
\and P.~Osborne\orcit{0000-0003-4482-3538}\inst{\ref{inst:0008}}
\and E.~Pancino\orcit{0000-0003-0788-5879}\inst{\ref{inst:0006}}
\and A.~Recio-Blanco\orcit{0000-0002-6550-7377}\inst{\ref{inst:0003}}
\and M.~Riello\orcit{0000-0002-3134-0935}\inst{\ref{inst:0008}}
\and A.C.~Robin\orcit{0000-0001-8654-9499}\inst{\ref{inst:0069}}
\and T.~Roegiers\orcit{0000-0002-1231-4440}\inst{\ref{inst:0070}}
\and L.M.~Sarro\orcit{0000-0002-5622-5191}\inst{\ref{inst:0071}}
\and C.~Siopis\orcit{0000-0002-6267-2924}\inst{\ref{inst:0072},\ref{inst:0073}}
\and M.~Smith\inst{\ref{inst:0040}}
\and A.~Sozzetti\orcit{0000-0002-7504-365X}\inst{\ref{inst:0005}}
\and E.~Utrilla\inst{\ref{inst:0074}}
\and K.~Weingrill\orcit{0000-0002-8163-2493}\inst{\ref{inst:0075}}
\and H.~Zhao\orcit{0000-0003-2645-6869}\inst{\ref{inst:0076}}
\and U.~Abbas\orcit{0000-0002-5076-766X}\inst{\ref{inst:0005}}
\and P.~\'{A}brah\'{a}m\orcit{0000-0001-6015-646X}\inst{\ref{inst:0077},\ref{inst:0078}}
\and A.~Abreu Aramburu\orcit{0000-0003-3959-0856}\inst{\ref{inst:0079}}
\and S.~Ahmed\orcit{0000-0001-8304-5586}\inst{\ref{inst:0008}}
\and V.S.~Akhmetov\orcit{0000-0001-8824-9385}\inst{\ref{inst:0005},\ref{inst:0080},\ref{inst:0081}}
\and B.~Alessi\orcit{0000-0003-3900-0254}\inst{\ref{inst:0067}}
\and D.~Almeida\orcit{0009-0007-7230-1434}\inst{\ref{inst:0067},\ref{inst:0068},\ref{inst:0082}}
\and G.~Altavilla\orcit{0000-0002-9934-1352}\inst{\ref{inst:0004},\ref{inst:0066}}
\and M.A.~\'{A}lvarez\orcit{0000-0002-6786-2620}\inst{\ref{inst:0056},\ref{inst:0057}}
\and R.I.~Anderson\orcit{0000-0001-8089-4419}\inst{\ref{inst:0083}}
\and E.~Anglada Varela\orcit{0000-0001-7563-0689}\inst{\ref{inst:0064}}
\and T.~Antoja\orcit{0000-0003-2595-5148}\inst{\ref{inst:0030},\ref{inst:0034},\ref{inst:0031}}
\and S.~Baig\orcit{0009-0004-8992-680X}\inst{\ref{inst:0084}}
\and D.~Baines\orcit{0000-0002-6923-3756}\inst{\ref{inst:0022}}
\and S.G.~Baker\orcit{0000-0002-6436-1257}\inst{\ref{inst:0040}}
\and L.~Balaguer-N\'{u}\~{n}ez\orcit{0000-0001-9789-7069}\inst{\ref{inst:0031},\ref{inst:0030},\ref{inst:0034}}
\and Z.~Balog\orcit{0000-0003-1748-2926}\inst{\ref{inst:0028}}
\and C.~Barache\inst{\ref{inst:0012}}
\and M.A.~Barstow\orcit{0000-0002-7116-3259}\inst{\ref{inst:0085}}
\and S.~Bartolom\'{e}\orcit{0000-0002-6290-6030}\inst{\ref{inst:0043},\ref{inst:0030},\ref{inst:0031}}
\and D.~Bashi\orcit{0000-0002-9035-2645}\inst{\ref{inst:0086},\ref{inst:0087},\ref{inst:0008}}
\and J.-L.~Bassilana\inst{\ref{inst:0018}}
\and N.~Baudeau\orcit{0009-0002-9116-3296}\inst{\ref{inst:0013}}
\and U.~Becciani\orcit{0000-0002-4389-8688}\inst{\ref{inst:0062}}
\and M.~Bellazzini\orcit{0000-0001-8200-810X}\inst{\ref{inst:0050}}
\and W.~Beordo\orcit{0000-0002-5094-1306}\inst{\ref{inst:0005},\ref{inst:0088}}
\and M.~Bernet\orcit{0000-0001-7503-1010}\inst{\ref{inst:0030},\ref{inst:0034},\ref{inst:0031}}
\and C.~Bertolotto\inst{\ref{inst:0045}}
\and S.~Bertone\orcit{0000-0001-9885-8440}\inst{\ref{inst:0005},\ref{inst:0089}}
\and L.~Bianchi\orcit{0000-0002-7999-4372}\inst{\ref{inst:0090}}
\and A.~Binnenfeld\orcit{0000-0002-9319-3838}\inst{\ref{inst:0091}}
\and J.~Bland-Hawthorn\orcit{0000-0001-7516-4016}\inst{\ref{inst:0092}}
\and T.~Boch\orcit{0000-0001-5818-2781}\inst{\ref{inst:0065}}
\and C.~Boeche\inst{\ref{inst:0010}}
\and F.~Boix Duran\orcit{0009-0000-6092-1256}\inst{\ref{inst:0031},\ref{inst:0030},\ref{inst:0034}}
\and A.~Bombrun\inst{\ref{inst:0093}}
\and D.~Bossini\orcit{0000-0002-9480-8400}\inst{\ref{inst:0009},\ref{inst:0010}}
\and S.~Bouquillon\inst{\ref{inst:0012}}
\and J.~Braine\orcit{0000-0003-1740-1284}\inst{\ref{inst:0029}}
\and L.~Bramante\inst{\ref{inst:0045}}
\and E.~Breedt\orcit{0000-0001-6180-3438}\inst{\ref{inst:0008}}
\and N.~Brouillet\orcit{0000-0002-3274-7024}\inst{\ref{inst:0029}}
\and B.~Bucciarelli\orcit{0000-0002-5303-0268}\inst{\ref{inst:0005},\ref{inst:0088}}
\and A.G.~Butkevich\orcit{0000-0002-4098-3588}\inst{\ref{inst:0005}}
\and R.~Buzzi\orcit{0000-0001-9389-5701}\inst{\ref{inst:0005}}
\and I.~Caballero\orcit{0000-0001-7675-7956}\inst{\ref{inst:0094}}
\and D.~Cabezas\inst{\ref{inst:0049}}
\and E.~Caffau\orcit{0000-0001-6011-6134}\inst{\ref{inst:0026}}
\and R.~Cancelliere\orcit{0000-0002-9120-3799}\inst{\ref{inst:0095}}
\and T.~Cantat-Gaudin\orcit{0000-0001-8726-2588}\inst{\ref{inst:0039}}
\and D.~Capilla Guilarte\inst{\ref{inst:0008}}
\and R.~Carballo\orcit{0000-0001-7412-2498}\inst{\ref{inst:0096}}
\and M.I.~Carnerero\orcit{0000-0001-5843-5515}\inst{\ref{inst:0005}}
\and L.~Casamiquela\orcit{0000-0001-5238-8674}\inst{\ref{inst:0026}}
\and A.R.~Casey\orcit{0000-0003-0174-0564}\inst{\ref{inst:0097},\ref{inst:0098}}
\and M.~Castellani\orcit{0000-0002-7650-7428}\inst{\ref{inst:0004}}
\and A.~Castro-Ginard\orcit{0000-0002-9419-3725}\inst{\ref{inst:0034},\ref{inst:0030},\ref{inst:0031}}
\and V.~Cesare\orcit{0000-0003-1119-4237}\inst{\ref{inst:0099}}
\and S.~Chamarthi\inst{\ref{inst:0008}}
\and P.~Charlot\orcit{0000-0002-9142-716X}\inst{\ref{inst:0029}}
\and C.~Chaudet\orcit{0000-0003-2535-0202}\inst{\ref{inst:0047}}
\and L.~Chemin\orcit{0000-0002-3834-7937}\inst{\ref{inst:0100},\ref{inst:0065}}
\and A.~Chiavassa\orcit{0000-0003-3891-7554}\inst{\ref{inst:0003}}
\and N.~Chornay\orcit{0000-0002-8767-3907}\inst{\ref{inst:0047}}
\and D.~Chosson\orcit{0009-0009-2092-5514}\inst{\ref{inst:0025},\ref{inst:0026}}
\and M.~Chritin\inst{\ref{inst:0011}}
\and W.J.~Cooper\orcit{0000-0003-3501-8967}\inst{\ref{inst:0084},\ref{inst:0005}}
\and T.~Cornez\inst{\ref{inst:0018}}
\and A.~Couanon\inst{\ref{inst:0018}}
\and S.~Cowell\inst{\ref{inst:0008}}
\and N.~Cristi-Cambiaso\orcit{0009-0005-2053-1671}\inst{\ref{inst:0003},\ref{inst:0101}}
\and M.~Crosta\orcit{0000-0003-4369-3786}\inst{\ref{inst:0005},\ref{inst:0102}}
\and C.~Crowley\orcit{0000-0002-9391-9360}\inst{\ref{inst:0103}}
\and M.~Cruz Reyes\orcit{0000-0003-2443-173X}\inst{\ref{inst:0104}}
\and C.~Dafonte\orcit{0000-0003-4693-7555}\inst{\ref{inst:0056},\ref{inst:0057}}
\and M.~Dal Ponte\orcit{0000-0003-1056-2747}\inst{\ref{inst:0010}}
\and P.~de Laverny\orcit{0000-0002-2817-4104}\inst{\ref{inst:0003}}
\and R.~De March\orcit{0000-0003-0567-842X}\inst{\ref{inst:0045}}
\and G.~De Somma\orcit{0000-0002-5819-3461}\inst{\ref{inst:0105},\ref{inst:0106}}
\and R.~de Souza\orcit{0009-0007-7669-0254}\inst{\ref{inst:0107}}
\and A.~de Torres\inst{\ref{inst:0103}}
\and E.F.~del Peloso\inst{\ref{inst:0028}}
\and A.~Delgado\inst{\ref{inst:0055}}
\and J.-B.~Delisle\orcit{0000-0001-5844-9888}\inst{\ref{inst:0011}}
\and L.~Denglos\inst{\ref{inst:0019}}
\and T.E.~Dharmawardena\orcit{0000-0002-9583-5216}\inst{\ref{inst:0039},\ref{inst:0098},\ref{inst:0097}}
\and F.~Di Giacomo\orcit{0000-0002-9180-1019}\inst{\ref{inst:0010}}
\and C.~Diener\inst{\ref{inst:0008},\ref{inst:0108}}
\and E.~Distefano\orcit{0000-0002-2448-2513}\inst{\ref{inst:0062}}
\and C.~Dolding\orcit{0009-0003-7199-6108}\inst{\ref{inst:0040}}
\and I.~Dolgakov\orcit{0009-0009-8144-3789}\inst{\ref{inst:0016}}
\and K.~Dsilva\orcit{0000-0002-1476-9772}\inst{\ref{inst:0072},\ref{inst:0073}}
\and K.~El-Badry\orcit{0000-0002-6871-1752}\inst{\ref{inst:0109},\ref{inst:0039}}
\and H.~Enke\orcit{0000-0002-2366-8316}\inst{\ref{inst:0075}}
\and J.J.~Escribano\inst{\ref{inst:0036}}
\and P.~Esquej\inst{\ref{inst:0055}}
\and M.~Fabrizio\orcit{0000-0001-5829-111X}\inst{\ref{inst:0004},\ref{inst:0066}}
\and S.~Faes\orcit{0009-0005-3013-7774}\inst{\ref{inst:0025}}
\and S.~Faigler\orcit{0000-0002-8368-5724}\inst{\ref{inst:0110}}
\and M.~Fatovi\'{c}\orcit{0000-0003-1911-4326}\inst{\ref{inst:0111},\ref{inst:0112},\ref{inst:0105}}
\and G.~Fedorets\orcit{0000-0002-8418-4809}\inst{\ref{inst:0113}}
\and A.~Fernandez Centeno\inst{\ref{inst:0049}}
\and J.~Fern\'{a}ndez-Hern\'{a}ndez\inst{\ref{inst:0055}}
\and P.~Fernique\orcit{0000-0002-3304-2923}\inst{\ref{inst:0065}}
\and A.~Fienga\orcit{0000-0002-4755-7637}\inst{\ref{inst:0114},\ref{inst:0115}}
\and F.~Figueras\orcit{0000-0002-3393-0007}\inst{\ref{inst:0030},\ref{inst:0034},\ref{inst:0031}}
\and L.~Filipello\orcit{0009-0004-1059-5316}\inst{\ref{inst:0005},\ref{inst:0088}}
\and M.~Gai\orcit{0000-0001-9008-134X}\inst{\ref{inst:0005}}
\and N.~Gaillard\orcit{0009-0007-9914-4109}\inst{\ref{inst:0022},\ref{inst:0116}}
\and A.~Garcia-Serrano\orcit{0009-0001-7124-2766}\inst{\ref{inst:0031},\ref{inst:0030},\ref{inst:0034}}
\and A.~Garofalo\orcit{0000-0002-5907-0375}\inst{\ref{inst:0050}}
\and E.~Gerlach\orcit{0000-0002-9533-2168}\inst{\ref{inst:0016}}
\and R.~Geyer\orcit{0000-0001-6967-8707}\inst{\ref{inst:0016}}
\and P.~Giacobbe\orcit{0000-0001-7034-7024}\inst{\ref{inst:0005}}
\and G.~Gilmore\orcit{0000-0003-4632-0213}\inst{\ref{inst:0008},\ref{inst:0117}}
\and S.~Girona\orcit{0000-0002-1975-1918}\inst{\ref{inst:0118}}
\and G.~Giuffrida\orcit{0000-0002-8979-4614}\inst{\ref{inst:0004}}
\and A.~Gomboc\orcit{0000-0002-0908-914X}\inst{\ref{inst:0119}}
\and A.~Gomez\orcit{0000-0002-3796-3690}\inst{\ref{inst:0056}}
\and J.~Gonz\'{a}lez-N\'{u}\~{n}ez\orcit{0000-0001-5311-5555}\inst{\ref{inst:0049},\ref{inst:0120}}
\and E.~Gosset\inst{\ref{inst:0052}}
\and V.~Gregori Barrera\inst{\ref{inst:0031},\ref{inst:0030},\ref{inst:0034}}
\and B.~Grieger\orcit{0000-0002-9420-4295}\inst{\ref{inst:0064}}
\and R.~Guerra\orcit{0000-0002-9850-8982}\inst{\ref{inst:0022}}
\and R.~Guti\'{e}rrez-S\'{a}nchez\orcit{0009-0003-1500-4733}\inst{\ref{inst:0121}}
\and S.~Harnqvist\orcit{0000-0002-6315-5531}\inst{\ref{inst:0054}}
\and M.~Haywood\orcit{0000-0003-0434-0400}\inst{\ref{inst:0026}}
\and A.~Helmi\orcit{0000-0003-3937-7641}\inst{\ref{inst:0122}}
\and S.L.~Hidalgo\orcit{0000-0002-0002-9298}\inst{\ref{inst:0123},\ref{inst:0124}}
\and T.~Hilger\orcit{0000-0003-1646-0063}\inst{\ref{inst:0016}}
\and D.~Hobbs\orcit{0000-0002-2696-1366}\inst{\ref{inst:0033}}
\and C.~Hottier\orcit{0000-0002-3498-3944}\inst{\ref{inst:0025}}
\and H.E.~Huckle\inst{\ref{inst:0040}}
\and P.~Huijse\orcit{0000-0003-3541-1697}\inst{\ref{inst:0037},\ref{inst:0125}}
\and J.~Hurtado Moreno\inst{\ref{inst:0043},\ref{inst:0030},\ref{inst:0031}}
\and M.~Illingworth\inst{\ref{inst:0054}}
\and \'{O}.~Jim\'{e}nez-Arranz\orcit{0000-0001-7434-5165}\inst{\ref{inst:0033}}
\and A.~Jorissen\orcit{0000-0002-1883-4578}\inst{\ref{inst:0072},\ref{inst:0073}}
\and J.~Juaristi Campillo\inst{\ref{inst:0028}}
\and T.~Juhasz\inst{\ref{inst:0077}}
\and Z.~Kaczmarek\orcit{0009-0007-4089-5012}\inst{\ref{inst:0028}}
\and I.N.~Kallimanis\orcit{0009-0003-9842-7087}\inst{\ref{inst:0010},\ref{inst:0009}}
\and S.~Khanna\orcit{0000-0002-2604-4277}\inst{\ref{inst:0005}}
\and G.~Kordopatis\orcit{0000-0002-9035-3920}\inst{\ref{inst:0003}}
\and A.J.~Korn\orcit{0000-0002-3881-6756}\inst{\ref{inst:0044}}
\and \'{A}.~K\'{o}sp\'{a}l\orcit{0000-0001-7157-6275}\inst{\ref{inst:0077}}
\and Z.~Kostrzewa-Rutkowska\inst{\ref{inst:0021},\ref{inst:0058}}
\and K.~Kruszy\'{n}ska\orcit{0000-0002-2729-5369}\inst{\ref{inst:0126},\ref{inst:0127}}
\and S.~Lambert\orcit{0000-0001-6759-5502}\inst{\ref{inst:0128}}
\and A.F.~Lanza\orcit{0000-0001-5928-7251}\inst{\ref{inst:0062}}
\and C. F. P.~Laporte\inst{\ref{inst:0026},\ref{inst:0129}}
\and A.~Latorre\inst{\ref{inst:0030}}
\and J.-F.~Le Campion\inst{\ref{inst:0029}}
\and Y.~Lebreton\orcit{0000-0002-4834-2144}\inst{\ref{inst:0026},\ref{inst:0130}}
\and T.~Lebzelter\orcit{0000-0002-0702-7551}\inst{\ref{inst:0078}}
\and S.~Leccia\orcit{0000-0001-5685-6930}\inst{\ref{inst:0105}}
\and N.~Leclerc\orcit{0009-0001-5569-6098}\inst{\ref{inst:0025},\ref{inst:0026}}
\and I.~Lecoeur-Taibi\orcit{0000-0003-0029-8575}\inst{\ref{inst:0047}}
\and G.~Lecoutre\inst{\ref{inst:0069}}
\and S.~Liao\orcit{0000-0002-9346-0211}\inst{\ref{inst:0131},\ref{inst:0005},\ref{inst:0132}}
\and E.~Licata\orcit{0000-0002-5203-0135}\inst{\ref{inst:0005}}
\and T.A.~Lister\orcit{0000-0002-3818-7769}\inst{\ref{inst:0126}}
\and J.~L\'{o}pez-Miralles\orcit{0000-0002-6187-2713}\inst{\ref{inst:0094}}
\and C.~Loup\inst{\ref{inst:0065}}
\and M.~Madar\'{a}sz\orcit{0009-0005-4037-5506}\inst{\ref{inst:0077},\ref{inst:0133}}
\and L.~Mahy\orcit{0000-0003-0688-7987}\inst{\ref{inst:0007}}
\and K.~Makan\orcit{0000-0003-3157-1191}\inst{\ref{inst:0075}}
\and H.~Manche\inst{\ref{inst:0012}}
\and R.~Manick\orcit{0000-0001-7633-7038}\inst{\ref{inst:0025}}
\and R.G.~Mann\orcit{0000-0002-0194-325X}\inst{\ref{inst:0054}}
\and M.~Manteiga\orcit{0000-0002-7711-5581}\inst{\ref{inst:0056},\ref{inst:0057}}
\and C.P.~Marcellino\orcit{0009-0004-1508-1218}\inst{\ref{inst:0062}}
\and J.M.~Marchant\orcit{0000-0002-3678-3145}\inst{\ref{inst:0134}}
\and M.~Marconi\orcit{0000-0002-1330-2927}\inst{\ref{inst:0105}}
\and D.~Mar\'{i}n Pina\orcit{0000-0001-6482-1842}\inst{\ref{inst:0030},\ref{inst:0031},\ref{inst:0135}}
\and S.~Marinoni\orcit{0000-0001-7990-6849}\inst{\ref{inst:0004},\ref{inst:0066}}
\and D.J.~Marshall\orcit{0000-0003-3956-3524}\inst{\ref{inst:0136}}
\and J.~Mart\'{i}n Lozano\orcit{0009-0001-2435-6680}\inst{\ref{inst:0049}}
\and L.~Martin Polo\inst{\ref{inst:0049}}
\and J.M.~Mart\'{i}n-Fleitas\orcit{0000-0002-8594-569X}\inst{\ref{inst:0064}}
\and G.~Marton\orcit{0000-0002-1326-1686}\inst{\ref{inst:0077}}
\and C.~Mas\inst{\ref{inst:0011}}
\and D.~Mascarenhas\orcit{0000-0003-1574-4304}\inst{\ref{inst:0018}}
\and A.~Masip\orcit{0000-0003-1419-0020}\inst{\ref{inst:0043},\ref{inst:0030},\ref{inst:0031}}
\and S.~Massalkhi\orcit{0000-0002-7387-9787}\inst{\ref{inst:0137}}
\and T.~Mazeh\orcit{0000-0002-3569-3391}\inst{\ref{inst:0110}}
\and P.J.~McMillan\orcit{0000-0002-8861-2620}\inst{\ref{inst:0085}}
\and J.~Meichsner\orcit{0000-0002-9900-7864}\inst{\ref{inst:0016}}
\and J.~Merc\orcit{0000-0001-6355-2468}\inst{\ref{inst:0138},\ref{inst:0123}}
\and S.~Messina\orcit{0000-0002-2851-2468}\inst{\ref{inst:0062}}
\and Sz.~M\'{e}sz\'{a}ros\orcit{0000-0001-8237-5209}\inst{\ref{inst:0077},\ref{inst:0139}}
\and N.R.~Millar\inst{\ref{inst:0008}}
\and A.~Mints\orcit{0000-0002-8440-1455}\inst{\ref{inst:0075}}
\and D.~Mohamed\inst{\ref{inst:0140}}
\and A.~Mohandasan\orcit{0000-0001-5182-0330}\inst{\ref{inst:0069}}
\and D.~Molina\orcit{0000-0003-4814-0275}\inst{\ref{inst:0034},\ref{inst:0030},\ref{inst:0031}}
\and R.~Molinaro\orcit{0000-0003-3055-6002}\inst{\ref{inst:0105}}
\and L.~Moln\'{a}r\orcit{0000-0002-8159-1599}\inst{\ref{inst:0077},\ref{inst:0141}}
\and G.~Monari\orcit{0000-0002-6863-0661}\inst{\ref{inst:0065}}
\and M.~Mongui\'{o}\orcit{0000-0002-4519-6700}\inst{\ref{inst:0030},\ref{inst:0142}}
\and A.~Montero\inst{\ref{inst:0049}}
\and L.~Monti\orcit{0000-0002-2087-0535}\inst{\ref{inst:0050}}
\and S.~Moreira\orcit{0009-0008-5421-9979}\inst{\ref{inst:0067},\ref{inst:0068}}
\and D.~Morris\orcit{0000-0002-1952-6251}\inst{\ref{inst:0054}}
\and N.~Mowlavi\orcit{0000-0003-1578-6993}\inst{\ref{inst:0011}}
\and R.~Mudimadugula\inst{\ref{inst:0075}}
\and T.~Muraveva\orcit{0000-0002-0969-1915}\inst{\ref{inst:0050}}
\and C.~Murphy\inst{\ref{inst:0022}}
\and I.~Musella\orcit{0000-0001-5909-6615}\inst{\ref{inst:0105}}
\and Z.~Nagy\orcit{0000-0002-3632-1194}\inst{\ref{inst:0077}}
\and N.~Nardetto\orcit{0000-0002-7399-0231}\inst{\ref{inst:0003}}
\and C.~Navarrete\orcit{0000-0002-4777-9934}\inst{\ref{inst:0003},\ref{inst:0143}}
\and B.~O'Brien\orcit{0009-0004-2026-9952}\inst{\ref{inst:0054}}
\and A.~Ogden\inst{\ref{inst:0008}}
\and J.~Oliveira\inst{\ref{inst:0094}}
\and O.~Orenstein\orcit{0009-0008-5052-6226}\inst{\ref{inst:0110},\ref{inst:0144}}
\and I.~Ortiz de Landaluce\orcit{0000-0003-4899-1184}\inst{\ref{inst:0036}}
\and C.~Pagani\orcit{0000-0001-5477-4720}\inst{\ref{inst:0085}}
\and I.~Pagano\orcit{0000-0001-9573-4928}\inst{\ref{inst:0062}}
\and J.~Palacios Calatayud\inst{\ref{inst:0049}}
\and L.~Palaversa\orcit{0000-0003-3710-0331}\inst{\ref{inst:0112}}
\and P.A.~Palicio\orcit{0000-0002-7432-8709}\inst{\ref{inst:0003},\ref{inst:0123},\ref{inst:0124}}
\and L.~Pallas-Quintela\orcit{0000-0001-9296-3100}\inst{\ref{inst:0056},\ref{inst:0057}}
\and M.~Pawlak\orcit{0000-0002-5632-9433}\inst{\ref{inst:0033}}
\and S.~Payne-Wardenaar\inst{\ref{inst:0028}}
\and S.~Pearson\inst{\ref{inst:0021}}
\and A.~Penttil\"{a}\orcit{0000-0001-7403-1721}\inst{\ref{inst:0014}}
\and X.~P\'{e}rez-Couto\orcit{0000-0001-5797-252X}\inst{\ref{inst:0056},\ref{inst:0057}}
\and S.~Perina\orcit{0000-0001-6189-3883}\inst{\ref{inst:0005}}
\and J.~Phillips\inst{\ref{inst:0008}}
\and M.~Pinamonti\orcit{0000-0002-4445-1845}\inst{\ref{inst:0005}}
\and F.-X.~Pineau\orcit{0000-0002-2335-4499}\inst{\ref{inst:0065}}
\and E.~Plachy\orcit{0000-0002-5481-3352}\inst{\ref{inst:0077}}
\and G.~Plum\inst{\ref{inst:0145}}
\and E.~Poggio\orcit{0000-0003-3793-8505}\inst{\ref{inst:0005}}
\and D.~Pourbaix$^\dagger$\orcit{0000-0002-3020-1837}\inst{\ref{inst:0072},\ref{inst:0146}}
\and A.~Pr\v{s}a\orcit{0000-0002-1913-0281}\inst{\ref{inst:0147}}
\and L.~Pulone\orcit{0000-0002-5285-998X}\inst{\ref{inst:0004}}
\and M.~Rainer\orcit{0000-0002-8786-2572}\inst{\ref{inst:0148}}
\and C.M.~Raiteri\orcit{0000-0003-1784-2784}\inst{\ref{inst:0005}}
\and P.~Ramos\orcit{0000-0002-5080-7027}\inst{\ref{inst:0149},\ref{inst:0030},\ref{inst:0031}}
\and M.~Ramos-Lerate\orcit{0009-0005-4677-8031}\inst{\ref{inst:0036}}
\and M.~Ratajczak\orcit{0000-0002-3218-2684}\inst{\ref{inst:0127}}
\and P.~Re Fiorentin\orcit{0000-0002-4995-0475}\inst{\ref{inst:0005}}
\and C.~Reyl\'{e}\orcit{0000-0003-2258-2403}\inst{\ref{inst:0069}}
\and L.~Rimoldini\orcit{0000-0002-0306-585X}\inst{\ref{inst:0047}}
\and C.~Rios Diaz\inst{\ref{inst:0055}}
\and V.~Ripepi\orcit{0000-0003-1801-426X}\inst{\ref{inst:0105}}
\and A.~Riva\orcit{0000-0002-6928-8589}\inst{\ref{inst:0005}}
\and H.-W.~Rix\orcit{0000-0003-4996-9069}\inst{\ref{inst:0039}}
\and G.~Rixon\orcit{0000-0003-4399-6568}\inst{\ref{inst:0008}}
\and N.~Robichon\orcit{0000-0003-4545-7517}\inst{\ref{inst:0026}}
\and C.~Robin\inst{\ref{inst:0018}}
\and M.~Romero-G\'{o}mez\orcit{0000-0003-3936-1025}\inst{\ref{inst:0030},\ref{inst:0034},\ref{inst:0031}}
\and N.~Rowell\orcit{0000-0003-3809-1895}\inst{\ref{inst:0054}}
\and D.~Ruz Mieres\orcit{0000-0002-9455-157X}\inst{\ref{inst:0008}}
\and K.A.~Rybicki\orcit{0000-0002-9326-9329}\inst{\ref{inst:0127}}
\and G.~Sadowski\orcit{0000-0002-3411-1003}\inst{\ref{inst:0072},\ref{inst:0073}}
\and A.~S\'{a}ez N\'{u}\~{n}ez\orcit{0009-0001-6078-0868}\inst{\ref{inst:0031},\ref{inst:0030},\ref{inst:0034}}
\and A.~Sagrist\`{a} Sell\'{e}s\orcit{0000-0001-6191-2028}\inst{\ref{inst:0028}}
\and L.~Sairam\orcit{0000-0001-8102-3033}\inst{\ref{inst:0008}}
\and J.~Saiz Santos\inst{\ref{inst:0055}}
\and V.~Sanchez Gimenez\orcit{0000-0003-1797-3557}\inst{\ref{inst:0031},\ref{inst:0030},\ref{inst:0034}}
\and N.~Sanna\orcit{0000-0001-9275-9492}\inst{\ref{inst:0006}}
\and T.~Santana-Ros\orcit{0000-0002-0143-9440}\inst{\ref{inst:0150},\ref{inst:0030}}
\and M.~Sarasso\orcit{0000-0001-5121-0727}\inst{\ref{inst:0005}}
\and M.~Sch\"{o}lch\orcit{0009-0001-3227-2145}\inst{\ref{inst:0030},\ref{inst:0034},\ref{inst:0031}}
\and M.~Schultheis\orcit{0000-0002-6590-1657}\inst{\ref{inst:0003}}
\and E.~Sciacca\orcit{0000-0002-5574-2787}\inst{\ref{inst:0062}}
\and D.~S\'{e}gransan\orcit{0000-0003-2355-8034}\inst{\ref{inst:0011}}
\and M.~Semczuk\orcit{0000-0002-8191-8918}\inst{\ref{inst:0030},\ref{inst:0034},\ref{inst:0031}}
\and E.~Serpell\orcit{0009-0005-2537-1793}\inst{\ref{inst:0151}}
\and S.~Shahaf\orcit{0000-0001-9298-8068}\inst{\ref{inst:0152}}
\and A.~Siebert\orcit{0000-0001-8059-2840}\inst{\ref{inst:0065},\ref{inst:0153}}
\and E.~Slezak\inst{\ref{inst:0003}}
\and R.L.~Smart\orcit{0000-0002-4424-4766}\inst{\ref{inst:0005},\ref{inst:0084}}
\and O.N.~Snaith\orcit{0000-0003-1414-1296}\inst{\ref{inst:0145},\ref{inst:0154},\ref{inst:0155}}
\and E.~Solano\orcit{0000-0003-1885-5130}\inst{\ref{inst:0121}}
\and T.~Soler-Terricabras\orcit{0009-0004-1989-9754}\inst{\ref{inst:0030},\ref{inst:0034},\ref{inst:0031}}
\and F.~Solitro\inst{\ref{inst:0045}}
\and D.~Souami\orcit{0000-0003-4058-0815}\inst{\ref{inst:0026},\ref{inst:0156}}
\and L.A.~Squillante\orcit{0009-0007-6460-9279}\inst{\ref{inst:0045}}
\and I.A.~Steele\orcit{0000-0001-8397-5759}\inst{\ref{inst:0134}}
\and H.~Steidelm\"{u}ller\inst{\ref{inst:0016}}
\and M.~Stuhlinger\inst{\ref{inst:0049}}
\and L.~Szabados\orcit{0000-0002-2046-4131}\inst{\ref{inst:0077}}
\and M.~Szil\'{a}gyi\orcit{0000-0002-3648-433X}\inst{\ref{inst:0077}}
\and F.~Taris\inst{\ref{inst:0012}}
\and M.B.~Taylor\orcit{0000-0002-4209-1479}\inst{\ref{inst:0157}}
\and R.~Teixeira\orcit{0000-0002-6806-6626}\inst{\ref{inst:0107}}
\and T.~Tepper-Garcia\orcit{0000-0002-1081-883X}\inst{\ref{inst:0092}}
\and L.~Tolomei\orcit{0000-0002-3541-3230}\inst{\ref{inst:0045}}
\and N.~Tonello\orcit{0000-0003-0550-1667}\inst{\ref{inst:0118}}
\and F.~Torra\orcit{0000-0002-8429-299X}\inst{\ref{inst:0055},\ref{inst:0030},\ref{inst:0031}}
\and G.~Torralba Elipe\orcit{0000-0001-8738-194X}\inst{\ref{inst:0056},\ref{inst:0158},\ref{inst:0057}}
\and M.~Trabucchi\orcit{0000-0002-1429-2388}\inst{\ref{inst:0009},\ref{inst:0010},\ref{inst:0011}}
\and E.~Trentin\orcit{0000-0002-3899-566X}\inst{\ref{inst:0105}}
\and M.~Tsantaki\orcit{0000-0002-0552-2313}\inst{\ref{inst:0006}}
\and C.~Turon\orcit{0000-0003-1236-5157}\inst{\ref{inst:0026}}
\and A.~Ulla\orcit{0000-0001-6424-5005}\inst{\ref{inst:0159},\ref{inst:0160}}
\and N.~Unger\orcit{0000-0003-3993-7127}\inst{\ref{inst:0011}}
\and M.~van Leeuwen\orcit{0000-0001-9698-2392}\inst{\ref{inst:0008}}
\and O.~Vanel\orcit{0000-0002-7898-0454}\inst{\ref{inst:0025},\ref{inst:0026}}
\and A.~Vecchiato\orcit{0000-0003-1399-5556}\inst{\ref{inst:0005}}
\and M.~Dirk\orcit{0009-0000-5181-7924}\inst{\ref{inst:0161},\ref{inst:0005}}
\and D.~Vicente\orcit{0000-0002-1584-1182}\inst{\ref{inst:0118}}
\and E.~Villar\orcit{0009-0004-9526-4224}\inst{\ref{inst:0058},\ref{inst:0030},\ref{inst:0031}}
\and S.~Voutsinas\inst{\ref{inst:0054}}
\and M.~Weiler\inst{\ref{inst:0031},\ref{inst:0030},\ref{inst:0034}}
\and M.~Wicker\orcit{0009-0006-7642-0943}\inst{\ref{inst:0127}}
\and \L{}.~Wyrzykowski\orcit{0000-0002-9658-6151}\inst{\ref{inst:0127},\ref{inst:0162}}
\and A.~Yoldas\inst{\ref{inst:0008}}
\and J.~Zorec\orcit{0000-0003-1257-6915}\inst{\ref{inst:0163}}
\and S.~Zucker\orcit{0000-0003-3173-3138}\inst{\ref{inst:0164},\ref{inst:0110}}
\and A.~\v{Z}upi\'{c}\orcit{0009-0002-0811-2931}\inst{\ref{inst:0056},\ref{inst:0057}}
}
\institute{
Harvard-Smithsonian Center for Astrophysics, 60 Garden St., MS 15, Cambridge, MA 02138, USA\label{inst:0001}
\and Istituto di Astrofisica e Planetologia Spaziali, Istituto Nazionale di Astrofisica, via del Fosso del Cavaliere, 100, Rome, Italy\label{inst:0002}
\and Universit\'{e} C\^{o}te d'Azur, Observatoire de la C\^{o}te d'Azur, CNRS, Laboratoire Lagrange, Bd de l'Observatoire, CS 34229, 06304 Nice Cedex 4, France\label{inst:0003}
\and INAF - Osservatorio Astronomico di Roma, Via Frascati 33, 00078 Monte Porzio Catone (Roma), Italy\label{inst:0004}
\and INAF - Osservatorio Astrofisico di Torino, via Osservatorio 20, 10025 Pino Torinese (TO), Italy\label{inst:0005}
\and INAF - Osservatorio Astrofisico di Arcetri, Largo Enrico Fermi 5, 50125 Firenze, Italy\label{inst:0006}
\and Royal Observatory of Belgium, Ringlaan 3, 1180 Brussels, Belgium\label{inst:0007}
\and Institute of Astronomy, University of Cambridge, Madingley Road, Cambridge CB3 0HA, United Kingdom\label{inst:0008}
\and Department of Physics and Astronomy G. Galilei, University of Padova, Vicolo dell'Osservatorio 3, 35122, Padova, Italy\label{inst:0009}
\and INAF - Osservatorio astronomico di Padova, Vicolo Osservatorio 5, 35122 Padova, Italy\label{inst:0010}
\and Department of Astronomy, University of Geneva, Chemin Pegasi 51, 1290 Versoix, Switzerland\label{inst:0011}
\and LTE, Observatoire de Paris, Universit\'{e} PSL, Sorbonne Universit\'{e}, Universit\'{e} de Lille, LNE, CNRS, 61 avenue de l'Observatoire, Paris, 75014, France\label{inst:0012}
\and Telespazio for CNES Centre Spatial de Toulouse, 18 avenue Edouard Belin, 31401 Toulouse Cedex 9, France\label{inst:0013}
\and Department of Physics, University of Helsinki, P.O. Box 64, 00014 Helsinki, Finland\label{inst:0014}
\and Asteroid Engineering Laboratory, Lule\aa{} University of Technology, Box 848, 981 28 Kiruna, Sweden\label{inst:0015}
\and Lohrmann Observatory, Technische Universit\"{a}t Dresden, Mommsenstra{\ss}e 13, 01062 Dresden, Germany\label{inst:0016}
\and Finnish Geospatial Research Institute FGI, Vuorimiehentie 5, 02150 Espoo, Finland\label{inst:0017}
\and Thales Services for CNES Centre Spatial de Toulouse, 18 avenue Edouard Belin, 31401 Toulouse Cedex 9, France\label{inst:0018}
\and CNES Centre Spatial de Toulouse, 18 avenue Edouard Belin, 31401 Toulouse Cedex 9, France\label{inst:0019}
\and Department of Systems Innovation, University of Tokyo, Tokyo, 113-8656, Japan\label{inst:0020}
\and Leiden Observatory, Leiden University, Einsteinweg 55, 2333 CC Leiden, The Netherlands\label{inst:0021}
\and European Space Agency (ESA), European Space Astronomy Centre (ESAC), Camino bajo del Castillo, s/n, 28692 Villanueva de la Ca\~{n}ada, 28692 Madrid, Spain\label{inst:0022}
\and European Space Agency (ESA), European Space Research and Technology Centre (ESTEC), Keplerlaan 1, 2201AZ Noordwijk, The Netherlands\label{inst:0023}
\and Department of Theoretical Physics and Astrophysics, Faculty of Science, Masaryk University, Kotl\'{a}\v{r}sk\'{a} 2, 611 37 Brno, Czechia\label{inst:0024}
\and UNIDIA, Observatoire de Paris, Universit\'{e} PSL, CNRS, 5 Place Jules Janssen, 92190 Meudon, France\label{inst:0025}
\and LIRA, Observatoire de Paris, Universit\'{e} PSL, Sorbonne Universit\'{e}, Universit\'{e} Paris Cit\'{e}, CY Cergy Paris Universit\'{e}, CNRS, 5 Place Jules Janssen, 92190 Meudon, France\label{inst:0026}
\and Univ. Grenoble Alpes, CNRS, IPAG, 38000 Grenoble, France\label{inst:0027}
\and Astronomisches Rechen-Institut, Zentrum f\"{u}r Astronomie der Universit\"{a}t Heidelberg, M\"{o}nchhofstr. 12-14, 69120 Heidelberg, Germany\label{inst:0028}
\and Laboratoire d'astrophysique de Bordeaux, Univ. Bordeaux, CNRS, B18N, all{\'e}e Geoffroy Saint-Hilaire, 33615 Pessac, France\label{inst:0029}
\and Institut de Ci\`{e}ncies del Cosmos (ICCUB), Universitat  de  Barcelona  (UB), Mart\'{i} i  Franqu\`{e}s  1, 08028 Barcelona, Spain\label{inst:0030}
\and Institut d'Estudis Espacials de Catalunya (IEEC), c. Esteve Terradas 1, 08860 Castelldefels (Barcelona), Spain\label{inst:0031}
\and Institut d'Estudis Catalans (IEC), c. del Carme 47, 08001 Barcelona, Spain\label{inst:0032}
\and Lund Observatory, Division of Astrophysics, Department of Physics, Lund University, Box 118, 22100 Lund, Sweden\label{inst:0033}
\and Departament de F\'{i}sica Qu\`{a}ntica i Astrof\'{i}sica (FQA), Universitat de Barcelona (UB), c. Mart\'{i} i Franqu\`{e}s 1, 08028 Barcelona, Spain\label{inst:0034}
\and Nicolaus Copernicus Astronomical Center, Polish Academy of Sciences, ul. Bartycka 18, 00-716 Warsaw, Poland\label{inst:0035}
\and Telespazio UK S.L. for European Space Agency (ESA), European Space Astronomy Centre (ESAC), Camino bajo del Castillo, s/n, 28692 Villanueva de la Ca\~{n}ada, 28692 Madrid, Spain\label{inst:0036}
\and Institute of Astronomy, KU Leuven, Celestijnenlaan 200D, 3001 Leuven, Belgium\label{inst:0037}
\and Department of Astrophysics/IMAPP, Radboud University, P.O.Box 9010, 6500 GL Nijmegen, The Netherlands\label{inst:0038}
\and Max Planck Institute for Astronomy, K\"{o}nigstuhl 17, 69117 Heidelberg, Germany\label{inst:0039}
\and Mullard Space Science Laboratory, University College London, Holmbury St Mary, Dorking, Surrey RH5 6NT, United Kingdom\label{inst:0040}
\and European Space Agency (ESA, retired), European Space Research and Technology Centre (ESTEC), Keplerlaan 1, 2201AZ Noordwijk, The Netherlands\label{inst:0041}
\and Deutsches Zentrum f\"{u}r Astrophysik, Postplatz 1, 02826 G\"{o}rlitz, Germany\label{inst:0042}
\and DAPCOM Data Services, Vilabella, 5-7, 08500 Vic, Barcelona, Spain\label{inst:0043}
\and Observational Astrophysics, Division of Astronomy and Space Physics, Department of Physics and Astronomy, Uppsala University, Box 524, 751 20 Uppsala, Sweden\label{inst:0044}
\and ALTEC S.p.a, Corso Marche, 79,10146 Torino, Italy\label{inst:0045}
\and Sednai S\`{a}rl, Geneva, Switzerland\label{inst:0046}
\and Department of Astronomy, University of Geneva, Chemin d'Ecogia 16, 1290 Versoix, Switzerland\label{inst:0047}
\and Gaia DPAC Project Office, ESAC, Camino bajo del Castillo, s/n, Urbanizaci\'{o}n Villafranca del Castillo, Villanueva de la Ca\~{n}ada, 28692 Madrid, Spain\label{inst:0048}
\and Serco Gesti\'{o}n de Negocios for European Space Agency (ESA), European Space Astronomy Centre (ESAC), Camino bajo del Castillo, s/n, 28692 Villanueva de la Ca\~{n}ada, 28692 Madrid, Spain\label{inst:0049}
\and INAF - Osservatorio di Astrofisica e Scienza dello Spazio di Bologna, via Piero Gobetti 93/3, 40129 Bologna, Italy\label{inst:0050}
\and CRAAG - Centre de Recherche en Astronomie, Astrophysique et G\'{e}ophysique, Route de l'Observatoire Bp 63 Bouzareah 16340 Algiers, Algeria\label{inst:0051}
\and Institut d'Astrophysique et de G\'{e}ophysique, Universit\'{e} de Li\`{e}ge, 19c, All\'{e}e du 6 Ao\^{u}t, B-4000 Li\`{e}ge, Belgium\label{inst:0052}
\and Research Center in Applied Mathematics, CRMA. Sidi Abdellah Scientific and Technological Hub, Algeria\label{inst:0053}
\and Institute for Astronomy, University of Edinburgh, Royal Observatory, Blackford Hill, Edinburgh EH9 3HJ, United Kingdom\label{inst:0054}
\and Starion for European Space Agency (ESA), European Space Astronomy Centre (ESAC), Camino bajo del Castillo, s/n, 28692 Villanueva de la Ca\~{n}ada, 28692 Madrid, Spain\label{inst:0055}
\and Universidade da Coru\~{n}a (UDC), Department of Computer Science and Information Technologies, Campus de Elvi\~{n}a s/n, 15071, A Coru\~{n}a, Galicia, Spain\label{inst:0056}
\and CIGUS CITIC, Centre for Information and Communications Technologies Research, Universidade da Coru\~{n}a, Campus de Elvi\~{n}a s/n, 15071 A Coru\~{n}a, Galicia, Spain\label{inst:0057}
\and ATG Europe for European Space Agency (ESA), European Space Astronomy Centre (ESAC), Camino bajo del Castillo, s/n, 28692 Villanueva de la Ca\~{n}ada, 28692 Madrid, Spain\label{inst:0058}
\and Department of Physics, Section of Astrophysics, Astronomy and Mechanics, National and Kapodistrian University of Athens, University Campus Zografos, GR 15784, Athens, Greece\label{inst:0059}
\and Donald Bren School of Information and Computer Sciences, University of California, Irvine, CA 92697, USA\label{inst:0060}
\and Instituto de Astrof\'{i}sica e Ci\^{e}ncias do Espa\c{c}o, Faculdade de Ci\^{e}ncias, Universidade de Lisboa, Campo Grande, 1749-016 Lisboa, Portugal\label{inst:0061}
\and INAF - Osservatorio Astrofisico di Catania, via S. Sofia 78, 95123 Catania, Italy\label{inst:0062}
\and Dipartimento di Fisica e Astronomia "Ettore Majorana", Universit\`{a} di Catania, Via S. Sofia 64, 95123 Catania, Italy\label{inst:0063}
\and Aurora Technology for European Space Agency (ESA), European Space Astronomy Centre (ESAC), Camino bajo del Castillo, s/n, 28692 Villanueva de la Ca\~{n}ada, 28692 Madrid, Spain\label{inst:0064}
\and Universit\'{e} de Strasbourg, CNRS, Observatoire astronomique de Strasbourg, UMR 7550,  11 rue de l'Universit\'{e}, 67000 Strasbourg, France\label{inst:0065}
\and Space Science Data Center - ASI, Via del Politecnico SNC, 00133 Roma, Italy\label{inst:0066}
\and Universidade de Lisboa - Faculdade de Ci\^{e}ncias, Campo Grande, 1749-016 Lisboa, Portugal\label{inst:0067}
\and LIP, Laboratory for Instrumentation and Experimental Particle Physics, Av. Prof. Gama Pinto 2, Lisbon 1649-003, Portugal\label{inst:0068}
\and Universit\'{e} Marie et Louis Pasteur, CNRS, Observatoire des Sciences de l’Univers THETA Franche-Comt\'{e} Bourgogne, Institut UTINAM, Observatoire de Besan\c{c}on, BP~1615, 25010 Besan\c{c}on Cedex, France\label{inst:0069}
\and HE Space Operations BV for European Space Agency (ESA), European Space Research and Technology Centre (ESTEC), Keplerlaan 1, 2201AZ Noordwijk, The Netherlands\label{inst:0070}
\and Dpto. de Inteligencia Artificial, UNED, c/ Juan del Rosal 16, 28040 Madrid, Spain\label{inst:0071}
\and Institut d'Astronomie et d'Astrophysique, Universit\'{e} Libre de Bruxelles CP 226, Avenue Franklin Roosevelt 50, 1050 Brussels, Belgium\label{inst:0072}
\and Brussels Laboratory of the Universe (BLU-ULB), Universit\'{e} libre de Bruxelles, Brussels, Belgium\label{inst:0073}
\and Aurora Technology for European Space Agency (ESA), European Space Astronomy Centre (ESAC), Camino bajo del Castillo, s/n, 28692 Villanueva de la Ca\~{n}ada, 28692 Madrid, Spain\label{inst:0074}
\and Leibniz Institute for Astrophysics Potsdam (AIP), An der Sternwarte 16, 14482 Potsdam, Germany\label{inst:0075}
\and Institute of Astronomy and Physics, Inner Mongolia University, Hohhot 010021, People's Republic of China\label{inst:0076}
\and Konkoly Observatory, HUN-REN Research Centre for Astronomy and Earth Sciences, MTA Centre of Excellence, H-1121, Konkoly Thege Mikl\'os \'ut 15-17, Budapest, Hungary\label{inst:0077}
\and University of Vienna, Department of Astrophysics, T\"{u}rkenschanzstra{\ss}e 17, A1180 Vienna, Austria\label{inst:0078}
\and Universidad Complutense de Madrid, Av. Complutense, s/n, Moncloa - Aravaca, 28040 Madrid, Spain\label{inst:0079}
\and Main Astronomical Observatory, National  Academy of Sciences of Ukraine, 27 Akademika Zabolotnoho St, 03143 Kyiv, Ukraine\label{inst:0080}
\and Institute of Astronomy, V.N.Karazin Kharkiv National University, Svobody sq. 4, 61022, Kharkiv, Ukraine\label{inst:0081}
\and CENTRA - Centro de Astrof\'{i}sica e Gravita\c{c}\~{a}o, IST, Universidade de Lisboa, 1049-001 Lisboa, Portugal\label{inst:0082}
\and Institut f\"ur Astrophysik und Geophysik, Georg-August-Universit\"at G\"ottingen, Friedrich-Hund-Platz 1, 37077 G\"ottingen, Germany\label{inst:0083}
\and Centre for Astrophysics Research, University of Hertfordshire, College Lane, AL10 9AB, Hatfield, United Kingdom\label{inst:0084}
\and School of Physics and Astronomy, University of Leicester, University Road, Leicester LE1 7RH, United Kingdom\label{inst:0085}
\and Astrophysics Group, Cavendish Laboratory, University of Cambridge, JJ Thomson Avenue, Cambridge CB3 0HE, United Kingdom\label{inst:0086}
\and Department of Physics, Bar-Ilan University, Ramat Gan 5290002, Israel\label{inst:0087}
\and University of Turin, Department of Physics, Via Pietro Giuria 1, 10125 Torino, Italy\label{inst:0088}
\and University of Maryland, College Park, MD, USA\label{inst:0089}
\and EURIX S.r.l., Corso Vittorio Emanuele II 61, 10128, Torino, Italy\label{inst:0090}
\and Institute of Physics, Ecole Polytechnique F\'ed\'erale de Lausanne (EPFL), Observatoire de Sauverny, 1290 Versoix, Switzerland\label{inst:0091}
\and Sydney Institute for Astronomy, School of Physics, University of Sydney, NSW 2006, Australia\label{inst:0092}
\and bombrunbecker GmbH, Bergstr. 6, 69120 Heidelberg, Germany\label{inst:0093}
\and SSC Space for European Space Agency (ESA), European Space Astronomy Centre (ESAC), Camino bajo del Castillo, s/n, 28692 Villanueva de la Ca\~{n}ada, 28692 Madrid, Spain\label{inst:0094}
\and University of Turin, Department of Computer Sciences, Corso Svizzera 185, 10149 Torino, Italy\label{inst:0095}
\and Dpto. de Matem\'{a}tica Aplicada y Ciencias de la Computaci\'{o}n, Univ. de Cantabria, ETS Ingenieros de Caminos, Canales y Puertos, Avda. de los Castros s/n, 39005 Santander, Spain\label{inst:0096}
\and Monash University, 10 College Walk, Monash University, Clayton, VIC 3800, Australia\label{inst:0097}
\and Center for Computational Astrophysics, Flatiron Institute, 162 Fifth Ave, New York, NY 10010, USA\label{inst:0098}
\and IRA, Medicina Radio Astronomical Station, INAF, Via Fiorentina 3513, 40059, Medicina (BO), Italy\label{inst:0099}
\and Universidad Andres Bello, Facultad de Ciencias Exactas, Departamento de Ciencias F\'{\i}sicas - Instituto de Astrof\'{\i}sica, Fernandez Concha 700, Las Condes, Santiago, Chile\label{inst:0100}
\and Centre d’Etudes et de Recherche de Grasse (CERGA), ACRI-ST, Avenue Nicolas Copernic, Grasse, 06130, Provence-Alpes-C\^{o}te-d’Azur, France\label{inst:0101}
\and University of Turin, Mathematical Department "G.Peano", Via Carlo Alberto 10, 10123 Torino, Italy\label{inst:0102}
\and HE Space Operations BV for European Space Agency (ESA), European Space Astronomy Centre (ESAC), Camino bajo del Castillo, s/n, 28692 Villanueva de la Ca\~{n}ada, 28692 Madrid, Spain\label{inst:0103}
\and Department of Physics and Astronomy, Johns Hopkins University, Baltimore, MD 21218, USA\label{inst:0104}
\and INAF - Osservatorio Astronomico di Capodimonte, Via Moiariello 16, 80131, Napoli, Italy\label{inst:0105}
\and Istituto Nazionale di Fisica Nucleare (INFN) -- Sezione di Napoli, Complesso Universitario di Monte Sant'Angelo, Edificio G, Via Cinthia, 80126 Napoli, Italy\label{inst:0106}
\and Instituto de Astronomia, Geof\`{i}sica e Ci\^{e}ncias Atmosf\'{e}ricas, Universidade de S\~{a}o Paulo, Rua do Mat\~{a}o, 1226, Cidade Universitaria, 05508-900 S\~{a}o Paulo, SP, Brazil\label{inst:0107}
\and State Secretariat for Education, Research and Innovation (SERI), Switzerland\label{inst:0108}
\and Department of Astronomy, California Institute of Technology, 1200 E. California Blvd., Pasadena, CA 91125, USA\label{inst:0109}
\and School of Physics and Astronomy, Tel Aviv University, Tel Aviv 6997801, Israel\label{inst:0110}
\and Dipartimento di Fisica "Ettore Pancini'', Universit\`{a} di Napoli Federico II, Via Cintia 80126, Naples, Italy\label{inst:0111}
\and Ru{\dj}er Bo\v{s}kovi\'{c} Institute, Bijeni\v{c}ka cesta 54, 10000 Zagreb, Croatia\label{inst:0112}
\and Finnish Centre for Astronomy with ESO, University of Turku, FI-20014 Turku, Finland\label{inst:0113}
\and Universit\'{e} C\^{o}te d'Azur, Observatoire de la C\^{o}te d'Azur, CNRS, Laboratoire G\'{e}oazur, Bd de l'Observatoire, CS 34229, 06304 Nice Cedex 4, France\label{inst:0114}
\and IMCCE, Observatoire de Paris, Universit\'{e} PSL, CNRS, Sorbonne Universit{\'e}, Univ. Lille, 77 av. Denfert-Rochereau, 75014 Paris, France\label{inst:0115}
\and Forest, Nature and Landscape Unit, KU Leuven, Celestijnenlaan 200E, 3001 Leuven-Heverlee, Belgium\label{inst:0116}
\and Institute of Astrophysics, FORTH, Crete, Greece\label{inst:0117}
\and Barcelona Supercomputing Center (BSC), Pla\c{c}a Eusebi G\"{u}ell 1-3, 08034-Barcelona, Spain\label{inst:0118}
\and Center for Astrophysics and Cosmology, University of Nova Gorica, Vipavska 13, 5000 Nova Gorica, Slovenia\label{inst:0119}
\and Escola de Enxe\~{n}ar\'{i}a de Telecomunicaci\'{o}n, Universidade de Vigo, Campus Lagoas-Marcosende, 36310 Vigo, Galicia, Spain\label{inst:0120}
\and Departamento de Astrof\'{i}sica, Centro de Astrobiolog\'{i}a (CSIC-INTA), ESA-ESAC. Camino Bajo del Castillo s/n. 28692 Villanueva de la Ca\~{n}ada, Madrid, Spain\label{inst:0121}
\and Kapteyn Astronomical Institute, University of Groningen, Landleven 12, 9747 AD Groningen, The Netherlands\label{inst:0122}
\and IAC - Instituto de Astrofisica de Canarias, Via L\'{a}ctea s/n, 38200 La Laguna S.C., Tenerife, Spain\label{inst:0123}
\and Department of Astrophysics, University of La Laguna, Via L\'{a}ctea s/n, 38200 La Laguna S.C., Tenerife, Spain\label{inst:0124}
\and Millennium Institute of Astrophysics, Nuncio Monse\~{n}or Sotero Sanz 100, Of. 104, Providencia, Santiago, Chile\label{inst:0125}
\and Las Cumbres Observatory, 6740 Cortona Drive Suite 102, Goleta, CA 93117, USA\label{inst:0126}
\and Astronomical Observatory, University of Warsaw, Al. Ujazdowskie 4, 00-478 Warszawa, Poland\label{inst:0127}
\and SYRTE, Observatoire de Paris, Universit\'{e} PSL, CNRS, Sorbonne Universit\'{e}, LNE, 61 avenue de l'Observatoire 75014 Paris, France\label{inst:0128}
\and Kavli IPMU (WPI), UTIAS, The University of Tokyo, Kashiwa, Chiba 277-8583, Japan\label{inst:0129}
\and Universit\'{e} Rennes, CNRS, IPR (Institut de Physique de Rennes) - UMR 6251, 35000 Rennes, France\label{inst:0130}
\and Shanghai Astronomical Observatory, Chinese Academy of Sciences, 80 Nandan Road, Shanghai 200030, People's Republic of China\label{inst:0131}
\and University of Chinese Academy of Sciences, No.19(A) Yuquan Road, Shijingshan District, Beijing 100049, People's Republic of China\label{inst:0132}
\and Department of Experimental Physics, Institute of Physics, University of Szeged, D\'{o}m t\'{e}r 9, 6720 Szeged, Hungary\label{inst:0133}
\and Astrophysics Research Institute, Liverpool John Moores University, 146 Brownlow Hill, Liverpool L3 5RF, United Kingdom\label{inst:0134}
\and Institut f\"{u}r Theoretische Astrophysik, Zentrum f\"{u}r Astronomie der Universit\"{a}t Heidelberg, M\"{o}nchhofstr. 12-14, 69120 Heidelberg, Germany\label{inst:0135}
\and Institut de Recherche en Astrophysique et Plan\'{e}tologie (IRAP), CNRS, CNES, Universit\'{e} de Toulouse, France\label{inst:0136}
\and Quasar Science Resources, S.L. for European Space Agency (ESA), European Space Astronomy Centre (ESAC), Camino bajo del Castillo, s/n, 28692 Villanueva de la Ca\~{n}ada, 28692 Madrid, Spain\label{inst:0137}
\and Astronomical Institute, Faculty of Mathematics and Physics, Charles University, V Hole\v{s}ovi\v{c}k{\'a}ch 2, 180 00 Prague, Czech Republic\label{inst:0138}
\and ELTE E\"{o}tv\"{o}s Lor\'and University, Gothard Astrophysical Observatory, 9700, Szombathely, Szent Imre H. st. 112, Hungary\label{inst:0139}
\and SII for CNES Centre Spatial de Toulouse, 18 avenue Edouard Belin, 31401 Toulouse Cedex 9, France\label{inst:0140}
\and Institute of Physics and Astronomy, ELTE E\"{o}tv\"{o}s Lor\'and University, H-1117, P\'azm\'any P\'eter s\'et\'any 1A, Budapest, Hungary\label{inst:0141}
\and Dribia Data Research S.L., Pg. de Gr\`acia, 55, 3r 4a, 08007 Barcelona\label{inst:0142}
\and Departamento de F\'{i}sica, Universidad T\'{e}cnica Federico Santa Mar\'{i}a, Vicu\~{n}a Mackenna 3939, San Joaqu\'{i}n, Santiago de Chile, Chile\label{inst:0143}
\and Department of Computer Science and Applied Mathematics, Weizmann Institute of Science, Rehovot 7610001, Israel\label{inst:0144}
\and GEPI, Observatoire de Paris, Universit\'{e} PSL, CNRS, 5 Place Jules Janssen, 92190 Meudon, France\label{inst:0145}
\and F.R.S.-FNRS, Rue d'Egmont 5, 1000 Brussels, Belgium\label{inst:0146}
\and Villanova University, Department of Astrophysics and Planetary Science, 800 E Lancaster Avenue, Villanova PA 19085, USA\label{inst:0147}
\and INAF - Osservatorio Astronomico di Brera, via E. Bianchi, 46, 23807 Merate (LC), Italy\label{inst:0148}
\and National Astronomical Observatory of Japan, 2-21-1 Osawa, Mitaka, Tokyo 181-8588, Japan\label{inst:0149}
\and Departamento de F\'{\i}sica, Ingenier\'{\i}a de Sistemas y Teor\'{\i}a de la Se\~{n}al, Universidad de Alicante, Carr. San Vicente del Raspeig, s/n, 03690 San Vicente del Raspeig, Alicante, Spain\label{inst:0150}
\and Telespazio Germany for European Space Agency (ESA), European Space Operations Centre (ESOC), Robert-Bosch Strasse 5, 64293 Darmstadt, Germany\label{inst:0151}
\and Department of Particle Physics and Astrophysics, Weizmann Institute of Science, Rehovot 7610001, Israel\label{inst:0152}
\and Centre de Donn\'{e}es Astronomique de Strasbourg, Strasbourg, France\label{inst:0153}
\and Research Software Engineering, Newcastle University, Newcastle upon Tyne,  NE4 5TG, England, United Kingdom\label{inst:0154}
\and Astrophysics Group, Department of Physics and Astronomy, University of Exeter, Exeter EX4 4QL, United Kingdom\label{inst:0155}
\and naXys, Department of Mathematics, University of Namur, Rue de Bruxelles 61, 5000 Namur, Belgium\label{inst:0156}
\and H H Wills Physics Laboratory, University of Bristol, Tyndall Avenue, Bristol BS8 1TL, United Kingdom\label{inst:0157}
\and Escuela Superior de Ingenier\'{i}a y Tecnolog\'{i}a - Universidad Internacional de la Rioja, Spain\label{inst:0158}
\and Applied Physics Department, Universidade de Vigo, 36310 Vigo, Spain\label{inst:0159}
\and Centro de Investigaci\~{o}n Mari\~{n}a, Universidade de Vigo, CIM/GEOMA, 36310 Vigo, Galicia, Spain\label{inst:0160}
\and University of Hertfordshire, Hertfordshire, United Kingdom\label{inst:0161}
\and Astrophysics Division, National Centre for Nuclear Research, Pasteura 7, 02-093, Warsaw, Poland\label{inst:0162}
\and Sorbonne Universit\'{e}, CNRS, UMR7095, Institut d'Astrophysique de Paris, 98bis bd. Arago, 75014 Paris, France\label{inst:0163}
\and Department of Earth and Planetary Sciences, Tel Aviv University, Tel Aviv 6997801, Israel\label{inst:0164}
}
\vfill


\date{Accepted for publication in Astronomy \& Astrophysics on Dec 2nd, 2026}

  \abstract
   {Asteroid families preserve the collisional history of the main asteroid belt and are traditionally identified using proper orbital elements. However, old, dynamically evolved, or overlapping families can be difficult to distinguish using orbital information alone, motivating the incorporation of homogeneous physical properties such as reflectance spectra.} 
   {We investigate how \gaia Data Release 4 (DR4) astrometry and reflectance spectra improve the identification and characterization of $4$ asteroid families: $(221)$ Eos, $(158)$ Koronis, $(20)$ Massalia, and $(460)$ Scania. In particular, we assess the complementarity of dynamical and spectrophotometric information for family membership, age determination, and the identification of dispersed collisional populations.}
   {We combined \gaia DR4 epoch astrometry with all available ground- and space-based astrometric observations to compute homogeneous orbital solutions and synthetic proper elements for four asteroid-family regions. These were analyzed using the hierarchical clustering method, \gaia DR4 spectrophotometric classifications, WISE/NEOWISE albedos, and V-shape fitting to investigate family structure and estimate ages.}
   {\gaia DR4 spectrophotometry significantly improves the interpretation of asteroid families, although its impact depends on the dynamical complexity of the region. It removes interlopers from the Eos family, confirms the compositional homogeneity of Koronis, separates overlapping populations in the Massalia region, and independently recovers the dispersed L-type population in the Scania-Henan region.}
   {Our results demonstrate that asteroid family identification is evolving from a purely dynamical problem into a multidimensional one, in which proper elements, spectrophotometry, albedoes, and V-shape analyses provide complementary constraints. \gaia DR4 establishes a homogeneous physical framework that, together with future surveys such as the Legacy Survey of Space and Time at the Vera C. Rubin Observatory, will enable a more complete reconstruction of the collisional evolution of the main asteroid belt.}

   
   \maketitle

\section{Introduction}
\label{Intro}
Asteroid families are sets of small bodies produced by the catastrophic disruption or cratering of a common parent body \citep{Hirayama1918, Zappala1995, Cellino2002, Michel2015, Nesvorny2015, Novakovic2022}. Their identification and characterization provide constraints on the collisional evolution of the main asteroid belt, the internal structures and compositions of the family parent bodies, including comparisons with different classes of meteorites; and the study of dynamical pathways through which material can be transported from the main belt to the terrestrial-planet region \citep{ZapCel2001, Bottke2002, Michel2015, Nesvorny2015, Granvik2017, Novakovic2022, Marsset2024, DeMeo2022, Avdellidou2022SpinStates, Broz2024Nature, Broz2024Carbonaceous, Marsset2026, Greenwood2020}. Because the members of any given family originate from the same parent body, their orbital and physical properties also provide a means of investigating the effects of space weathering, thermal evolution, and size-dependent dynamical transport of initially related objects \citep{Cellino2002, Clark2002, Vernazza2009, Thomas2011, Michel2015}.

Immediately after a family-forming collision, fragments occupy nearly heliocentric orbits whose initial dispersion is determined primarily by the geometry of the collision and by the fragment ejection velocities \citep{Zappala1996, Michel2001, Michel2003, Nesvorny2006a}. Their subsequent orbital distribution evolves under planetary perturbations, mean-motion and secular resonances, chaotic diffusion, and non-gravitational effects \citep{MilaniKnezevic1992, Bottke2001, Bottke2006, Vokrouhlicky2006a, Carruba2018}. In particular, the size-dependent Yarkovsky effect causes a secular drift of the semi-major axis, while the Yarkovsky–O’Keefe–Radzievskii–Paddack (YORP) effect modifies the spin states of asteroids and consequently affects the direction and magnitude of the Yarkovsky drift \citep{Rubincam1995, Bottke2006, Vokrouhlicky2015}. Evidence for an effect on the distribution of the spin states of members of an asteroid family has long been predicted and has subsequently been detected \citep[see, for a recent example,][and references therein]{Cellinoetal2024}.  The interplay of the YORP and Yarkovsky mechanisms progressively modify the original family structure and can move members into dynamically unstable or resonant regions \citep{Morbidellietal95, Bottke2001, Vokrouhlicky2006a, Broz2013, Carruba2018}, possibly leading to ejection from the family itself.

Asteroid families are traditionally identified in the space of proper orbital elements \citep{Zappala1990, Zappala1994, Zappala1995, KnezevicMilani2003, Nesvorny2015}. Proper semi-major axis, eccentricity, and inclination are quasi-integral of motion. They remove, on the first order, the short-period oscillations of the osculating elements, and provide a better approximation of the long-term dynamical state of an asteroid \citep{MilaniKnezevic1990, MilaniKnezevic1994, KnezevicMilani2000, KnezevicMilani2003}. Statistically significant concentrations of objects in the proper-element space are commonly identified using the hierarchical clustering method, which links neighboring objects according to a distance metric expressed as an equivalent relative velocity \citep{Zappala1990, Zappala1994, Zappala1995}. This approach has revealed a large fraction of the currently recognizable collisional structures in the main asteroid belt \citep{Nesvorny2015, Milani2014, Milani2017, Radovic2017, Novakovic2022, Nesvorny2026}.

Determining the ages of asteroid families is essential for reconstructing the collisional and dynamical evolution of the main belt and for placing individual disruption events within the chronology of Solar System evolution \citep{Nesvorny2015,Novakovic2022}. Several complementary dating techniques have been developed, each with a different range of applicability. For young and dynamically compact families, the orbits of their members can be integrated backward until the secular angles converge near the epoch of the parent-body disruption \citep[e.g.][]{Nesvorny2002,Nesvorny2003,NesvornyBottke2004}. This method can yield very precise ages, but its application is generally limited to relatively young families because chaotic diffusion, planetary encounters, resonances, and uncertainties in the accumulated Yarkovsky drift progressively erase the initial orbital coherence \citep{Vokrouhlicky2006b,Radovic2017}. For older families, ages can instead be estimated from the size-dependent spreading produced by the Yarkovsky effect, which generates the characteristic V-shaped envelope in proper semi-major axis versus inverse diameter \citep{Vokrouhlicky2006b,Spoto2015,Bolin2017}. The V-shape method can be applied over much longer timescales, including to highly dispersed families, but its accuracy depends on the identification of the family boundaries and on assumptions about the members’ densities, albedoes, thermal properties, spin states, and initial ejection velocities. Detailed numerical models that jointly reproduce the observed orbital distribution, size-frequency distribution, collisional evolution, and Yarkovsky–YORP evolution provide an additional means of constraining family ages, although these calculations are computationally demanding and can depend on poorly known impact and material parameters \citep{Broz2013,Cibulkova2014,Michel2015}. The agreement between independent methods therefore provides an important test of the robustness of an estimated family age.

The timing of family-forming events has implications well beyond the reconstruction of the asteroid belt itself. Family ages set the interval over which fragments can migrate into nearby resonances and subsequently be delivered to near-Earth space, making them central to establishing quantitative links among main-belt families, near-Earth asteroids, and meteorites \citep{Granvik2018,Nesvorny2023,Broz2024Nature,Broz2024b,Marsset2024}. Major family-forming collisions may also produce temporally variable impact fluxes on the terrestrial planets. For example, dynamical and collisional modeling has associated the formation of the Eulalia family approximately $800$ Myr ago with a prolonged episode of enhanced bombardment of the Moon and the terrestrial planets \citep{Bottke2026}. At much earlier epochs, the survival, dispersion, and inferred formation times of ancient or primordial families can provide constraints on the dynamical excitation of the main belt and on the timing of the giant-planet orbital instability \citep{Delbo2017,Delbo2019,Ferrone2023}. Links between asteroid families and meteorite classes provide an additional chronometer: the proposed association between the Athor family and EL enstatite chondrites has, for instance, been used to argue for an instability occurring $60$–$100$ Myr after the beginning of Solar System formation \citep{Avdellidou2022,Avdellidou2024}, although the strength of this timing constraint remains debated \citep{Izidoro2024}.

Family classification based exclusively on proper orbital elements, however, has proven to have a number of limitations. Old families can diffuse and become unrecognizable as a consequence of Yarkovsky-driven semi-major axis drift, resonant transport, and chaotic diffusion, making their members difficult to recover using a purely local clustering method \citep{Walsh2013, Delbo2017, Carruba2018, Ferrone2023}. Moreover, resonances can separate physically related populations in proper-element space or remove portions of a family altogether \citep{Broz2013, Carruba2018, BrozMorbidelli2019}. Over time, collisions can also remove a significant fraction of the smallest members from the family. Conversely, unrelated background objects can be led to approach and become dynamically linked to a family.

The existence of family interlopers has long been known to be unavoidable \citep{Migliorinietal95}, and the chaining behavior of the hierarchical clustering method, in the absence of further information, may erroneously merge adjacent or partially overlapping populations \citep{Zappala1995, Masiero2013, Radovic2017, Balossi2024}. Young collisional clusters can also remain embedded within older families and occupy nearly the same region in the proper-element space \citep{Nesvorny2002, Nesvorny2003, Nesvorny2006a, Novakovic2022}.

Physical information can help resolve some of these ambiguities. Family members are generally expected to have compositions compatible with a common parent body, although variations can arise from parent-body differentiation, surface heterogeneity, space weathering, regolith properties, observational uncertainties, or the presence of genuine interlopers \citep{Cellino2002, MotheDiniz2005, Parker2008, Masiero2013, DeMeoCarry2014}. Reflectance spectra, broadband colors, geometric albedoes, diameters, and rotational properties have therefore been used together with proper elements to identify interlopers, recover family halos, distinguish overlapping populations, and improve estimates of family size distributions and ages \citep{MotheDiniz2005, Parker2008, Masiero2013, Carruba2013, Milani2014, Balossi2024}. Recent work using \gaia Data Release 3 spectra has demonstrated in particular that homogeneous visible reflectance spectra can identify candidate family members missed by dynamical clustering methods and, conversely, can distinguish among independent populations that may have been erroneously linked to a family \citep{DR3-DPACP-89, Delbo2023, Balossi2024, Galinier2024}.

The \gaia mission provides astrometric, photometric, and spectro-photometric observations of Solar System objects obtained by one single, dedicated, space-based observing system \citep{DR1-DPACP-18, DR1-DPACP-8, DR2-DPACP-32, DR3-DPACP-150, DR3-DPACP-89}. \gaia Data Release 3 included epoch astrometry for more than 150,000 Solar System objects and mean visible reflectance spectra for approximately 60,000 asteroids \citep{DR3-DPACP-150, DR3-DPACP-89}. The published spectra cover approximately the $374$–$1034$~nm interval and have already been used to investigate asteroid taxonomy, family compositions, space-weathering trends, and links between asteroid populations and meteorites \citep{DR3-DPACP-89, TinautRuano2023, Delbo2023, TinautRuano2024, Balossi2024, Galinier2024}.

\gaia Data Release 4~\citep{DR4-DPACP-297} will extend this framework by providing a longer observational baseline and substantially larger and improved Solar System data products \citep{DR4-DPACP-271,DR4-DPACP-262}. In this work, we combine \gaia DR4 epoch astrometry with the available ground- and space-based astrometric observations from the Minor Planet Center (MPC)\footnote{\url{https://minorplanetcenter.net/}} to obtain a homogeneous set of orbital solutions for objects in four pre-selected asteroid family regions. These orbital solutions are then used to compute a new, consistent set of synthetic proper elements. We combine the resulting dynamical information together with \gaia DR4 reflectance spectra and other available physical properties, including photometric and rotational evidence whenever available.

Our objective is not to redefine asteroid families solely from spectrophotometry, but to investigate how homogeneous \gaia DR4 spectra, combined with newly computed proper elements and updated orbital solutions, can improve family identification and age determination.

We investigate four regions selected to represent different problems in asteroid family identification. These regions surround the Eos family, the Koronis family and its embedded Karin cluster, the Massalia family, and a volume containing the Henan and other L-class asteroids. These regions were not selected to provide a representative census of main-belt families. Instead, each one constitutes a distinct test of the extent to which improved orbits, newly computed proper elements, and homogeneous physical information can refine family identification and age determination.

In Sect.~\ref{sec:family_selection} we present our family selection with the motivations behind each family. In Sect.~\ref{sec:data}, we present the data used to perform the analysis, the selection of the four dynamical regions, the observations, and spectra. In Sect.~\ref{sec:methods} we describe the calculation of the proper orbital elements we performed, the application of the Hierarchical Clustering method, the determination of the age of each family and the analysis of each dynamical regions from a spectrophotometric point of view. The results are presented in Sect.~\ref{sec:results}, with the conclusions highlighted in Sect.~\ref{sec:conclusions}.

\section{Family selection}
\label{sec:family_selection}

The family whose largest member is (221) Eos is a large and dynamically evolved outer-main-belt family whose inventory appears to be dominated by asteroids belonging to the relatively unusual $K$ taxonomic class \citep{MotheDiniz2005, Vokrouhlicky2006a, Broz2013, BrozMorbidelli2019}. Its structure has been strongly modified by Yarkovsky-driven drift and interactions with nearby mean-motion and secular resonances \citep{Vokrouhlicky2006a, Broz2013, BrozMorbidelli2019}. A broad population of spectrally compatible objects surrounding the classical family core has been interpreted as an Eos halo produced by the escape of members from the core through thermal drift and resonant transport \citep{Broz2013}.
The existence of a small number of objects currently trapped in the 9:4 mean-motion resonance with Jupiter is also well known \citep{Zappalaetal2000}. The region also shows evidence of an internal collisional structure, including a young subfamily formed by the secondary disruption of an Eos member \citep{Tsirvoulis2019}. Eos therefore provides a test of our ability to characterize an extended halo, resonantly displaced members, interlopers, and possible substructures within a well-established family.

The (158) Koronis region contains both the old Koronis family and the much younger Karin cluster embedded within it \citep{Nesvorny2002, Nesvorny2003, Nesvorny2006a, Milani2014}. The Karin cluster was identified through the convergence of the secular orbital angles of its members during backward orbital integration and has a formation age of approximately $5.8$~Myr \citep{Nesvorny2002, Nesvorny2003}. Its young age has made it a particularly important laboratory for studying asteroid-family formation, Yarkovsky drift, collisional evolution, and the spectral alteration of asteroid surfaces due to space weathering \citep{NesvornyBottke2004, Nesvorny2006a, Vernazza2009, Cellinoetal2010, Carruba2016}. The coexistence of the Karin cluster with the older Koronis population provides a controlled case for testing whether dynamical and physical information can separate collisional populations with similar compositions and strongly overlapping orbital distributions.

The (20) Massalia family is a low-inclination inner-main-belt family with an ordinary-chondrite-like composition \citep{Strom2021, Marsset2024}. Its dynamical and size distributions have recently been interpreted as evidence for at least two collisional episodes: an ancient family-forming event and a substantially younger secondary event associated with the disruption of material on or near (20) Massalia \citep{Marsset2024}. Massalia has also been proposed as the source of the prominent influx of ordinary L-chondritic material recorded approximately $466$~Myr ago and as an important contributor to the present-day L-chondrite meteorite flux \citep{Heck2017, Schmitz2019, Marsset2024}. This region allows us to investigate whether the proposed collisional components can be distinguished through analysis of their proper elements, spectra, size distributions, and other physical properties.

The central-main-belt region surrounding (2085) Henan presents a different classification problem. Several sizable asteroids belonging to the taxonomic L-class, including (460) Scania, (2085) Henan, and (2354) Lavrov, are present in this region, but classifications obtained with different dynamical catalogs and hierarchical-clustering implementations do not provide a unique scenario \citep{Devogele2018, Balossi2024, Balossi2025}. The L taxonomic class defined by \citet{2009Icar..202..160D} is interesting, because, according to \citet{Devogele2018}, it seems to include a large fraction, if not all, of the currently identified Barbarian asteroids. Barbarians, named after after the prototype (234) Barbara \citep{Cellinoetal2006}, exhibit rare polarimetric properties and unusual spectral reflectances, which suggest that they include in their compositions unusually high amounts of very refractory compounds (Calcium Aluminum-rich inclusions, CAIs) that are found in very primitive meteorites. This may suggest particular formation histories for these asteroids.

\gaia spectra are particularly valuable in this region because L-class objects found by ground-based spectrophotometric surveys are uncommon. As a consequence, \gaia spectrophotometric observations can provide very useful, independent compositional constraints on family membership \citep{Devogele2018, Balossi2024}. Recent analyses combining \gaia spectra, taxonomy, polarimetry, spin properties, V-shape searches, and dynamical simulations have identified a diffuse and ancient L-class family associated with (460) Scania, while highlighting some possible, but unclear relationships among Scania, Henan, Lavrov, and previously identified dynamical groups \citep{Balossi2025}. The region therefore provides a test of whether \gaia DR4 physical information can clarify family memberships in a dynamically overlapping and highly dispersed population.

\section{Data}
\label{sec:data}

Our analysis combines \gaia Data Release 4 astrometry and reflectance spectra~\citep{DR4-DPACP-297, DR4-DPACP-262, DR4-DPACP-286, DR4-DPACP-271, DR4-DPACP-282},  with ground- and space-based astrometric observations and ancillary physical properties from MPC and JPL Small Body Database~\footnote{\url{https://ssd.jpl.nasa.gov/tools/sbdb_lookup.html\#/}}. We first defined broad samples surrounding the (221) Eos, (158) Koronis–Karin, (20) Massalia, and (2085) Henan – (460) Scania family regions. The observations~\citep{DR4-DPACP-262} for all objects within these regions were collected and used to derive homogeneous orbital solutions and new proper elements, as described in Sect.~\ref{sec:methods}. \gaia spectra~\citep{DR4-DPACP-282, DR4-DPACP-271} and complementary physical properties were subsequently associated with the dynamically selected objects.

\subsection{Selection of the four dynamical regions}
\label{sec:region_selection}

We selected four regions of the main asteroid belt containing the (221) Eos family, the (158) Koronis family and the embedded Karin cluster, the (20) Massalia family, and the L-type population surrounding (2085) Henan and (460) Scania. The initial samples were defined on the basis of previously published asteroid-family classifications. For each region, we first collected objects associated with the relevant family in the catalogs of \citet{Milani2014}, \citet{Nesvorny2026}, and, where applicable, \citet{Balossi2024}. 

\begin{figure*}[htb!]
    \centering
    \includegraphics[width=\linewidth]{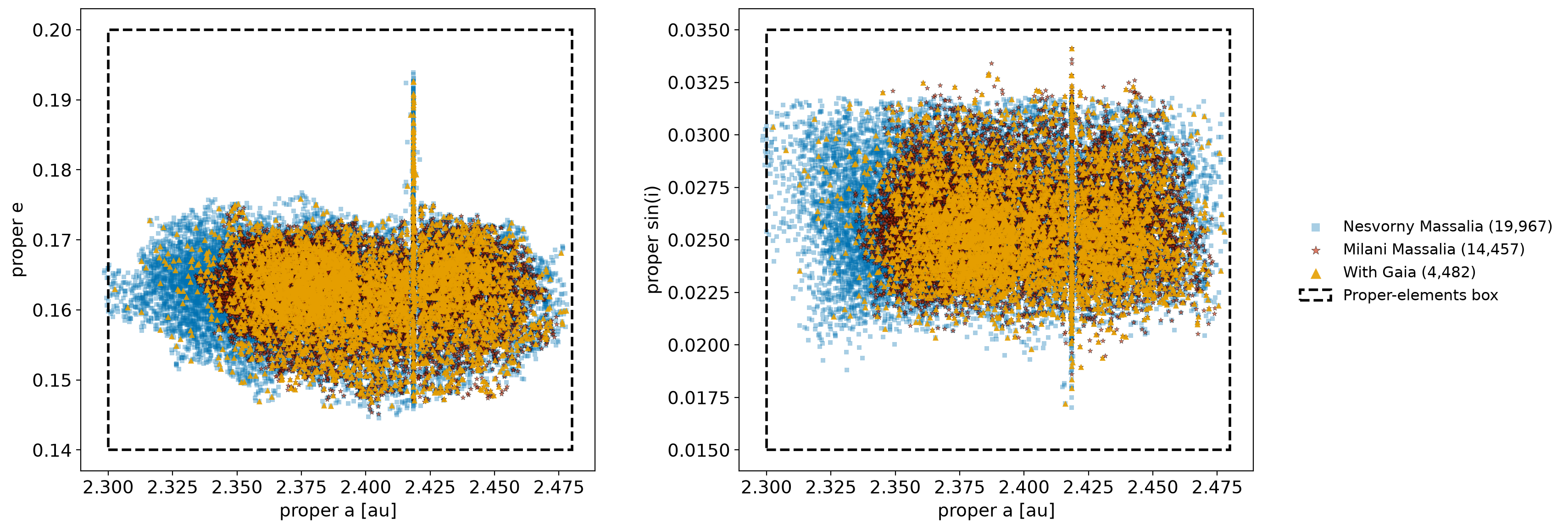}
    \includegraphics[width=\linewidth]{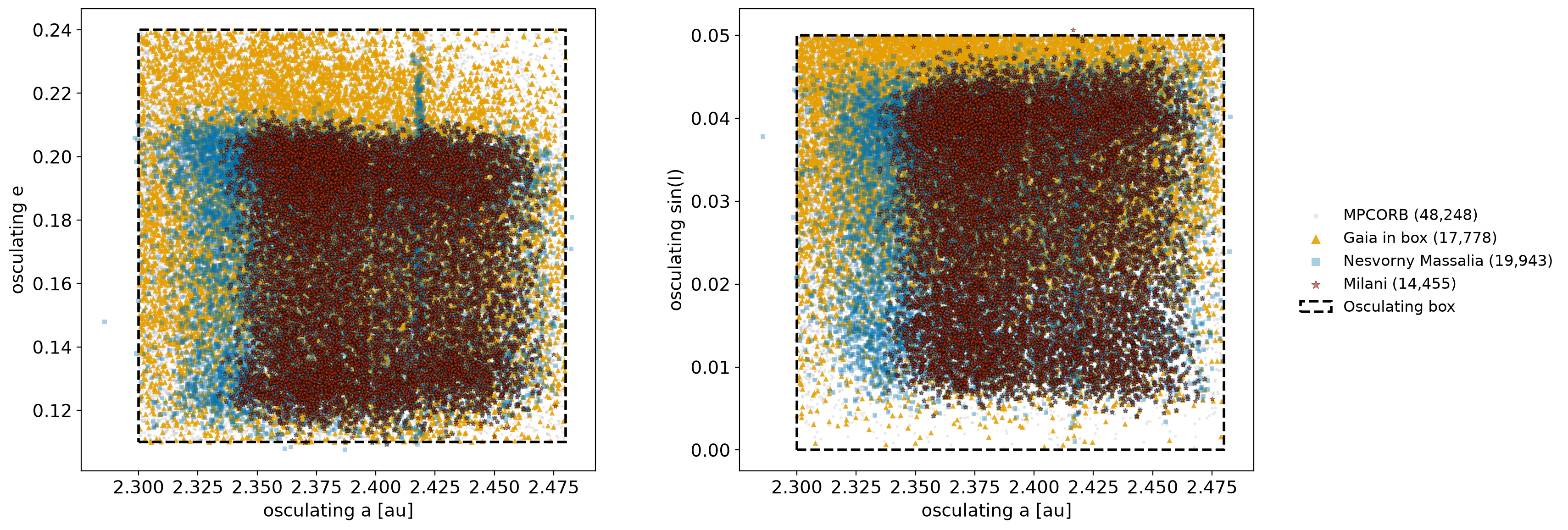}
    \caption{Top: Proper-element distribution of members of the (20) Massalia family identified by \citet{Milani2014} (red stars) and \citet{Nesvorny2026} (blue squares). Bottom: Distribution of the same objects in osculating-element space. In both panels, orange points indicate objects included in \gaia DR4, and the black dashed lines mark the boundaries of the adopted selection box. Gray points in the bottom panel represent objects in the MPC database but not in \gaia DR4.}
    \label{fig:selection_boxes}
\end{figure*}

We then examined the distribution of these previously classified members in osculating element space. On the basis of these distributions, we defined a $\Delta a \times \Delta e \times \Delta \sin i$ selection region around each family using limits in osculating semi-major axis $a$, eccentricity $e$, and sine of inclination $\sin i$. The boundaries were chosen to include the known family members, possible nearby structures, and a representative portion of the local background population. The adopted limits for the four regions are reported in Table~\ref{tab:selection_boxes}, while the selection for the (20) Massalia region is illustrated in Fig.~\ref{fig:selection_boxes}. 

The selection volumes were deliberately chosen to extend beyond the nominal boundaries of the previously identified families. They therefore include dense family cores, their possible halos and substructures, and a representative sample of the local background population.

This approach allowed us to recompute the dynamical classification without assuming the correctness of previous family memberships, and to search for objects dynamically separated but physically compatible with the families. We first derived the dynamical classification from the newly computed proper elements (Sect.~\ref{subsec:proper_elements}) and, at the same time, examined the physical coherence of the resulting populations using the available spectra (Sect.~\ref{subsec:spectra_methods}). This separation allowed us to independently quantify the effects of the revised orbital information and of the \gaia physical properties on the family classifications. We then combined both dynamical and physical properties to perform a comprehensive study of the four selected families and to determine their ages.

\begin{table*}
\centering
\caption{Selection parameters for the four family regions. The table lists the family designation, the boundaries of the selected region in osculating-element space, the total number of objects in each region, and the total number of known objects in \gaia DR4 for the same regions.}
\label{tab:selection_boxes}
\begin{tabular}{llrr}
\hline
Family &
Box limits &
$\#$ of objects in the box &
$\#$ of objects in \gaia DR4 \\
\hline
(221) Eos            & 
\begin{tabular}{@{}r@{\;}c@{\;}l@{}}
$a\;(\mathrm{au})$ & = & $[2.94,\,3.30]$ \\
$e$                & = & $[0.00,\,0.20]$ \\
$\sin I$           & = & $[0.10,\,0.25]$
\end{tabular}
  & $204\,637$ & $48,892$ \\
(158) Koronis & 
\begin{tabular}{@{}r@{\;}c@{\;}l@{}}
$a\;(\mathrm{au})$ & = & $[2.82,\,2.99]$ \\
$e$                & = & $[0.00,\,0.15]$ \\
$\sin I$           & = & $[0.01,\,0.07]$
\end{tabular}
& $25\,508$ & $6,470$ \\
(20) Massalia       & 
\begin{tabular}{@{}r@{\;}c@{\;}l@{}}
$a\;(\mathrm{au})$ & = & $[2.30,\,2.48]$ \\
$e$                & = & $[0.11,\,0.24]$ \\
$\sin I$           & = & $[0.00,\,0.05]$
\end{tabular}
& $17\,778$ & $66\,026$ \\
(2085) Henan – (460) Scania  & 
\begin{tabular}{@{}r@{\;}c@{\;}l@{}}
$a\;(\mathrm{au})$ & = & $[2.52,\,2.80]$ \\
$e$                & = & $[0.00,\,0.14]$ \\
$\sin I$           & = & $[0.00,\,0.11]$
\end{tabular} & $116\,133$ & $26\,324$ \\
\hline
\end{tabular}
\end{table*}

\subsection{Observations}
\label{sec:observations}

\gaia observes Solar System objects during their transits across the focal plane, providing epoch astrometry, photometry, and spectrophotometry within a common instrumental and reference-frame system \citep{DR1-DPACP-18, DR1-DPACP-8, DR4-DPACP-262}. \gaia DR4 is based on the first $66$ months of mission observations and provides a longer observational baseline and more objects than both \gaia DR3 and \gaia Focus Product Release (FPR)~\citep{DR4-DPACP-262, FPR-DPACP-199}.

For each object in the four selected regions, we retrieved the \gaia DR4 Solar System observations. The \gaia astrometric data consists of individual observations at known epochs, accompanied by the information required to reconstruct their astrometric uncertainties and correlations~\citep{DR4-DPACP-262, DR4-DPACP-215, DR4-DPACP-297}. For every object in the initial samples, we also retrieved the available astrometric observations and corresponding orbits from the Minor Planet Center database on the week of June 22nd, 2026. The data-set includes observations obtained by ground-based optical surveys and follow-up facilities, together with space-based astrometry where available. We also downloaded radar data from JPL when available.

\subsection{Spectra}
\label{sec:spectra_data}

The first catalog of SSOs reflectance spectra published by \gaia during the third data release in 2022 \citep{DR3-DPACP-89} contains more than $60\,000$ spectra and has been a milestone for the study of asteroid family \citep{Galinier2024,Balossi2024,Carruba2024,Avdellidou2025,Chavan2025,Bhat2026}.
The \gaia DR4 includes more than $100\,000$ mean reflectance spectra of SSOs and, for the first time, a taxonomy of the full set of objects defined on those mean reflectance spectra using an unsupervised clustering (i.e. no prior, no external data) \citep{DR4-DPACP-271}. This release represents a significant advancement over its predecessor both in terms of quantity and quality of data. Known systematic issues such as the near-ultraviolet (NUV) reddening introduced by the choice of solar analogue stars \citep{TinautRuano2023}, or artefacts in the BP/RP transition region that can impact DR3 reflectance spectra were extensively studied for this release \citep{DR4-DPACP-271}. Nevertheless, residual reddening in the RP band, though mitigated, persists. The quality of the spectra and in particular of the wavelength bands strongly depends on the signal-to-noise ratio (S/N) and on the features of the spectra (i.e. taxonomic class). The use of a validation flag assessing the quality of each spectral band appears relevant, even if some bad cases remain incorrectly identified.
Filtering steps have also been implemented to produce the mean reflectance spectra of SSOs, resulting in a number of asteroids with reflectance spectra lower than the number of asteroids with astrometry and photometry data.

The \gaia DR4 taxonomic classification built on the full survey identifies 33 distinct classes, with membership probabilities provided for each object in the DR4. These probabilities are particularly valuable to solve ambiguities between multiple candidate classes. While the major complexes (S, C, and X) are generally well constrained, some rarer taxonomic types (e.g., A, B, K, L) exhibit degeneracies within specific \gaia classes, requiring identification not only through the highest-probability class but also via consideration of the second most likely assignment. The class membership probability is also sensitive to the S/N of the spectra; consequently, objects with low S/N -- typically corresponding to fainter sources -- exhibit a broader dispersion across multiple classes, resulting in less reliable classifications \citep[see][for further detail]{DR4-DPACP-271}.
In this work, we directly used the \gaia DR4 taxonomic classifications without inspecting the individual mean reflectance spectra of the objects. Because the reliability of the classification depends on the spectral signal-to-noise ratio (S/N), this approach naturally restricts the analysis to objects with spectra of sufficient quality to be assigned to a known taxonomic class. For a more detailed analysis of individual asteroid families, however, direct inspection of the quality and characteristics of each spectrum would be recommended.

\section{Methods}
\label{sec:methods}

\subsection{Proper elements}
\label{subsec:proper_elements}

Proper elements provide a representation of an asteroid’s long-term dynamical state in which the short-period variations affecting the osculating orbital elements are largely removed. The proper semi-major axis $a_{\rm p}$, proper eccentricity $e_{\rm p}$, and proper inclination $i_{\rm p}$ are therefore the natural coordinates for identifying collisional families and studying their dynamical structure \citep{MilaniKnezevic1990, MilaniKnezevic1994, KnezevicMilani2000, KnezevicMilani2003, Milani2014}.

For this work, we computed a new homogeneous set of proper elements for all asteroids included in \gaia DR4 for the selected families. Instead of using orbital solutions available in external catalogs, we first recomputed the orbit of each object by combining their \gaia DR4 epoch astrometry with all the available ground- and space-based astrometric observations. The resulting orbital solutions were then used as the initial conditions for the numerical computation of the proper elements.

Previous \gaia Solar System releases have demonstrated that \gaia astrometry alone can provide highly accurate orbital solutions for a large number of asteroids \citep{DR3-DPACP-150, FPR-DPACP-199}. However, these solutions have been based so far on the comparatively short time interval covered by \gaia observations. In the present analysis, the \gaia measurements are combined with the complete available observational history of each object. This preserves the high precision of \gaia astrometry while taking advantage of the substantially longer observational arcs provided by historical and contemporary ground- and space-based measurements. In this work is therefore presented the first homogeneous computation of proper elements based on orbital solutions obtained by combining \gaia epoch astrometry with all other available astrometric observations. The proper elements are published in the {\tt gaiadr4.asteroid\_family\_proper\_elements} table available through the \gaia Archive. The table contains the newly determined proper elements, together with the asteroid family memberships derived in this work.

The orbital fit process applied to each asteroid has already been extensively described in previous papers~\citep{DR2-DPACP-32, DR3-DPACP-150, FPR-DPACP-199}. Observations rejected during the iterative differential-correction procedure were not included in the final orbital solution. The fitted state vectors and covariance matrices were propagated to the current MPC standard epoch, June 09, 2026, before the proper-element computation.

Synthetic proper elements were computed through numerical integration of the fitted orbits followed by digital filtering and frequency analysis \citep{KnezevicMilani2000, KnezevicMilani2003}. Each orbit was integrated over 2 Myr (1 Myr backward and 1 Myr forward) for the inner Main Belt and 2 Myr backward and 10 Myr forward for the outer Main Belt, using the \emph{orbfit} code adapted to handle \gaia observations, with an output interval of 100 years for the inner Main Belt and 200 years and 500 years for the outer Main Belt. Short-period perturbations were removed according to \citep{KnezevicMilani2000, KnezevicMilani2003}, and the proper eccentricity and inclination were determined from the amplitudes of the corresponding free secular terms. The proper semi-major axis was obtained from the filtered semi-major axis series.

\subsection{Application of the Hierarchical Clustering method}
\label{sec:HCM}
\begin{figure}[htb!]
    \centering
    \includegraphics[width=\linewidth]{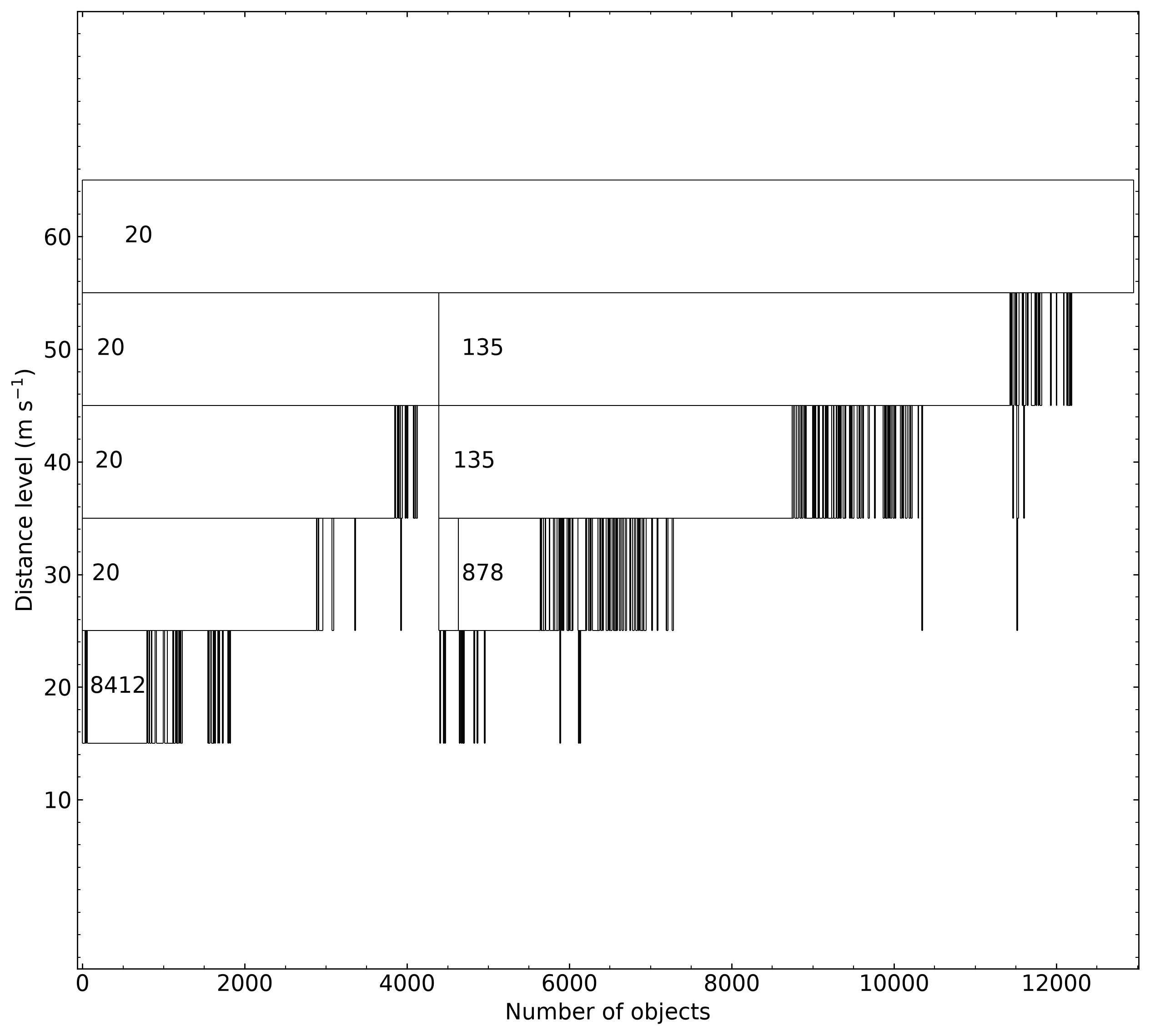}
    \caption{Stalactite diagram for the Massalia region considered in this paper.}
    \label{fig:stalactite_Massalia}
\end{figure}

For each of the four regions considered in this work, we analyzed the clustering of asteroids in proper-element space using the classical Hierarchical Clustering Method (HCM; \citealt{Zappala1990,Zappala1994,Zappala1995}), adopting the standard metric described in Section~\ref{Intro}. The resulting cluster hierarchy is conveniently represented by the so-called stalactite diagrams, which display how clusters merge or fragment as the mutual-distance cutoff varies. Figure~\ref{fig:stalactite_Massalia} shows the example of the Massalia region. 

At a cutoff of approximately $60,\mathrm{ms^{-1}}$, the Massalia region is dominated by a single cluster associated with (20) Massalia. At smaller cutoff values, this cluster progressively fragments, while additional clusters, such as the (135) Hertha family, become distinct. Throughout this work, only clusters containing at least 20 members are shown.

\subsection{Family age determination}
\label{subsec:family_methods}

The ages of the asteroid families were estimated using an improved version of the method introduced by \citet{Spoto2015}, which exploits the size-dependent dispersion of family members produced by the Yarkovsky effect. Following the formation of a family, the proper semi-major axes of its members evolve because of the secular thermal acceleration. Since the magnitude of the Yarkovsky drift is approximately inversely proportional to the asteroid diameter, smaller fragments undergo larger changes in proper semi-major axis than larger bodies. Consequently, an evolved family develops a characteristic V-shaped distribution in the plane of proper semi-major axis, ($a_{\mathrm{p}}$), and inverse diameter, ($1/D$).

The diameters of the family members were estimated from their absolute magnitudes using the classical formula
\begin{equation*}
D = \frac{1329}{\sqrt{p_V}},10^{-H/5},
\end{equation*}
where $H$ is the absolute magnitude and $p_V$ is the visible geometric albedo. To obtain a homogeneous set of diameter estimates, we assumed a common geometric albedo for all members of a given family. This value was derived from the mean of the available WISE/NEOWISE \citep{Mainzer2019} albedo measurements for the family members. For objects with multiple NEOWISE~\citep{Mainzer2019} measurements, we computed the inverse-variance-weighted mean:
\begin{equation*}
{\bar{p}V} =
\frac{
\sum_{i=1}^{N} p_{V,i} / \sigma_i^2}
{\sum_{i=1}^{N} 1 / \sigma_i^2}
\end{equation*}
with the associated uncertainty, so that smaller uncertainties were assigned larger statistical weights:
\begin{equation*}
{\sigma_{\bar{p}V}} =
\sqrt{\frac{1}{\sum_{i=1}^N 1 / \sigma_{i}^2} }.
\end{equation*}

This procedure assumes that individual measurements are statistically independent. If some catalog entries correspond to alternative thermal-model solutions or share common systematic uncertainties, the formal weighted uncertainty may underestimate the true uncertainty. Nevertheless, the uncertainty associated with the adopted mean family albedo was propagated through the diameter estimates and subsequently included in the family-age determination. In Sect.~\ref{sec:results}, we report the mean albedo selected for each family.

Each family was then divided into an inner and an outer side relative to its center in proper semi-major axis. The boundaries of the two sides of the V-shape were fitted independently with straight lines in the ($a_{\mathrm{p}}$,$1/D$) plane.

To identify the family boundaries, the ($1/D$) range was divided into bins containing approximately comparable numbers of members. For each bin, the object with the minimum proper semi-major axis was selected on the inner side, while the object with the maximum proper semi-major axis was selected on the outer side. These boundary points were fitted using a weighted least-squares procedure. The weights account for the uncertainties in the inferred diameters, including contributions from the uncertainties in the absolute magnitudes and in the adopted family albedo. An iterative outlier-rejection procedure was applied to reduce the influence of interlopers and objects that do not trace the dynamical boundary of the family.

The inverse slopes of the fitted boundaries measure the accumulated semi-major axis displacement of the family members. They are converted into ages by scaling the measured Yarkovsky drift of the near-Earth asteroid (99942) Apophis. Apophis was selected because its transverse non-gravitational acceleration has been determined with high precision from optical and radar astrometry \citep{Farnocchia2013Apophis,PerezHernandez2022}, providing a well-constrained empirical reference. The maximum drift expected for each family is obtained by rescaling the Apophis value according to the representative physical and orbital properties of the family, including diameter, bulk density, Bond albedo, semi-major axis, eccentricity, and spin-axis obliquity.

The uncertainty in the family age is obtained by propagating the uncertainties associated with both the V-shape fit and the Yarkovsky calibration. This represents an improvement over the approach adopted by \citet{Spoto2015}, in which a fixed fractional uncertainty between 0.2 and 0.3 was assigned to the calibration. Here, instead, the uncertainty is computed individually for each family from the uncertainties in the measured Yarkovsky drift of Apophis and in the physical and orbital parameters entering the scaling relation. Assuming that the different contributions are independent, they are propagated using a first-order approximation, as in Eq.\ref{eq:approximation}

\begin{equation}
\label{eq:approximation}
\left(\frac{\sigma_t}{t}\right)^2
=
\left(\frac{\sigma_C}{C}\right)^2
+
\left(
\frac{\sigma_{da/dt_{\mathrm{max}}}}
     {\left|{da/dt}_{\mathrm{max}}\right|}
\right)^2 
\end{equation}
where $t$ is the family age computed as:
\begin{equation}
t = \frac{C}{\left|da/dt_{\mathrm{max}}\right|},
\end{equation}
with $C$ being the inverse slope and $da/dt_{\mathrm{max}}$ being the calibrated maximum Yarkovsky drift~\citep{Spoto2015}.

The uncertainty in the inverse slope of the fitted V-shape is then combined in quadrature with the uncertainty in the calibrated Yarkovsky drift (Eq.~\ref{eq:uncertainties}). This provides a family-specific uncertainty estimate that reflects the quality of both the boundary determination and the adopted physical parameters. In the families considered here, the uncertainty budget is generally dominated by the adopted bulk density, while the contributions from the proper orbital elements and Bond albedo are comparatively small.

\begin{align}
\label{eq:uncertainties}
\sigma_{t,\mathrm{fit}}
&=
\left|
\frac{\sigma_C}{{da/dt}_{\mathrm{max}}}
\right|, \\
\sigma_{t,\mathrm{cal}}
&=
\left|
\frac{C\,\sigma_{{da/dt}_{\mathrm{max}}}}
     {{da/dt}_{\mathrm{max}}^2}
\right|, \\
\sigma_t
&=
\sqrt{
\sigma_{t,\mathrm{fit}}^2
+
\sigma_{t,\mathrm{cal}}^2
}.
\end{align}

For the uncertainty due to the calibration, we used the following equation:
\begin{align}
\left(
\frac{\sigma_{{da/dt}_{\mathrm{fam}}}}
     {\left|{da/dt}_{\mathrm{fam}}\right|}
\right)^2
={}&
\left(\frac{\sigma_{{da/dt}_{0}}}{\left|{da/dt}_{0}\right|}\right)^2
+
\left(\frac{\sigma_{D_{0}}}{D_{0}}\right)^2
+
\left(\frac{\sigma_{\rho_{0}}}{\rho_{0}}\right)^2
+
\left(\frac{\sigma_{\rho_{\mathrm{fam}}}}{\rho_{\mathrm{fam}}}\right)^2
\nonumber\\
&+
\left(\frac{\sigma_{1-A_{0}}}{1-A_{0}}\right)^2
+
\left(\frac{\sigma_{1-A_{\mathrm{fam}}}}{1-A_{\mathrm{fam}}}\right)^2
+
\frac{1}{4}
\left(\frac{\sigma_{a_{0}}}{a_{0}}\right)^2
\nonumber\\
&+
\frac{1}{4}
\left(\frac{\sigma_{a_{\mathrm{fam}}}}{a_{\mathrm{fam}}}\right)^2
+
\left(
\frac{2e_{0}\sigma_{e_{0}}}{1-e_{0}^{2}}
\right)^2
+
\left(
\frac{2e_{\mathrm{fam}}\sigma_{e_{\mathrm{fam}}}}
     {1-e_{\mathrm{fam}}^{2}}
\right)^2
\nonumber\\
&+
\left(\tan\phi_{0}\,\sigma_{\phi_{0}}\right)^2 .
\end{align}
where the subscript $0$ refers to Apophis, and  $D_{\mathrm{fam}}=1$ km because the V-shape calibration is expressed for a 1-km object. 
All the values used for the Yarkovsky calibration are reported in Table~\ref{tab:calibration_parameters}. 

\subsection{Spectra and taxonomic class}
\label{subsec:spectra_methods}

Using the \gaia DR4 taxonomic scheme described in \cite{DR4-DPACP-271}, we analyzed the asteroid families embedded in each dynamical region selected and described in Sect.~\ref{sec:family_selection} and \ref{sec:region_selection}. The \gaia DR4 taxonomic scheme is based on unsupervised clustering methods, and it identifies 33 spectral classes, numbered from 1 to 33 \citep{DR4-DPACP-271}. The classification algorithm provides a taxonomic pair (primary membership, secondary membership), indicating the best two spectral classes to which an asteroid belongs to. Considering the pair has been found more informative about an asteroid's spectrum than considering only the primary membership, especially for rare taxonomic classes such as the K- or L-class.

In the \gaia DR4 taxonomic scheme, S-complex objects are mostly contained in pairs (3,4), (4,3), (3,11), (11,3), (3,13), (13,3),(11,4),(4,11), (3,26), (11,30) and (30,11). The X-complex is mostly encompassed in classes (15,28) and (28,15), and the C-complex best corresponds to classes (28,9) and (9,28). A large portion of dark B-type objects are classified in classes (29,9) and (9,29), and hydrated Ch-type asteroids are mostly found in pair (9,28). The C- and X-complex show some level of mixing in pairs (28,9) and (28,15).

Regarding the rarer taxonomic classes relevant for the families studied here, the class 13 best represents L-type objects, more specifically the taxonomic pair (13,5). This taxonomic pair shows a slight contamination from D-types, that are otherwise mostly found in class (5,13). K-type asteroids, on the other hand, are most reliably found in classes (15,3), (13,15), (15,13) and (15,11), with some K-types lost in the S-complex class (3,11). In the following, we will refer to these taxonomic pairs in the analysis of the families. For more details about the classification algorithm, see \cite{DR4-DPACP-271}.

We analyzed the families containing the largest amount of objects in each region according to the catalog of \cite{Nesvorny2026} and we compare them to the family members found in this paper, using the proper semi-major axis defined in Sect.\ref{subsec:proper_elements}. The results are described in the following Sect.~\ref{sec:results}.

\section{Results}
\label{sec:results}

\subsection{(221) Eos}
\label{sub:results_eos}

The box around the family of (221) Eos contains $48,688$ objects with \gaia DR4 observations for which we successfully computed proper elements (see Sect.~\ref{subsec:proper_elements}). 
\begin{figure}[htb!]
    \centering
    \includegraphics[width=\linewidth]{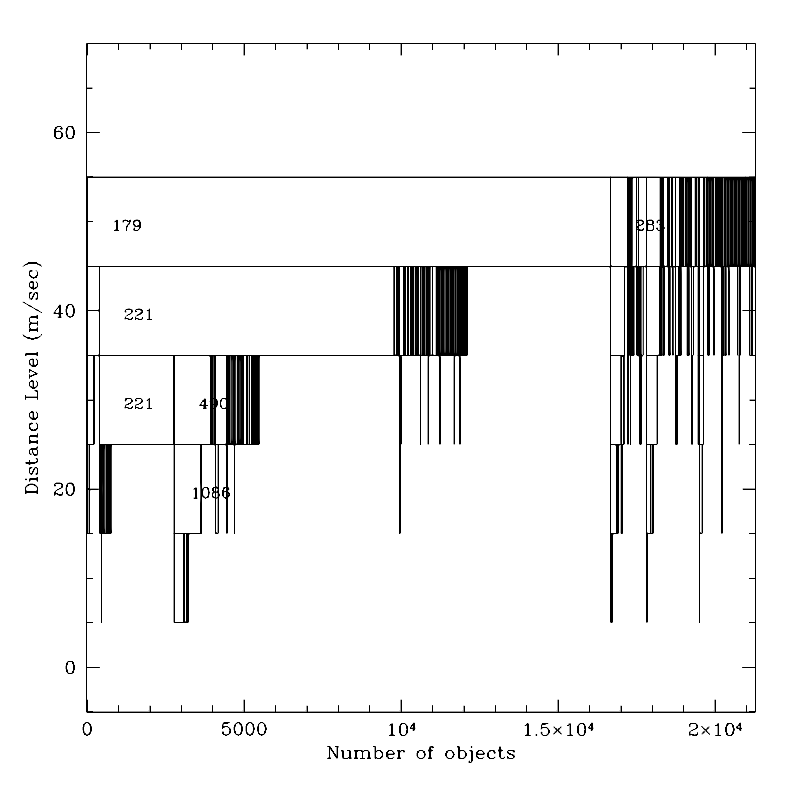}
    \caption{Stalactite diagram for the Eos region considered in this paper.}
    \label{fig:stalactite_Eos}
\end{figure}  

Figure~\ref{fig:stalactite_Eos} shows the corresponding stalactite diagram. The hierarchical clustering method identifies the Eos family at a cutoff velocity of approximately $30$ ms$^{-1}$, while the family becomes fully connected at about $40$ ms$^{-1}$. Increasing the cutoff velocity to $50$ ms$^{-1}$ causes the Eos family to merge with a larger dynamical complex whose lowest-numbered member is (179) Klytaemnestra. This behavior is consistent with the close dynamical proximity of the two groups and illustrates how the choice of cutoff velocity affects the separation of neighboring families.

\begin{figure*}[htb!]
    \centering
    \includegraphics[width=\linewidth]{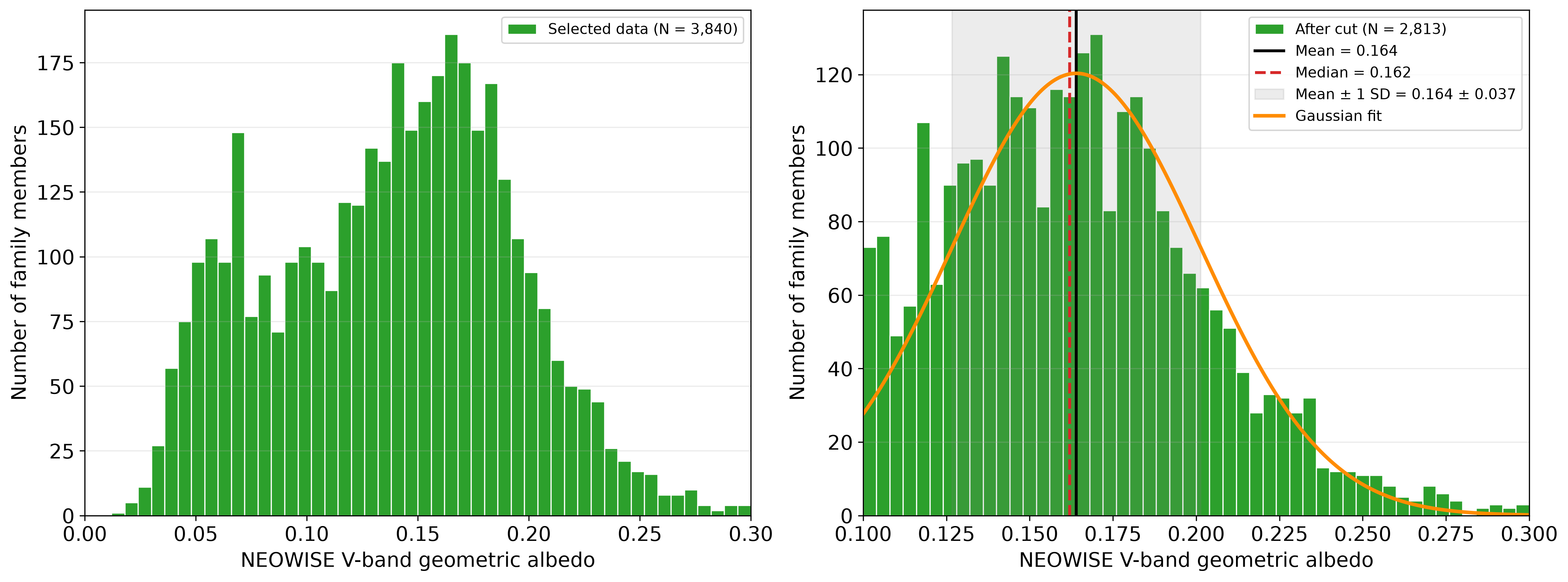}
    \caption{Histogram of the WISE/NEOWISE geometric albedoes for the dynamical members of the (221) Eos family. The left panel shows the full albedo distribution, while the right panel shows the distribution after excluding the low-albedo population. The orange curve represents the best-fitting Gaussian distribution used to determine the representative family albedo.}
    \label{fig:eos_neowise}
\end{figure*}

The distribution of NEOWISE geometric albedoes \cite{Mainzer2019} for the (221) Eos family exhibits a clear bimodality, with one population at lower albedoes and a second centered around the albedo of (221) Eos. We therefore select the interval associated with the latter population to compute the representative family albedo. The cut and all the albedo parameters are reported in Table~\ref{tab:mean_albedo} and they are visible in Fig.~\ref{fig:eos_neowise}.

In the selected dynamical region surrounding the (221) Eos family, $10\,369$ objects have a spectrum in \gaia DR4, of which $4\,070$ have a signal-to-noise ratio S/N$\geq20$. According to the family catalog of \cite{Nesvorny2026}, this region contains $2\,823$ members of the (221) Eos family, 359 members of the (10) Hygiea family, and 219 members of the (490) Veritas family.

\begin{figure}[htb!]
    \centering
    \includegraphics[width=\linewidth]{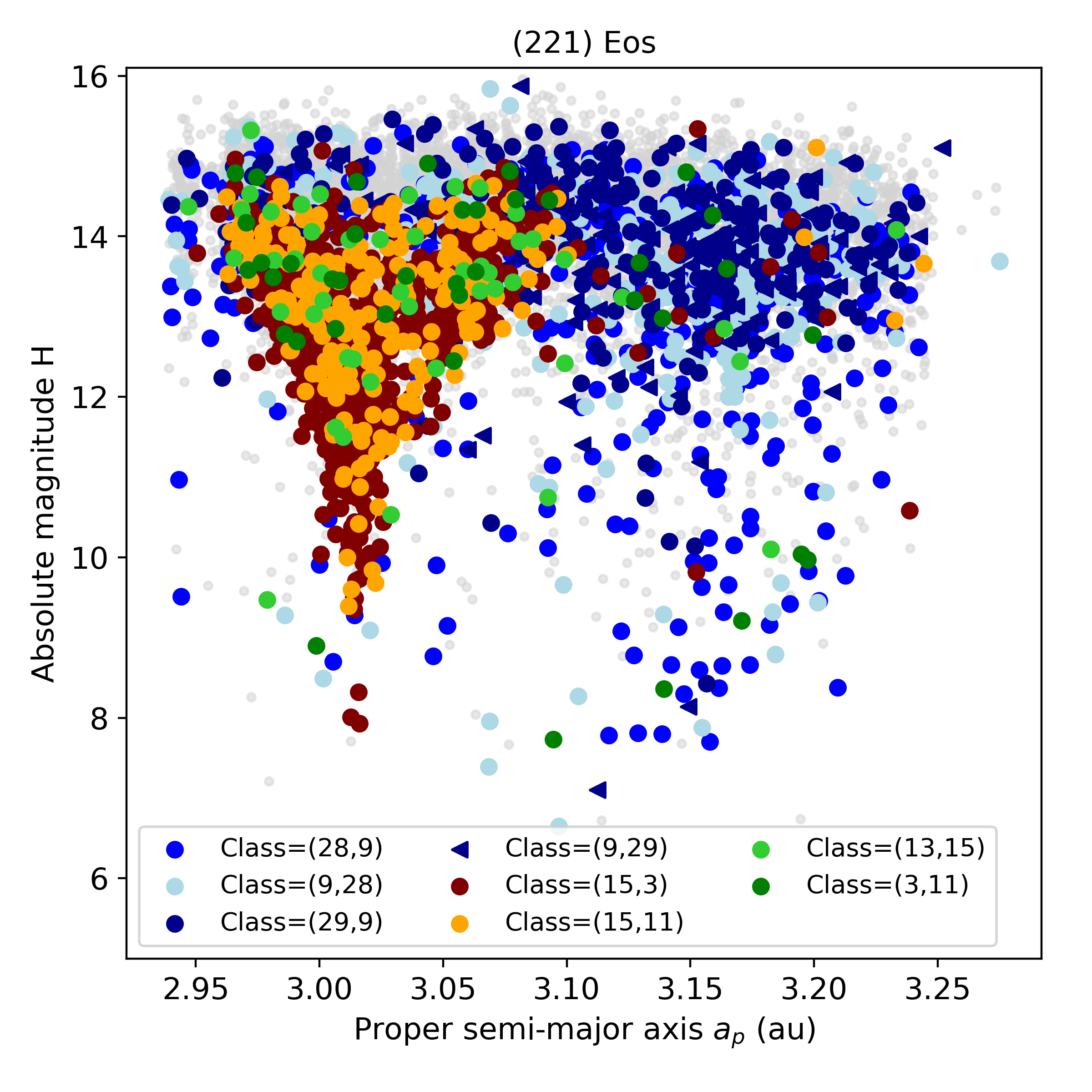}
    \caption{Asteroids in the dynamical region surrounding the (221) Eos family in the absolute magnitude H versus proper semi-major axis plane. Here are highlighted objects most likely belonging to the spectrophotometric K-class aka pairs (15,3), (15,11), (13,15) and (3,11) in respectively maroon, orange, light green and green, and C-complex aka pairs (28,9), (9,28), (29,9) and (9,29) in shades of blue, using \gaia DR4 taxonomic scheme.}
    \label{fig:Eos_tax}
\end{figure}

As discussed above, the Eos family is primarily composed of asteroids belonging to the unusual K taxonomic class \citep{MotheDiniz2005,Vokrouhlicky2006a,Broz2013,BrozMorbidelli2019}. According to \cite{DR4-DPACP-271}, this class is predominantly represented in the \gaia DR4 taxonomic scheme by the class pairs (13,15), (15,11), (15,13), and (3,11). Figure~\ref{fig:Eos_tax} highlights asteroids assigned to these class pairs in the absolute magnitude versus proper semi-major axis plane. The Eos family stands out clearly as a coherent concentration of K-type objects.

The same dynamical region also contains the families of (10) Hygiea and (490) Veritas, both known to be composed predominantly of dark, carbonaceous asteroids. The Hygiea family is mainly populated by C- and B-class objects, while Veritas contains mostly C-, P-, and D-class asteroids \citep[e.g.][]{DiMartino1997Veritas,Nesvorny2026}. In the \gaia DR4 taxonomic scheme, the C-complex is primarily represented by the class pairs (28,9) and (9,28), whereas the darker B-type objects are mostly classified as (29,9) and (9,29). These classes are also highlighted in Fig.~\ref{fig:Eos_tax}, revealing a distinct concentration of carbonaceous objects between $3.05$ and $3.25$ au that coincides with the locations of the Hygiea and Veritas families.

\begin{figure}[htb!]
    \centering
    \includegraphics[width=\linewidth]{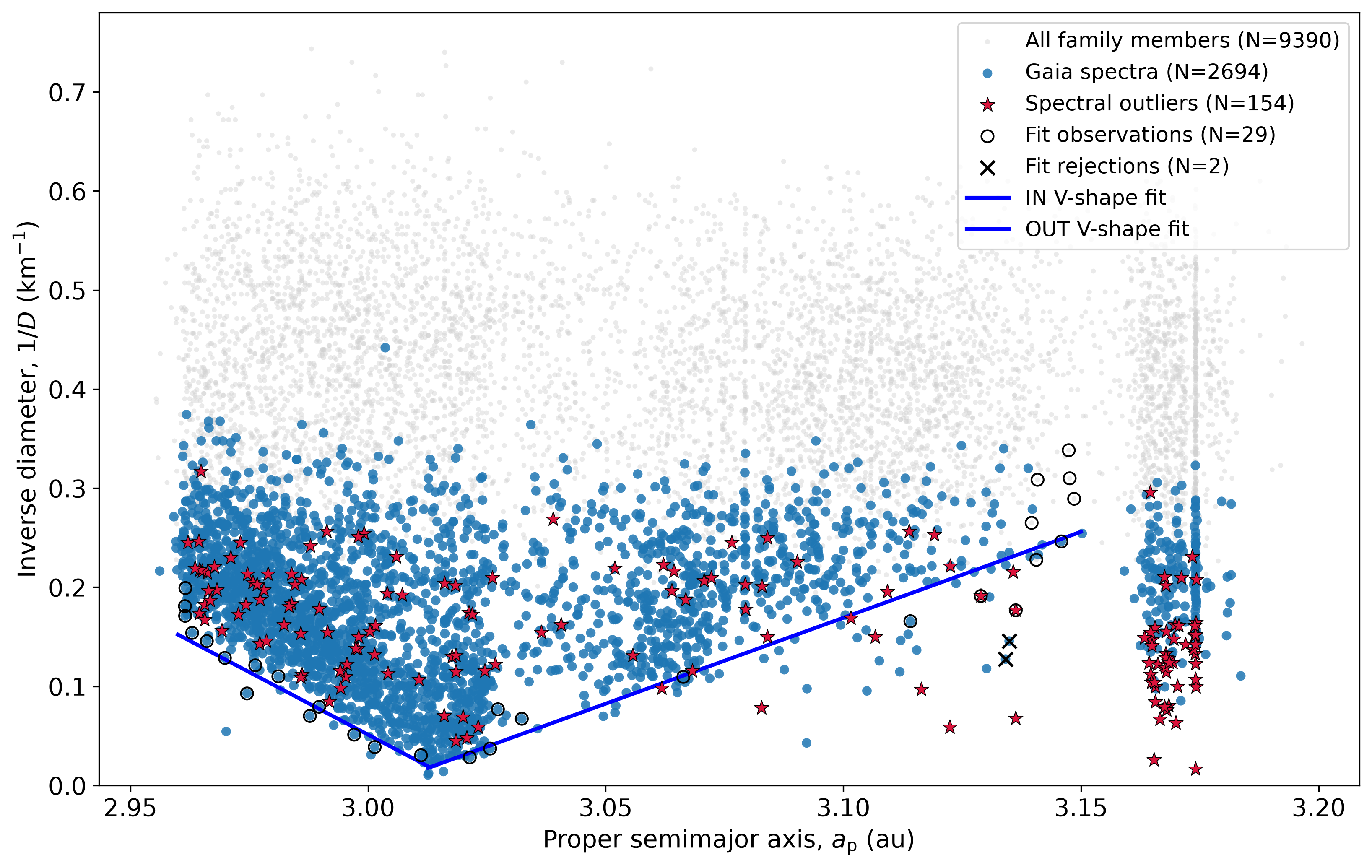}
    \caption{V-shape of the (221) Eos family in proper semi-major axis, \(a_{\rm p}\), and inverse diameter, \(1/D\). Grey points show all family members, while blue circles identify objects with \gaia spectra. Red stars mark confident spectral outliers, defined as objects whose two most probable classes fall outside the adopted Eos-compatible combinations. Open black circles indicate the boundary observations retained in the iterative V-shape fit, and black crosses indicate rejected observations. The blue lines show the fitted inner and outer V-shape boundaries. Diameters were calculated using the common family albedo derived from the available WISE/NEOWISE measurements.}
    \label{fig:eos_vshape}
\end{figure}

Within the Hygiea family, the most populated \gaia DR4 taxonomic class is (29,9), with 51 objects, followed by the classes (9,29) and (9,28), each containing 33 objects. This predominance of B-type classifications is consistent with previous spectrophotometric studies of the family \citep{Milani2017,MotheDiniz2001,Carruba2014}. In contrast, the most populated classes within the Veritas family are (9,28), with 29 objects, and (9,25), with 25 objects. The class pair (9,25) does not correspond to any taxonomic class defined by \cite{BUS2002146} and therefore requires further investigation.

Although the Hygiea and Veritas families share similar carbonaceous taxonomic classifications, making them difficult to distinguish using spectrophotometric information alone, both families are readily separated from the K-type Eos family using the \gaia DR4 taxonomy. In particular, several dark carbonaceous asteroids occupy the same region of the absolute magnitude versus proper semi-major axis plane as Eos members, but their spectrophotometric classifications allow these interlopers to be readily identified.

Figure~\ref{fig:eos_vshape} illustrates the effect of incorporating the \gaia DR4 spectrophotometric classifications in the V-shape age determination of the (221) Eos family. The blue points correspond to family members with \gaia spectra, while the red stars indicate spectrophotometric outliers that are excluded from the fit. The spectrophotometric information efficiently identifies interlopers, particularly along the outer side of the family, where contamination from neighboring families would otherwise bias the determination of the V-shape boundary. As a result, the selected edge members define a clean and robust envelope, yielding a reliable fit of both sides of the V-shape. The figure also shows the presence of the nearby (490) Veritas family at larger proper semi-major axis ($a_p \simeq 3.17$ au). This demonstrates how the addition of spectrophotometric information significantly improves the identification of true family members and the rejection of taxonomic interlopers, leading to more robust asteroid family age determinations. The ages derived independently from the inner and outer sides of the V-shape are reported in Table~\ref{tab:ages}. The two estimates are consistent within their uncertainties, indicating that the family boundaries are well constrained on both sides. Combining the two determinations, we obtain a final age of $1.59 \pm 0.57$ Gyr, well in agreement with previous estimates~\citep{Vokrouhlicky2006a, Spoto2015, Broz2013, BrozMorbidelli2019}.

\begin{figure}[htb!]
    \centering
    \includegraphics[width=\linewidth]{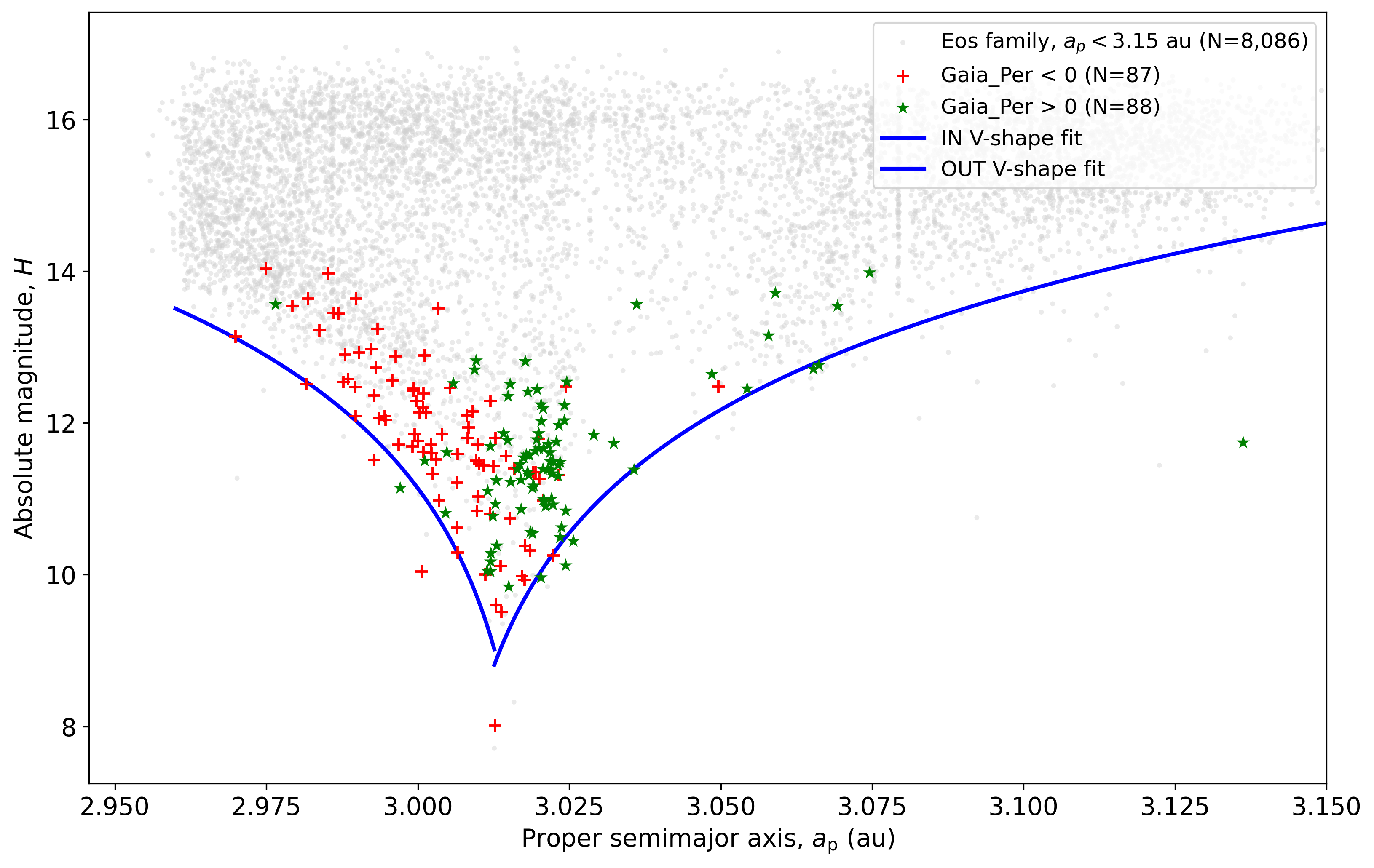}
    \caption{Distribution of the Eos family members with reliable spin solutions in the proper semi-major axis–absolute magnitude $(a_p,H)$ plane. Red cross and green stars indicate retrograde and prograde rotators, respectively. The two populations show a clear segregation, with retrograde rotators preferentially distributed along the inner side of the family and prograde rotators along the outer side, consistent with the expected direction of Yarkovsky-driven semi-major-axis drift. The dashed lines indicate the V-shape boundaries determined independently in this work.}
    \label{fig:eos_spin}
\end{figure}

For the Eos family, an independent confirmation of the V-shape structure is provided by the distribution of asteroid spin states. We considered objects for which the photometric inversion using \gaia DR4 data~\citep{DR4-DPACP-272} yields a rotation period consistent with that reported in the DAMIT database \citep{Durech2010}, selecting a sample of reliable spin solutions independently of the astrometric and spectroscopic information used in our family analysis. Figure~\ref{fig:eos_spin} shows a clear segregation of the two spin populations in the $(a_p,H)$ plane: retrograde rotators preferentially populate the inner side of the V-shape, whereas prograde rotators extend along its outer side. This behavior, previously identified for Eos using \gaia DR3 photometry by \citet{Durech2023}, is the expected consequence of the diurnal Yarkovsky effect, which drives retrograde and prograde rotators toward smaller and larger semi-major axes, respectively. The agreement between the spin-state distribution and the V-shape boundaries determined independently in this work provides further evidence that the present-day structure of the Eos family is shaped by long-term Yarkovsky-driven dynamical evolution.

\subsection{(158) Koronis}
\label{sub:results_koronis}

The (158) Koronis family is one of the best-studied asteroid families in the main belt and has long served as a benchmark for investigations of collisional evolution and long-term dynamical processes. Located in the outer main belt, it is a relatively old S-type family with an estimated age of about 2 Gyr \citep{Bottke2001,Vokrouhlicky2003,Spoto2015}. The Koronis family also contains the well-known young Karin subfamily, which originated from a secondary collisional event approximately 5.8 Myr ago. Owing to its exceptionally young age, the Karin family has been extensively used to investigate the early stages of collisional evolution, space weathering, and the Yarkovsky and YORP effects \citep{Nesvorny2002,Nesvorny2006a}. Another distinctive characteristic of the Koronis family is the relatively flat size distribution of its largest members. Unlike many large asteroid families, it does not contain a single dominant remnant that is substantially larger than the other large fragments, suggesting that the parent body was disrupted into several fragments of comparable size \citep{Tanga1999}. The box surrounding the family of (158) Koronis contains $6\,463$ objects with \gaia DR4 observations for which we successfully computed proper elements.

\begin{figure}[htb!]
    \centering
    \includegraphics[width=\linewidth]{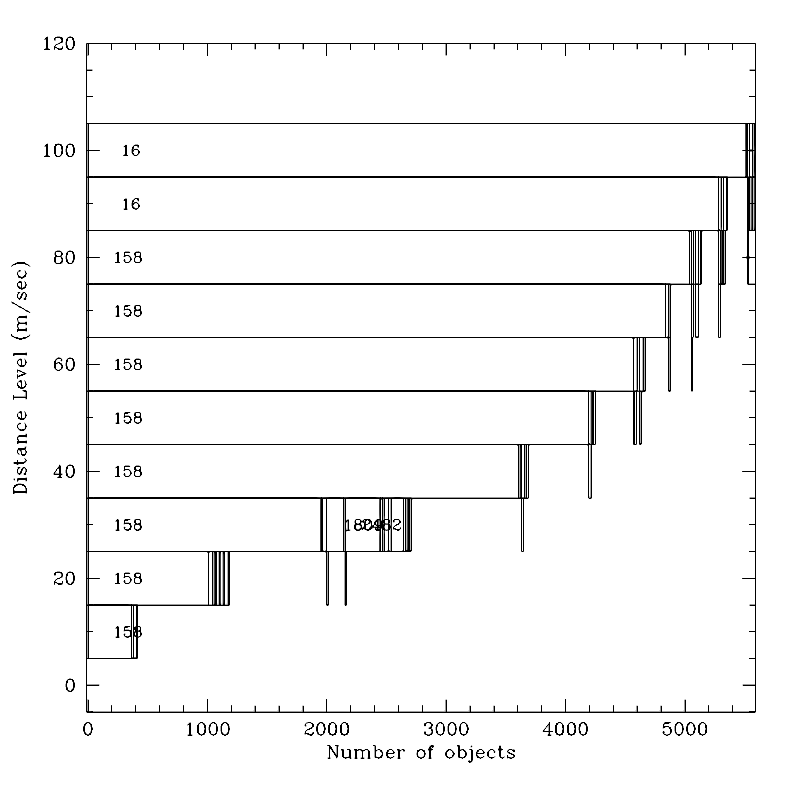}
    \caption{Stalactite diagram for the Koronis region considered in this paper.}
    \label{fig:stalactite_Koronis}
\end{figure} 

Figure~\ref{fig:stalactite_Koronis} shows the corresponding stalactite diagram for the Koronis family members. The Koronis family first appears as a single cluster at a cutoff velocity of approximately $80,\mathrm{ms^{-1}}$ and progressively fragments as the cutoff velocity is decreased. The young Karin subfamily is visible as a distinct branch at cutoff velocities of about $25$–$35 \ \mathrm{ms^{-1}}$, but it never becomes completely detached from the main Koronis cluster. This behavior is consistent with Karin being a young secondary collisional family embedded within the older Koronis parent family.

\begin{figure}[htb!]
    \centering
    \includegraphics[width=\linewidth]{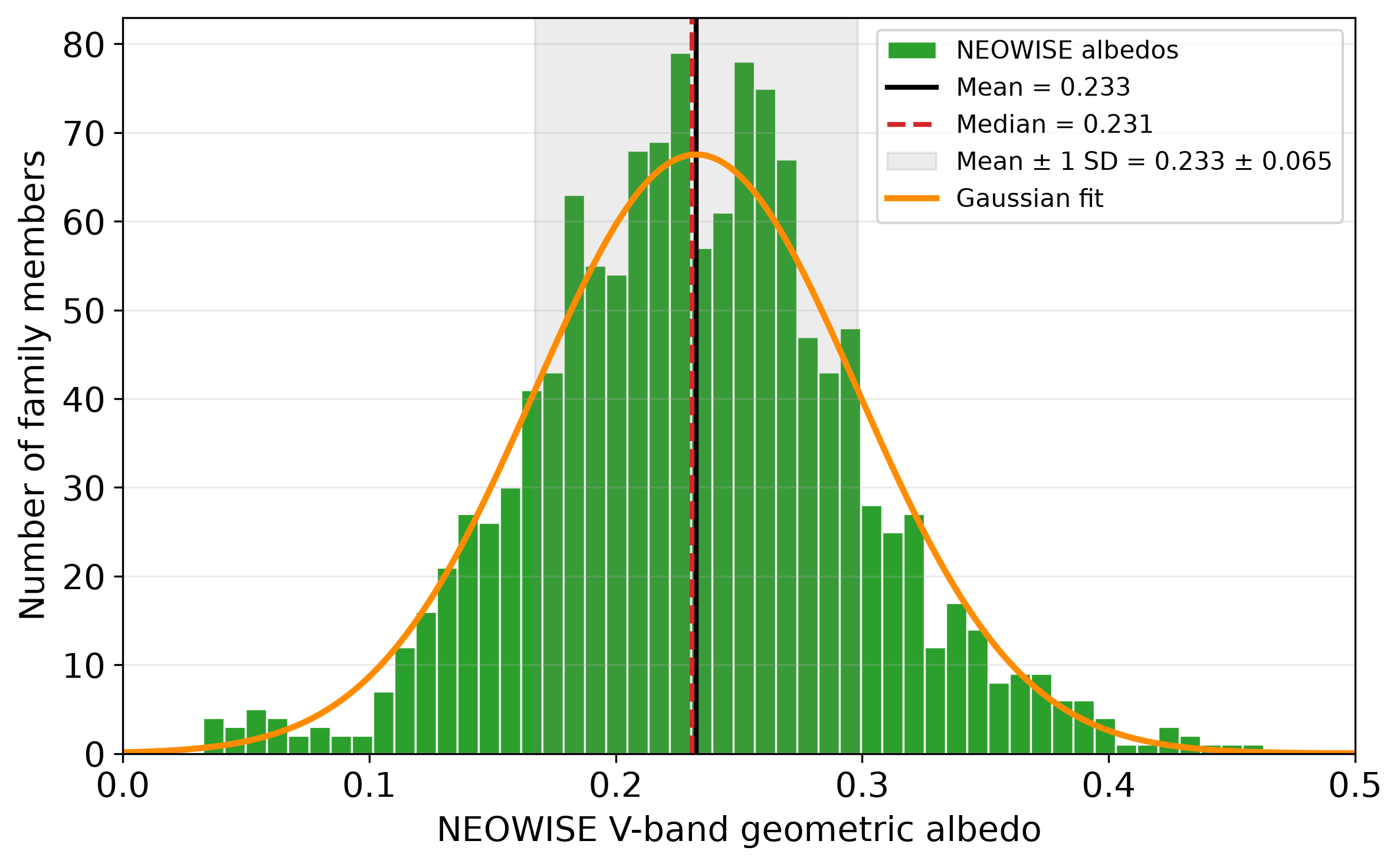}
    \caption{Histogram of the WISE/NEOWISE geometric albedoes for the dynamical members of the (158) Koronis family. The orange curve represents the best-fitting Gaussian distribution used to determine the representative family albedo.}
    \label{fig:koronis_neowise}
\end{figure}

The distribution of the WISE/NEOWISE geometric albedoes for the family members is approximately Gaussian, with a well-defined single peak centered at $p_V \simeq 0.23$ (see Fig.~\ref{fig:koronis_neowise}). The close agreement between the mean and median values indicates a remarkably homogeneous albedo distribution, supporting the assumption of a common geometric albedo for the Koronis family members.

The selected dynamical region surrounding (158) Koronis also contains the Koronis2 subfamily defined by \citet{Nesvorny2026}, which includes the young Karin subfamily \citep{Nesvorny2002,Vokrouhlicky2026,Nesvorny2026}. More specifically, $1\,230$ objects in this region belong to the Koronis family, while $75$ belong to the Koronis2/Karin subfamily. In this region, $1\,922$ asteroids have a spectrum in \gaia DR4, $918$ of which have a S/N$\geq20$.

\begin{figure}[htb!]
    \centering
    \includegraphics[width=0.9\linewidth]{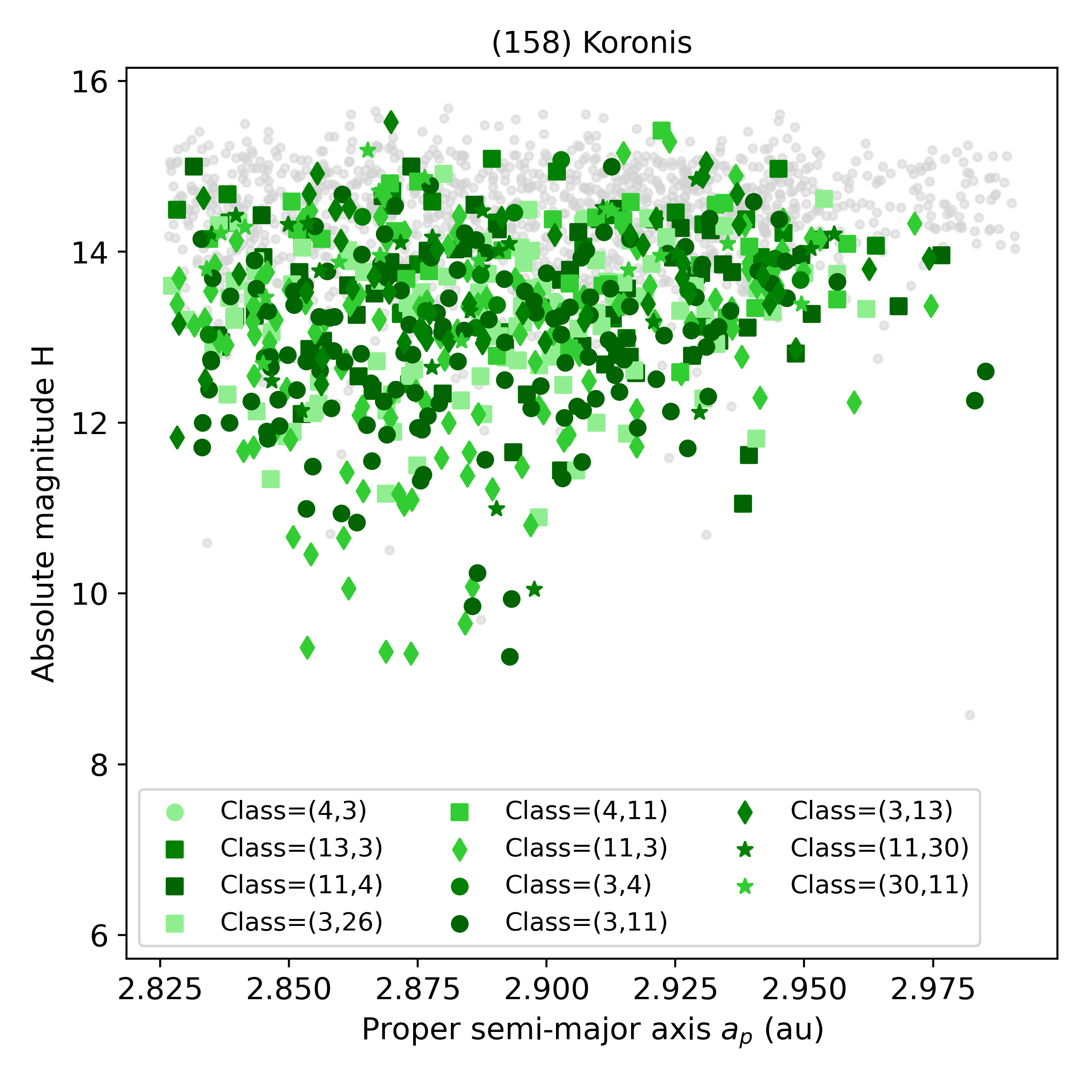}
    \caption{Asteroids in the dynamical region surrounding the (158) Koronis family in the absolute magnitude H versus proper semi-major axis plane. Objects most likely belonging to the spectrophotometric S-complex aka pairs (3,4),(3,11),(4,3),(3,13),(13,3),(11,4),(3,26),(4,11), (11,3), (11,30) and (30,11) are represented here in shades of green, using \gaia DR4 taxonomic scheme.}
    \label{fig:Koronis_tax}
\end{figure}

The Koronis family is a well-studied S-complex family \citep[e.g.,][]{BUS2002146, DeMeoCarry2014}, corresponding in the \gaia DR4 taxonomic scheme to the pairs (3,4), (3,11), (4,3), (3,13), (13,3), (11,4), (3,26), (4,11), (11,3), (11,30), and (30,11) \citep{DR4-DPACP-271}. Figure~\ref{fig:Koronis_tax} highlights objects belonging to these classes in the absolute magnitude versus proper semi-major axis plane, showing that they closely trace the characteristic V-shape of the Koronis family. The location of the parent body, (158) Koronis, is also indicated in the figure.

The three most populated \gaia DR4 taxonomic classes among Koronis members are (3,11), with 118 objects, (11,3), with 109 objects, and (3,26), with 76 objects. Interestingly, the Koronis2/Karin subfamily exhibits the same three dominant classes in the same order. Therefore, from a purely spectrophotometric point of view, the Koronis2/Karin subfamily cannot be distinguished from the main Koronis family, consistent with its origin as a secondary collisional family produced from Koronis material.

\begin{figure}[htb!]
    \centering
    \includegraphics[width=\linewidth]{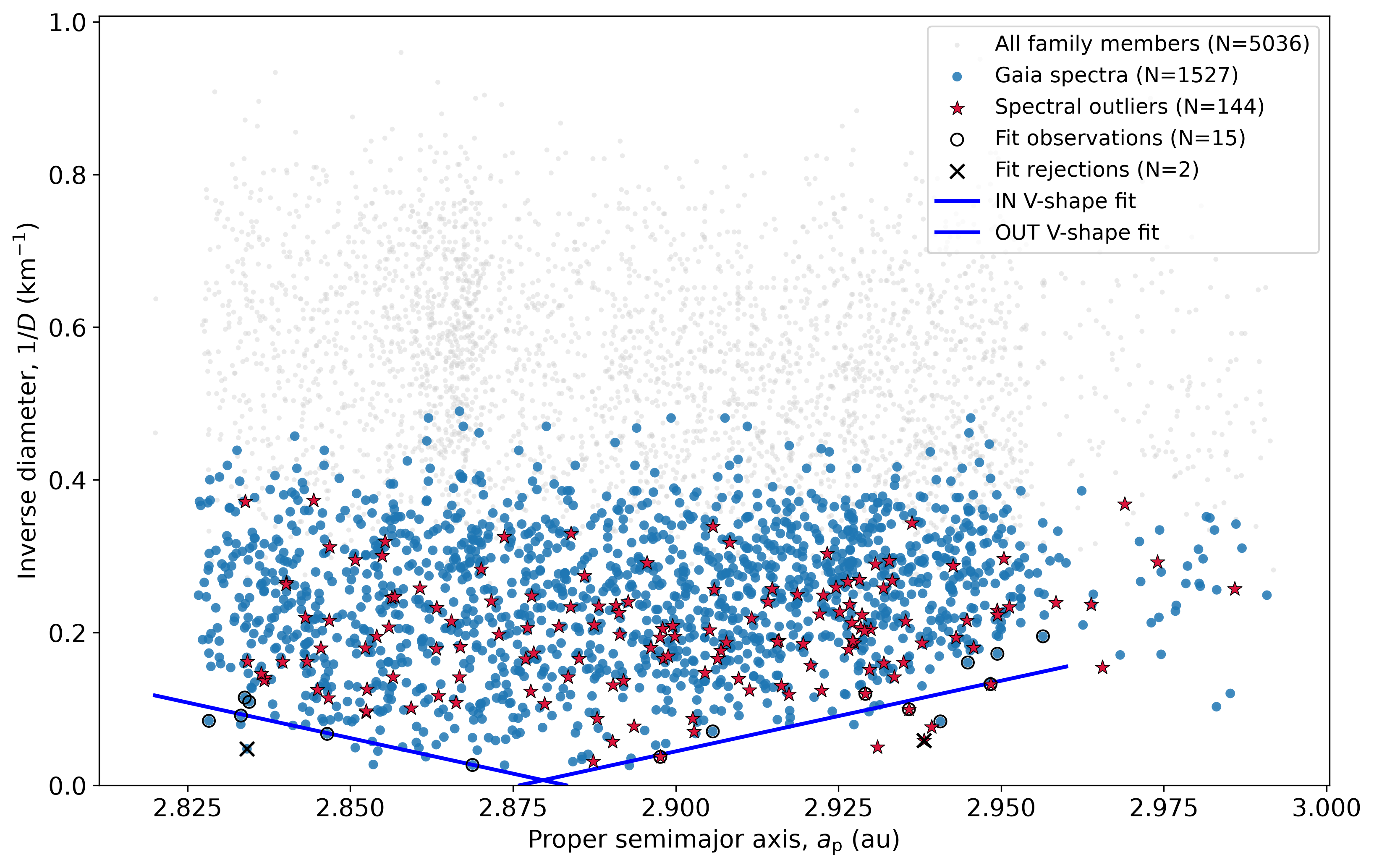}
    \caption{V-shape of the (158) Koronis family in proper semi-major axis, \(a_{\rm p}\), and inverse diameter, \(1/D\). Grey points show all family members, while blue circles identify objects with \gaia spectra. Red stars mark confident spectral outliers, defined as objects whose two most probable classes fall outside the adopted Koronis-compatible combinations. Open black circles indicate the boundary observations retained in the iterative V-shape fit, and black crosses indicate rejected observations. The blue lines show the fitted inner and outer V-shape boundaries. Diameters were calculated using the common family albedo derived from the available WISE/NEOWISE measurements.}
    \label{fig:koronis_vshape}
\end{figure}

Figure~\ref{fig:koronis_vshape} shows the effect of incorporating the \gaia DR4 spectrophotometric classifications in the V-shape age determination of the (158) Koronis family. The outer side of the family is truncated near $a_p \simeq 2.95$ au by the strong $5\mathrm{J}{:}-2\mathrm{A}$ mean-motion resonance with Jupiter, which has removed family members that drifted into the resonance under the Yarkovsky effect. Despite this truncation, the remaining family members define a well-constrained V-shape. Unlike the Eos family, where spectrophotometry plays a crucial role in identifying interlopers near the family boundaries, the Koronis family is spectrophotometrically very homogeneous. Consequently, only two candidate edge members are rejected from the fit, and the V-shape boundaries remain essentially unchanged.

The independent fits to the inner and outer sides of the V-shape yield nearly identical ages of $1.75 \pm 0.69$ Gyr and $1.75 \pm 0.68$ Gyr (see also Tables~\ref{tab:calibration_parameters} and \ref{tab:ages}), demonstrating the internal consistency of the age determination. Although the nominal age lies toward the lower end of published estimates, it remains consistent with previous determinations within the uncertainties \citep{Bottke2001,Vokrouhlicky2003,Vokrouhlicky2006b,Spoto2015}. The \gaia DR4 spectrophotometric classifications identify a few taxonomic outliers among the candidate edge members, including some relatively large asteroids, producing a cleaner definition of the family envelope. While the impact on the fitted V-shape is modest compared to that for the Eos family (see Sect.~\ref{sub:results_eos}), this refined selection likely contributes to the excellent agreement between the ages derived from the two sides of the family. 

\subsection{(20) Massalia}
\label{sub:results_massalia}

The box around the family of (20) Massalia contains $17\,671$ objects with \gaia DR4 observations for which we successfully computed proper elements (see Sect.\ref{subsec:proper_elements}). Figure~\ref{fig:stalactite_Massalia} shows that the hierarchical clustering method identifies the Massalia family at a cutoff velocity of $50$ $\mathrm{ms^{-1}}$, yielding $4\,391$ members.
We use this family as the starting point for the subsequent compositional analysis and age determination.

\begin{figure}[htb!]
    \centering
    \includegraphics[width=\linewidth]{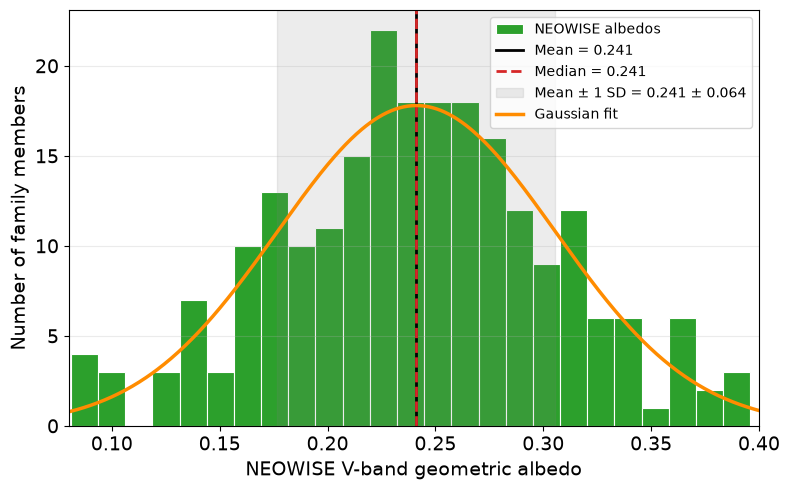}
    \caption{Histogram of the WISE/NEOWISE geometric albedoes for members of the (20) Massalia family. Following the procedure of \citet{Spoto2015}, extreme albedo values were removed before computing the mean and standard deviation. The orange curve shows the best-fitting Gaussian distribution.}
    \label{fig:neowise_albedo_massalia}
\end{figure}

The distribution of NEOWISE geometric albedoes~\citep{Mainzer2019} for the (20) Massalia family is approximately Gaussian, with both the mean and median equal to $0.241$ and a standard deviation of $0.064$, as shown in Fig.~\ref{fig:neowise_albedo_massalia}. The close agreement between the mean and median indicates that the distribution is nearly symmetric, with no evidence for a strong skewness. We therefore adopt the mean geometric albedo, $p_V = 0.241$, as the representative value for the family. This value is also in agreement with the value reported for (20) Massalia itself (see Appendix~\ref{sec:parameter_selection}, Table~\ref{tab:mean_albedo}).

The region containing the (20) Massalia family includes $3\,288$ asteroids with a spectrum in \gaia DR4, of which $1\,014$ have a signal-to-noise ratio S/N$\geq20$. Among these, only 431 are identified as members of the Massalia family in the catalog of \citet{Nesvorny2026}. A much larger fraction, $1\,783$ objects, belongs to the overlapping (44) Nysa–Polana complex, which is now recognized as a superposition of the high-albedo Hertha (historically Nysa) family and the low-albedo Polana–Eulalia complex \citep{Cellino2001,Walsh2013,Dykhuis2015}. The Massalia family is associated with ordinary-chondrite material and is therefore dominated by S-complex asteroids \citep{DeMeoCarry2014,Marsset2024}. The Hertha family is also composed primarily of S-class asteroids, whereas (44) Nysa itself is generally regarded as an high-albedo, E-class interloper. As a consequence, the \gaia spectra alone are not sufficient to unambiguously distinguish members of the Massalia and Hertha families.

\begin{figure*}[htb!]
    \centering
    \includegraphics[width=0.4\linewidth]{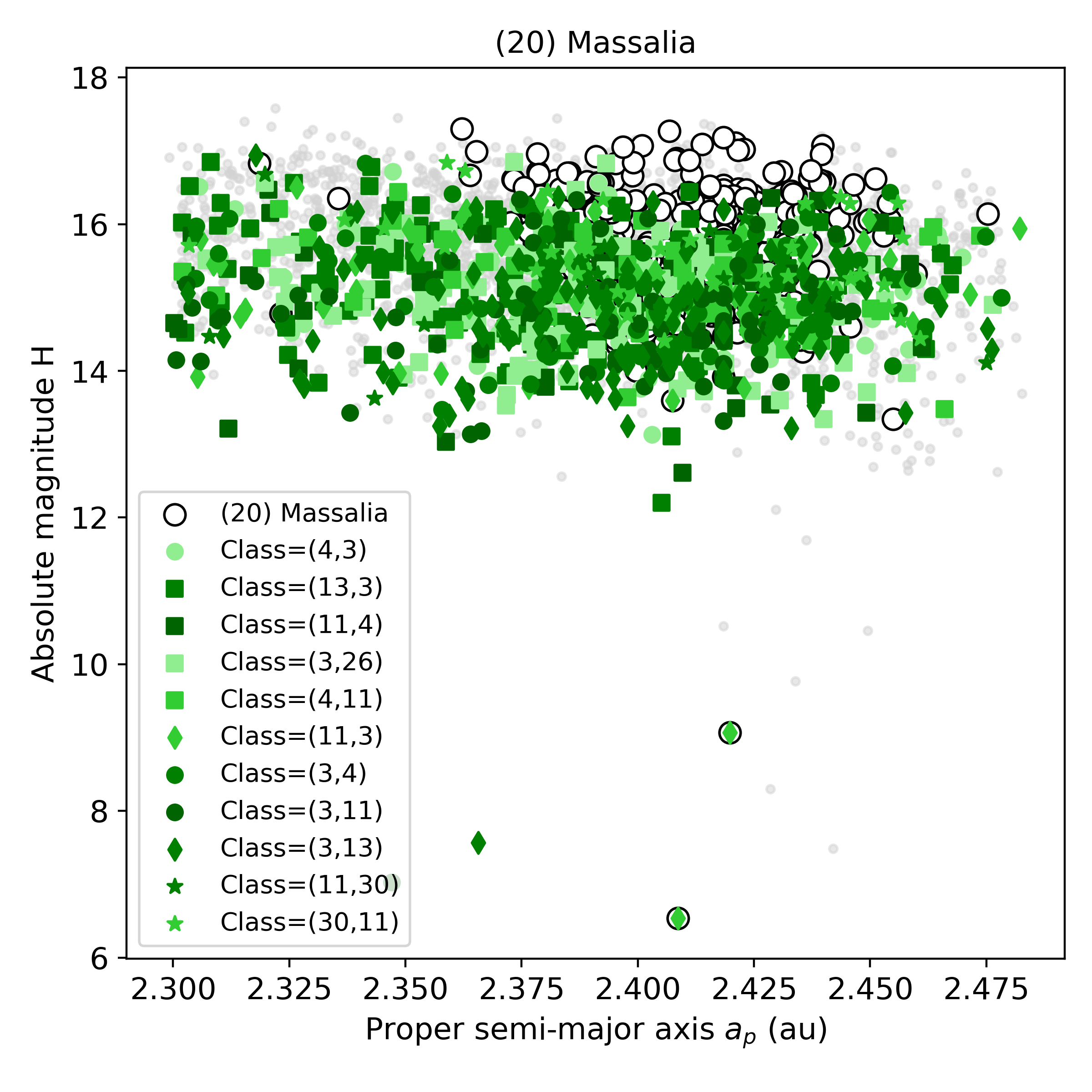}
    \includegraphics[width=0.4\linewidth]{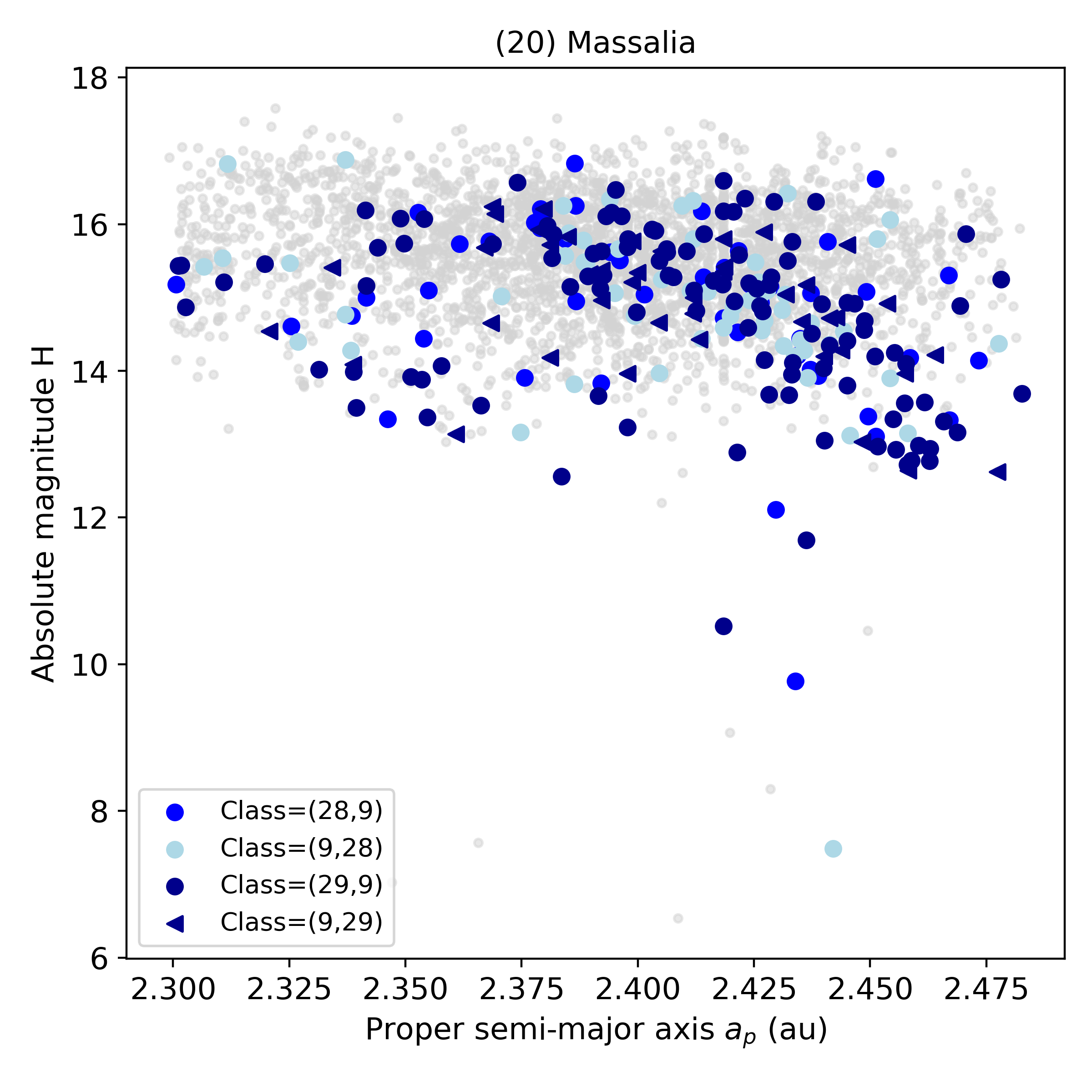}
    \caption{Asteroids in the dynamical region surrounding the (20) Massalia family in the absolute magnitude H versus proper semi-major axis plane. Left panel:objects most likely belonging to the spectrophotometric S-complex aka pairs (3,4),(3,11),(4,3),(3,13),(13,3),(11,4),(3,26),(4,11), (11,3), (11,30) and (30,11) are highlighted in shades of green, using \gaia DR4 taxonomic scheme. The objects belonging to the Massalia family in \cite{Nesvorny2026} and having a spectrum in \gaia DR4 are highlighted in black-edge circles. Right panel: objects most likely belonging to the C-complex aka pairs (28,9), (9,28), (29,9) and (9,29) are highlighted in shades of blue.}
    \label{fig:Massalia_tax}
\end{figure*}

A more detailed inspection of the Massalia members shows that the five most populated spectral classes are (11,3), (26,3), (26,11), (11,26), and (11,4), containing 19, 17, 15, 13, and 12 objects, respectively. However, these same spectral classes are also heavily populated by members of the Nysa–Polana complex, with 26, 60, 34, 39, and 35 objects, respectively. This strong overlap further demonstrates that the spectrophotometric information alone does not provide sufficient discriminatory power to separate the two families.

Nevertheless, the \gaia spectra reveal distinct compositional trends when combined with the orbital information. The left panel of Fig.~\ref{fig:Massalia_tax} shows an over density of objects following a V-shape centered at approximately 2.42 au, corresponding to the Massalia family. In contrast, the right panel displays a second V-shape centered near 2.47 au, traced primarily by dark carbonaceous asteroids belonging to the Polana–Eulalia complex. This population is dominated by objects assigned to the characteristic spectral pairs (29,9) and (9,29), corresponding mostly to B-class asteroids. The combination of proper elements, albedo, and spectrophotometric information therefore provides a robust separation between the two overlapping families, even though none of these datasets alone is sufficient.

\begin{figure}[htb!]
    \centering
    \includegraphics[width=\linewidth]{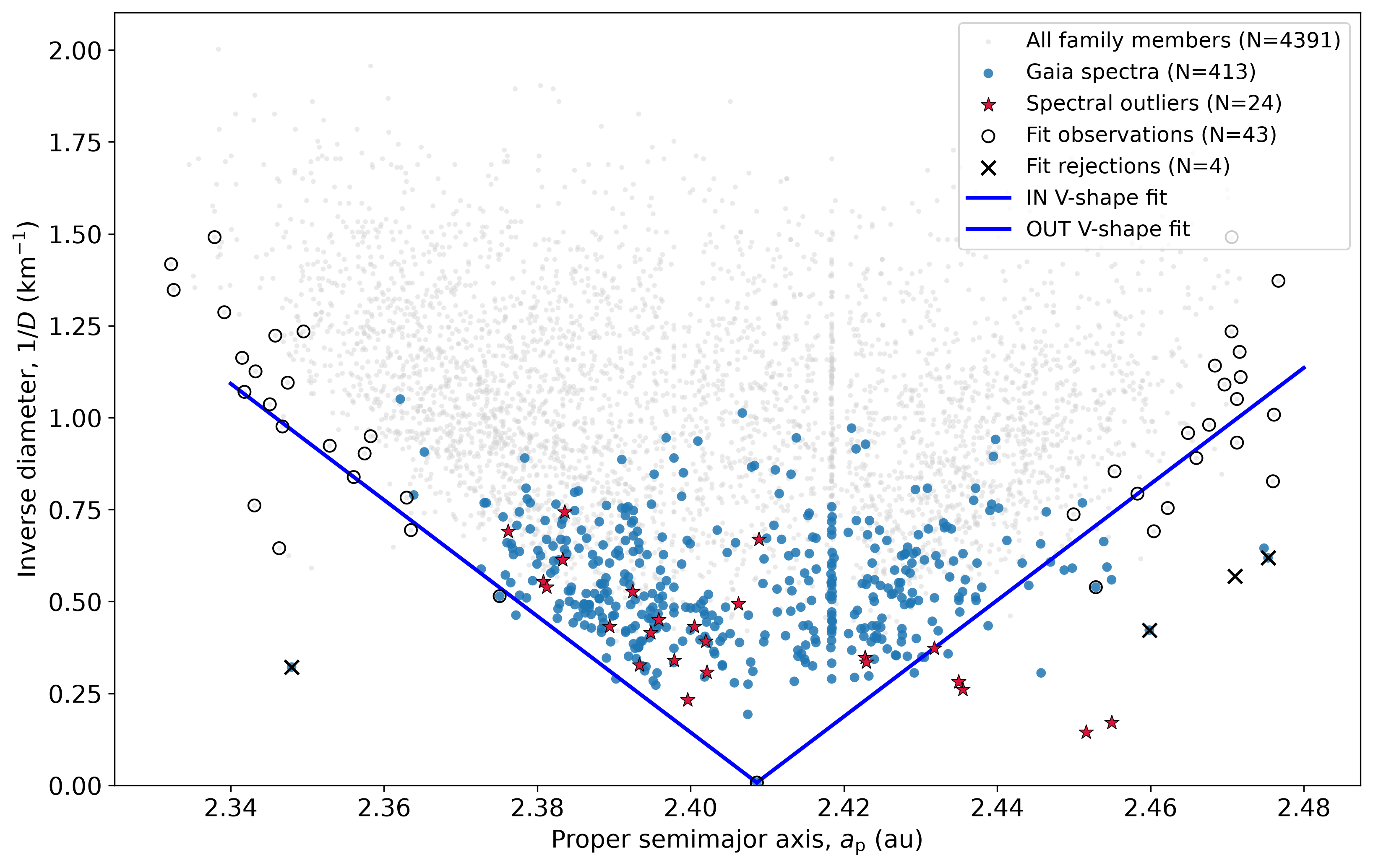}
    \caption{V-shape of the Massalia family in proper semi-major axis, \(a_{\rm p}\), and inverse diameter, \(1/D\). Grey points show all family members, while blue circles identify objects with \gaia spectra. Red stars mark confident spectral outliers, defined as objects whose two most probable classes fall outside the adopted Massalia-compatible combinations. Open black circles indicate the boundary observations retained in the iterative V-shape fit, and black crosses indicate rejected observations. The blue lines show the fitted inner and outer V-shape boundaries. Diameters were calculated using the common family albedo derived from the available WISE/NEOWISE measurements.}
    \label{fig:massalia_vshape}
\end{figure}

Having identified the family members, we determine the age of the Massalia family using the V-shape method described in Sect.~\ref{subsec:family_methods} and \citep{Spoto2015}. Figure~\ref{fig:massalia_vshape} shows the distribution of the family members in the $(a_p,1/D)$ plane together with the fitted V-shape boundaries and the objects with \gaia DR4 spectra. We adopted the mean geometric albedo derived from the NEOWISE measurements, $p_V=0.241$, to convert the absolute magnitudes into diameters and use the maximum Yarkovsky drift expected for S-type asteroids to calibrate the slope of the V-shape. The best-fit parameters and output are reported in Table~\ref{tab:slopes}, age parameters are reported in Table~\ref{tab:ages} and the best-fit inverse slope corresponds to an age of $184\pm8_{fit}\pm67_{calibration} = 181 \pm 67$ Myr, again in perfect agreement with previous estimates~\citep{Spoto2015, Milani2014, Nesvorny2015}.

\subsection{(460) Scania}
\label{sub:results_scania}

The region of the central main belt surrounding asteroids (2085) Henan and (460) Scania is one of the most dynamically complex investigated in this work. Interest in this region has recently increased following the identification by \citet{Balossi2025} of a dispersed L-type collisional population associated with these asteroids. Using a combination of dynamical information, spectrophotometry, and V-shape analysis, they identified a statistically significant L-type family centered near $a_p \simeq 2.72$ au. More recently, the updated HCM catalog of \citet{Nesvorny2026} identified instead the (6468) Welzenbach family in this region.

In this section, we compare these different dynamical classifications with the \gaia DR4 spectrophotometric classifications to investigate whether spectrophotometry can help identify the dispersed L-type population and clarify the relationships between the various proposed families.

\begin{figure*}[htb!]
    \centering
    \includegraphics[width=0.3\linewidth]{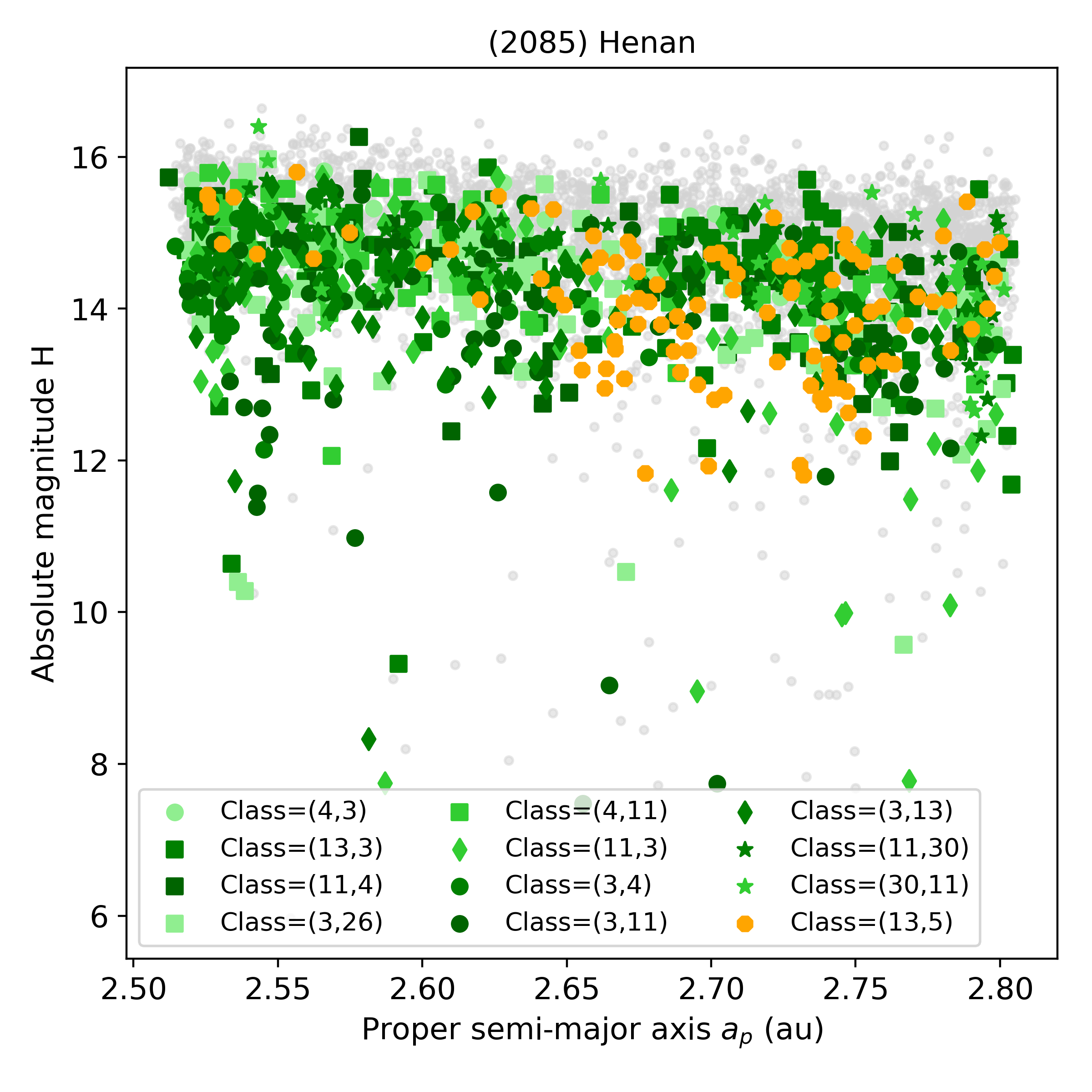}
    \includegraphics[width=0.3\linewidth]{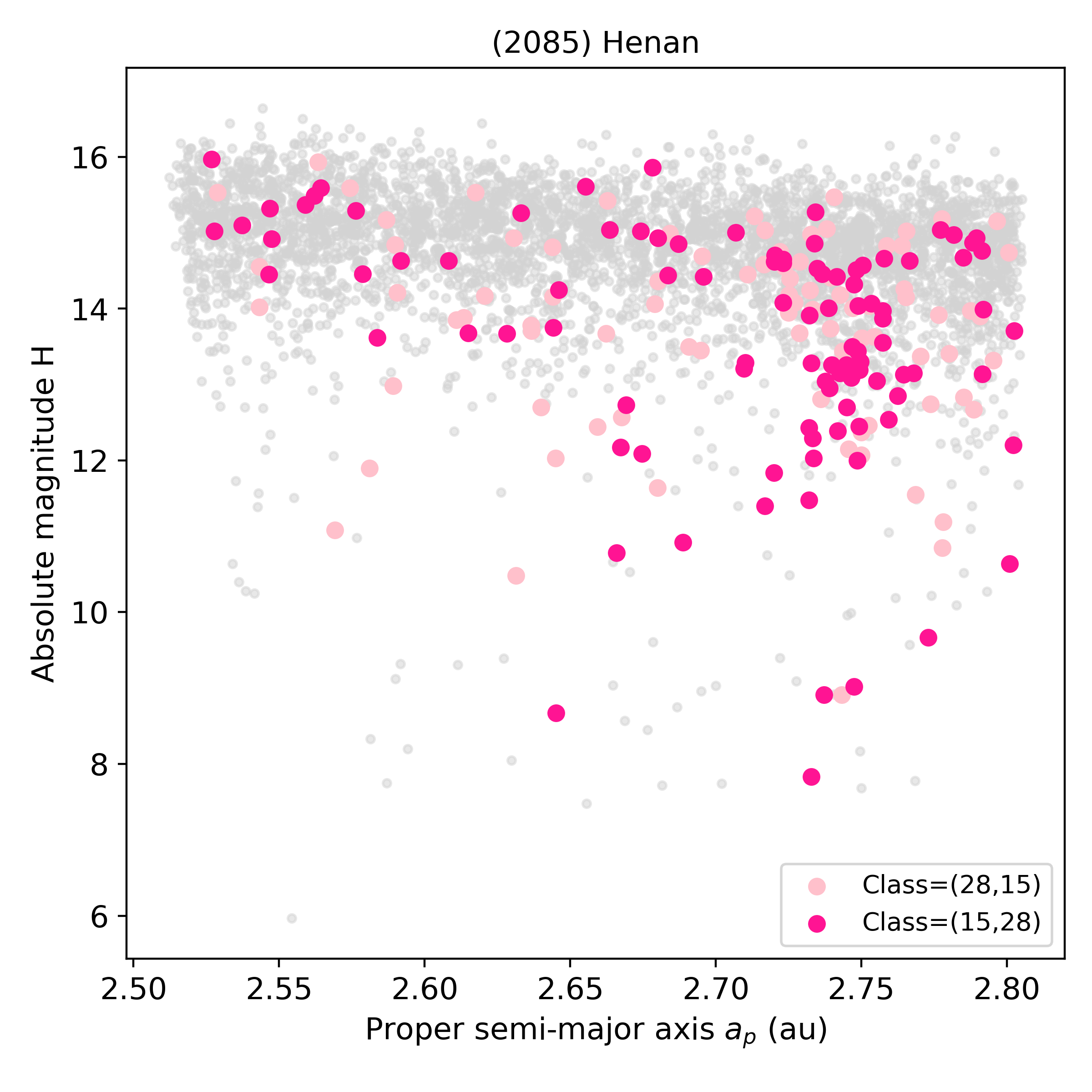}
    \includegraphics[width=0.3\linewidth]{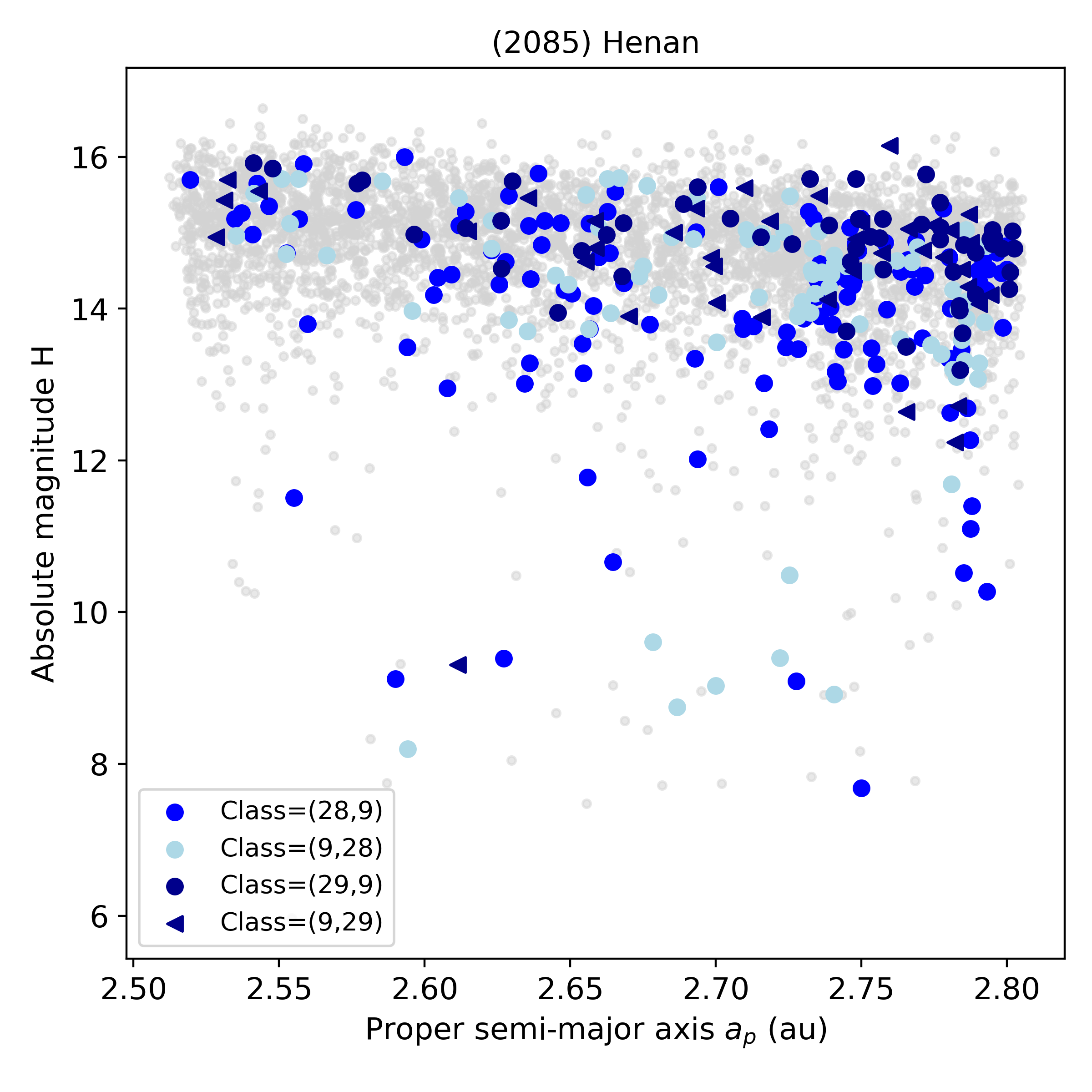}
    \caption{Asteroids in the dynamical region surrounding the (2085) Henan - (460) Scania family in the absolute magnitude H versus proper semi-major axis plane. Here are highlighted, in the left panel: objects most likely belonging to the spectrophotometric S-complex aka pairs (3,4),(3,11),(4,3),(3,13),(13,3),(11,4),(3,26),(4,11), (11,3), (11,30) and (30,11) represented in shades of green, using \gaia DR4 taxonomic scheme. L-types, best represented in class (13,5), are shown in orange circles. Central panel: objects most likely belonging to the spectrophotometric X-complex aka pairs (28,15) and (15,28), represented in shades of pink. Right panel: objects most likely belonging to the C-complex aka pairs (28,9), (9,28), (29,9) and (9,29) in shades of blue.}
    \label{fig:henan_main_tax}
\end{figure*}

The identification of collisional families in this region is particularly challenging because of the large number of objects and the high degree of dynamical overlap. The selected region contains $26\,299$ asteroids with computed proper elements and hosts several partially superimposed families spanning a wide range of taxonomic classes, including S-, X-, C-complexes, and L-type populations (Fig.~\ref{fig:henan_main_tax}). Consequently, family boundaries are difficult to define using orbital information alone, making this an ideal region to investigate the added value of the \gaia DR4 spectrophotometric classifications for separating overlapping collisional populations.

\begin{figure}[htb!]
    \centering
    \includegraphics[width=\linewidth]{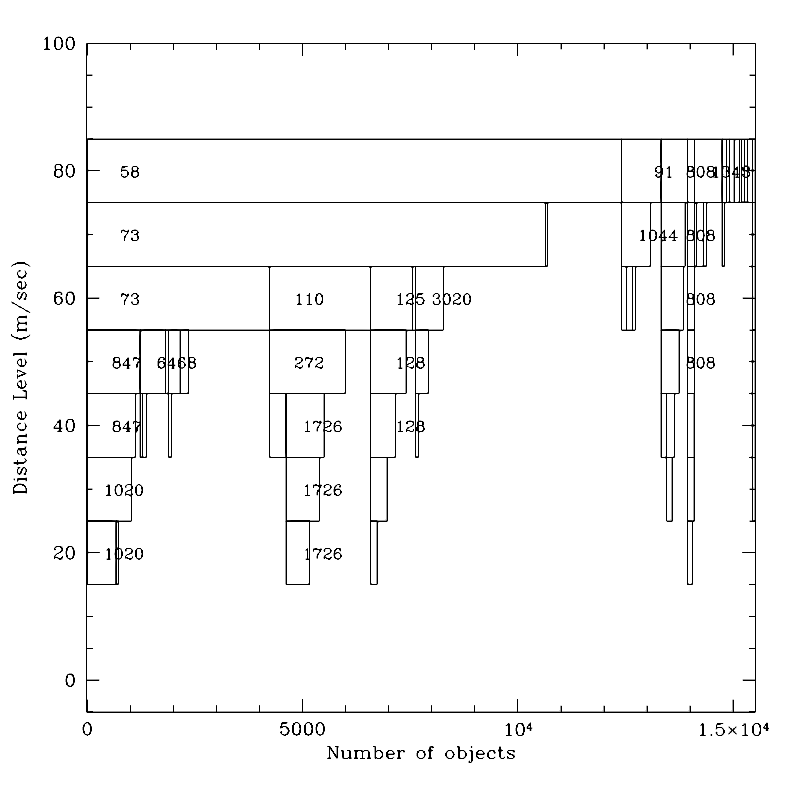}
    \caption{Stalactite diagram for the Scania - Henan region considered in this paper.}
    \label{fig:stalactite_henan}
\end{figure}

The HCM analysis provides an independent view of the dynamical structure of this region. As shown in Fig.~\ref{fig:stalactite_henan}, the stalactite diagram reveals numerous partially overlapping clusters that appear, merge, and fragment as the cutoff velocity decreases, illustrating the hierarchical structure of this part of the asteroid belt. Several well-known families, including (847) Agnia, (808) Merxia, (128) Nemesis, (1726) Hoffmeister, (110) Lydia, and (125) Liberatrix, emerge at different cutoff velocities, whereas neither (2085) Henan nor (460) Scania belongs to a persistent HCM family. Instead, the HCM analysis isolates only a small but compact cluster centered on asteroid (2354) Lavrov, highlighting the difficulty of identifying the dispersed L-type population using orbital information alone.

Within the selected region, $4\,486$ asteroids have a \gaia DR4 spectrum, of which $1\,378$ have a signal-to-noise ratio $S/N \geq 20$. The L-type population is best represented in the \gaia DR4 classification by taxonomic pair (13,5) \citep{DR4-DPACP-271}. The region contains 106 objects identified by \citet{Balossi2025} as members of the proposed L-type family. In the updated HCM catalog of \citet{Nesvorny2026}, the (6468) Welzenbach family counts 111 members having \gaia DR4 spectra in the selected region.

\begin{figure*}[htb!]
    \centering
    \includegraphics[width=0.3\linewidth]{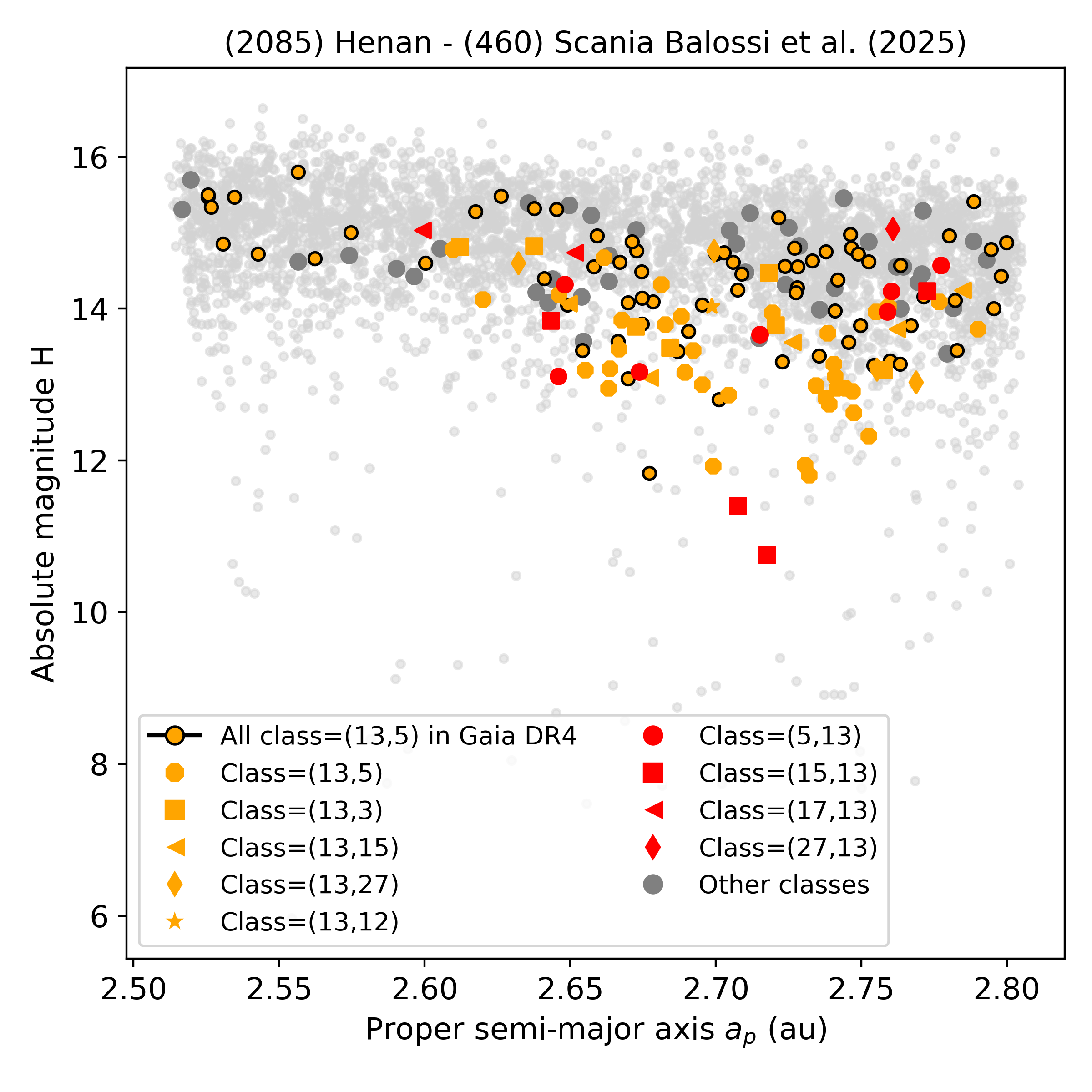}
    \includegraphics[width=0.3\linewidth]{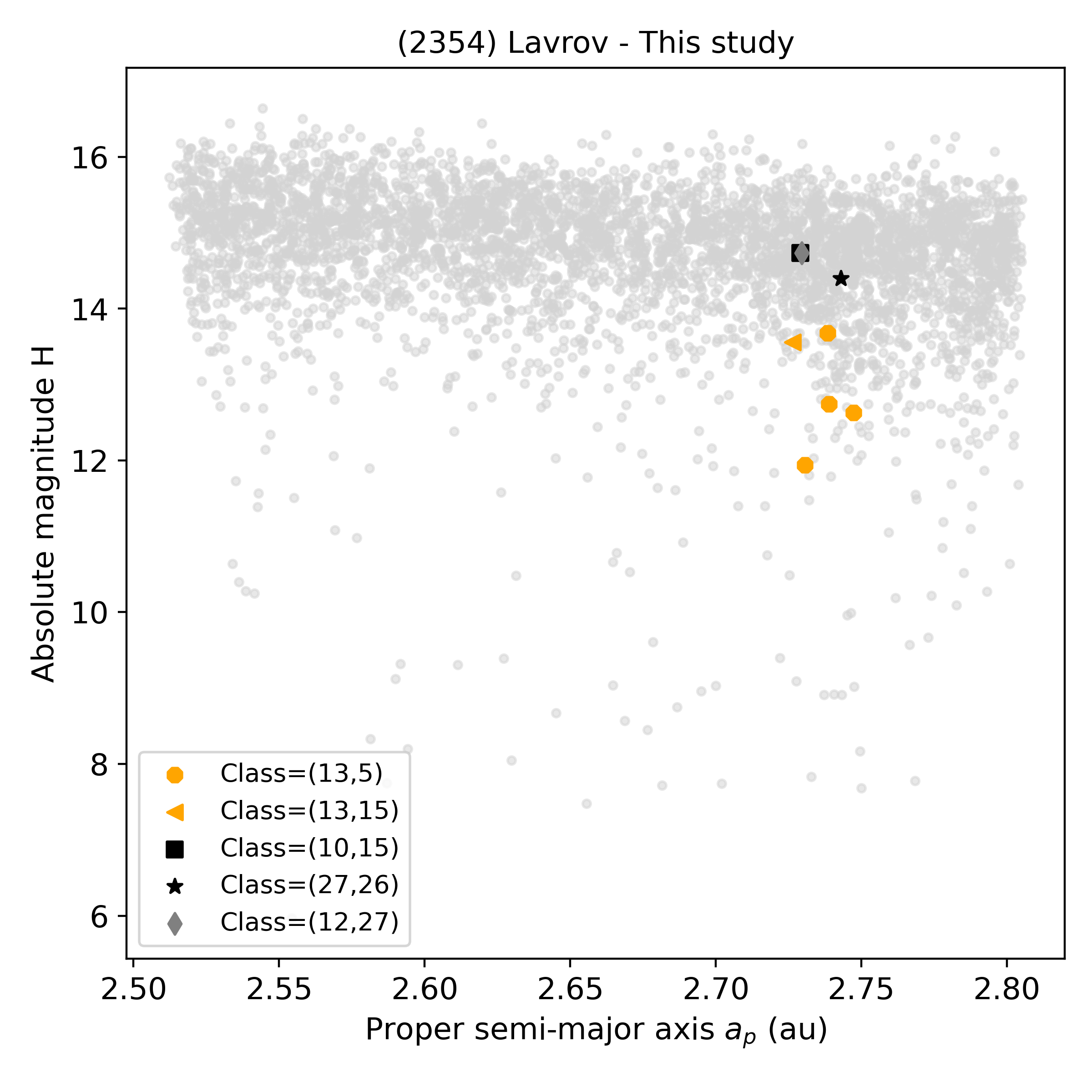}
    \includegraphics[width=0.3\linewidth]{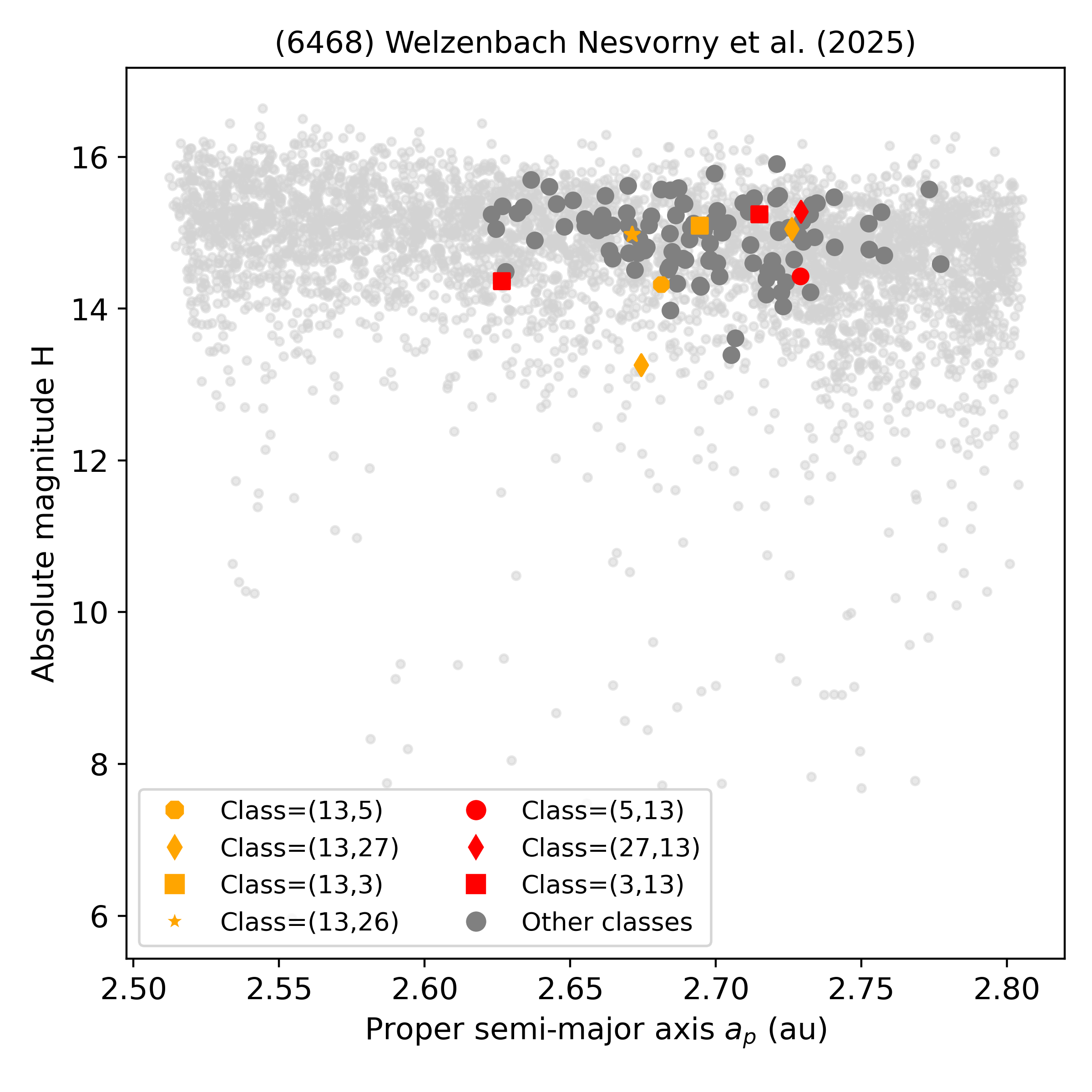}
    \caption{Asteroids in the dynamical region surrounding the (2085) Henan - (460) Scania family in the absolute magnitude H versus proper semi-major axis plane. Here are highlighted objects belonging to different dynamical populations: (460) Scania from~\citet{Balossi2025}, (2354) Lavrov from this study and (6468) Welzenbach from~\citet{Nesvorny2026}. The asteroids classified in taxonomic pair (13,5) in the region and not belonging to the (460) Scania family from~\citet{Balossi2025} are highlighted in black-edged orange circles.}
    \label{fig:henan_different_class}
\end{figure*}

In the left panel of Fig.~\ref{fig:henan_different_class}, we highlight the objects identified by \citet{Balossi2025} as members of the proposed L-type family in the absolute magnitude versus proper semi-major axis plane. These objects define a well-developed V-shape centered at $a_p \simeq 2.72 au$. Most members have either their highest or second-highest \gaia DR4 taxonomic probability in class 13, which contains the majority of L-type asteroids \citep{DR4-DPACP-271}. The most populated taxonomic pair is (13,5), with 35 objects, corresponding to the pair that best represents L-type spectra in the \gaia DR4 classification. When all asteroids classified as (13,5) are highlighted in the selected region, they closely follow the same V-shape identified by \citet{Balossi2025}. This agreement indicates that the \gaia DR4 spectrophotometric classifications independently identify the dispersed L-type population and can be used to identify additional candidate family members beyond those selected using dynamical information alone.

However, the HCM analysis performed in this work does not recover either (2085) Henan or (460) Scania as members of a persistent dynamical family. Instead, it identifies a small but compact cluster whose least-numbered member is asteroid (2354) Lavrov and which remains recognizable down to a cutoff velocity of $0.040$ $\mathrm{kms^{-1}}$. Since (2354) Lavrov is a known Barbarian asteroid \citep{Devogele2018}, this compact cluster is the most plausible candidate for the compact Barbarian family in this region, also because from the available polarimetric observations~\citep{Bendjoyaetal2022} at the moment it is not possible to conclude a Barbarian origin for (2085) Henan. Only eight members of the Lavrov cluster~\citep{MotheDiniz2005} have \gaia DR4 spectra, they are highlighted in the central panel of Fig.~\ref{fig:henan_different_class}. Four of these are classified as taxonomic pair (13,5), indicating that the current spectrophotometric sample is too limited to establish the taxonomic properties of the cluster as a whole or to determine whether it is directly related to the dispersed L-type population identified by \citet{Balossi2025}.

The (6468) Welzenbach family identified by \citet{Nesvorny2026} provides a third view of the dynamical structure of this region. As shown in the right panel of Fig.~\ref{fig:henan_different_class}, its members define a V-shape distinct from that identified by \citet{Balossi2025}. Moreover, only nine members have either their highest or second-highest \gaia DR4 taxonomic probability in class 13, indicating that the Welzenbach family does not exhibit the strong L-type signature observed for the population identified by \citet{Balossi2025}. No taxonomic pair clearly dominates the family, the most populated pair being (12,5), with only five objects. Since the Welzenbach family is composed predominantly of small, faint asteroids ($H \gtrsim 14$), this result is likely influenced by the lower signal-to-noise ratio of their spectra and the larger uncertainty associated with classifications of faint objects.

Overall, the comparison between these three dynamical classifications demonstrates the complementarity of dynamical and spectrophotometric information. While the HCM analysis isolates a compact Lavrov cluster and the updated HCM catalog identifies the distinct Welzenbach family, the \gaia DR4 spectrophotometric classifications strongly support the existence of the dispersed L-type population identified by \citet{Balossi2025}. This makes the Henan–Scania region one of the clearest examples in this work of how spectrophotometry can reveal collisional structures that are difficult to isolate using orbital information alone.

\begin{figure*}[h!]
    \centering
    \includegraphics[width=0.45\linewidth]{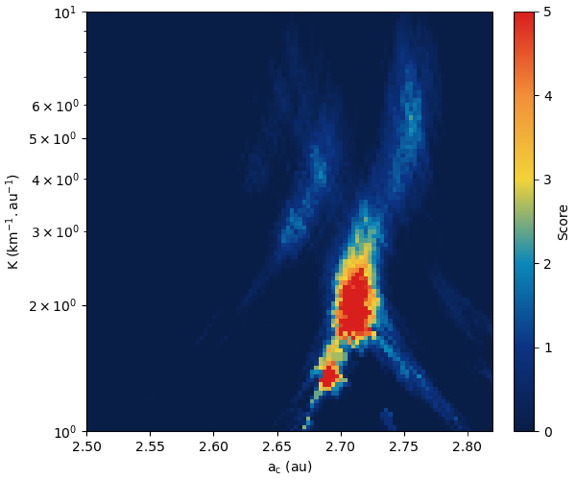}
    \includegraphics[width=0.45\linewidth]{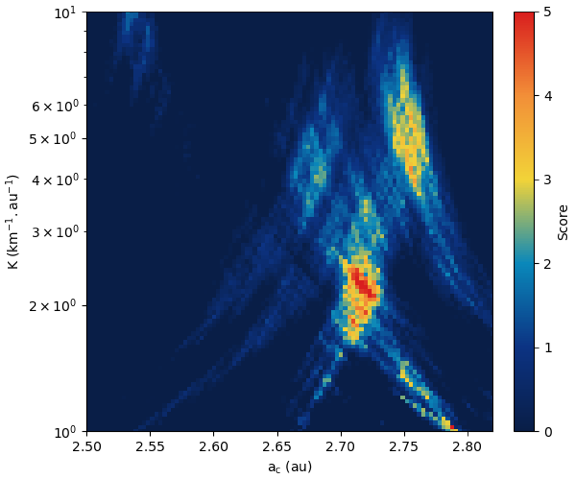}
    \caption{Output of the V-shape searching method for the L-type population
    in the Scania--Henan region, obtained following the methodology
    of \citet{Delbo2017}.  Left: score map for L-types selected from the literature. 
    Right: score map for asteroids selected to have DR4 spectrophotometric classification = 13. 
    Maxima in the score correspond to V-shapes with center $a_c$ and slope $K$ indicated in the abscissa and ordinate 	coordinate of the plot.  Warmer colors correspond to higher scores. The strongest solution is located near $a_c \simeq 2.72$ au and is consistent with the L-type population identified by \citet{Balossi2025}.}
    \label{fig:scania_vshape_density}
\end{figure*}

The agreement between the population identified by \citet{Balossi2025} and the \gaia DR4 classifications is further supported by an independent V-shape search using the methodology developed by \citet{Bolin2017,Delbo2017}. Pre-selecting L-type asteroids from the literature and running the V-shape search yields a statistically significant ($>5 \sigma$) -- using the method \citet{Delbo2017} of V-shape with $K \simeq 2.0~\mathrm{au^{-1}\,km^{-1}}$ and $a_c \simeq 2.71$ au, where $K$ is the slope of the V-shape in the $(a_{p},1/D)$ plane. A secondary maximum at $K \simeq 1.4~\mathrm{au^{-1}\,km^{-1}}$ and $a_c \simeq 2.69$ au (see Fig.~\ref{fig:scania_vshape_density} left plot). The latter is also highly statistically significant, namely the probability of producing, from size-independent distributions of asteroid semi-major axes, a V-shape similar to the observed one is smaller than 1 over 3,488,556 trials. However, this feature is likely an artifact caused by the presence of a group of L-type asteroids under the $K \simeq 2.0~\mathrm{au^{-1}\,km^{-1}}$ and $a_c \simeq 2.71$ au V-shape between 2.5 and 2.6 au. 
An independent selection based on \gaia DR4 objects with best class 13 recovers a closely matching solution, with $K \simeq 2.2~\mathrm{au^{-1}\,km^{-1}}$ and $a_c \simeq 2.716$ au (Fig.~\ref{fig:scania_vshape_density} right plot). This detection has also a statistical significance $>5\sigma$. The score map shows a secondary maximum at $K \simeq 4.28~\mathrm{au^{-1}\,km^{-1}}$ and $a_c \simeq 2.75$ with a statistical significance of about $2\sigma$. This could correspond to some asteroids of the Padua family being erroneously classified. 

The close agreement between the results obtained from literature L-types and from the independent \gaia DR4 spectrophotometric selection supports the interpretation of this structure as a dispersed L-type collisional population. By contrast, applying the same search to all objects in the selected dynamical region, without any spectrophotometric selection, does not reveal a statistically significant V-shape. The L-type selection is therefore essential for isolating this population from the numerous overlapping families in the region.

Overall, the comparison between the different family definitions demonstrates the complementarity of dynamical and spectrophotometric information. The HCM analysis performed in this work isolates a compact Lavrov cluster, while the catalog of \citet{Nesvorny2026} identifies the distinct Welzenbach family. At the same time, the \gaia DR4 spectrophotometric classifications independently recover the statistically significant L-type V-shape identified by \citet{Balossi2025}. The Scania--Henan region therefore provides one of the clearest examples in this work of how spectrophotometry can reveal a dispersed collisional structure that cannot be isolated from the full local population using orbital information alone.

\begin{figure}[htb!]
    \centering
    \includegraphics[width=\linewidth]{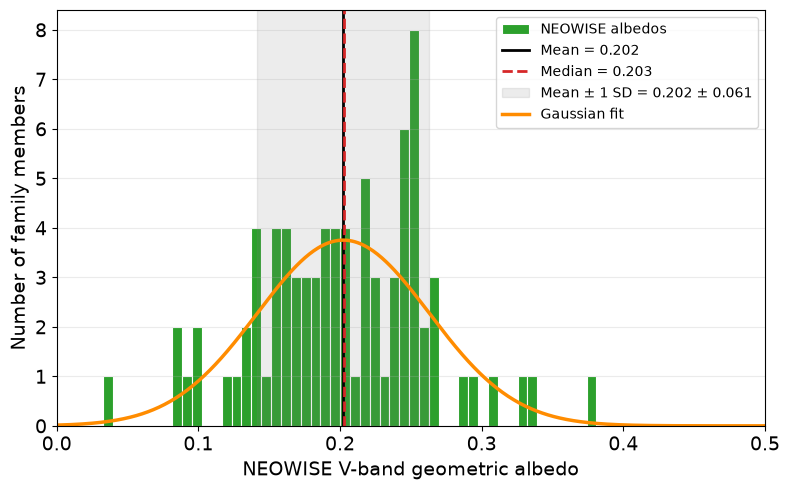}
    \caption{Histogram of the WISE/NEOWISE geometric albedoes for the members of the (460) Scania family. The orange curve represents the best-fitting Gaussian distribution used to determine the representative family albedo.}
    \label{fig:scania_neowise}
\end{figure}

The independent recovery of the dispersed L-type population by the \gaia DR4 spectrophotometric classifications motivates a new determination of its age. We therefore computed the age of the dispersed L-type population identified in this work using the same V-shape fitting procedure adopted for the other families analyzed in this paper. The diameters were derived assuming the mean WISE/NEOWISE geometric albedo of the spectrophotometrically selected members, yielding a mean geometric albedo of $p_V = 0.20 \pm 0.06$ (Fig.~\ref{fig:scania_neowise}).

\begin{figure}[htb!]
    \centering
    \includegraphics[width=\linewidth]{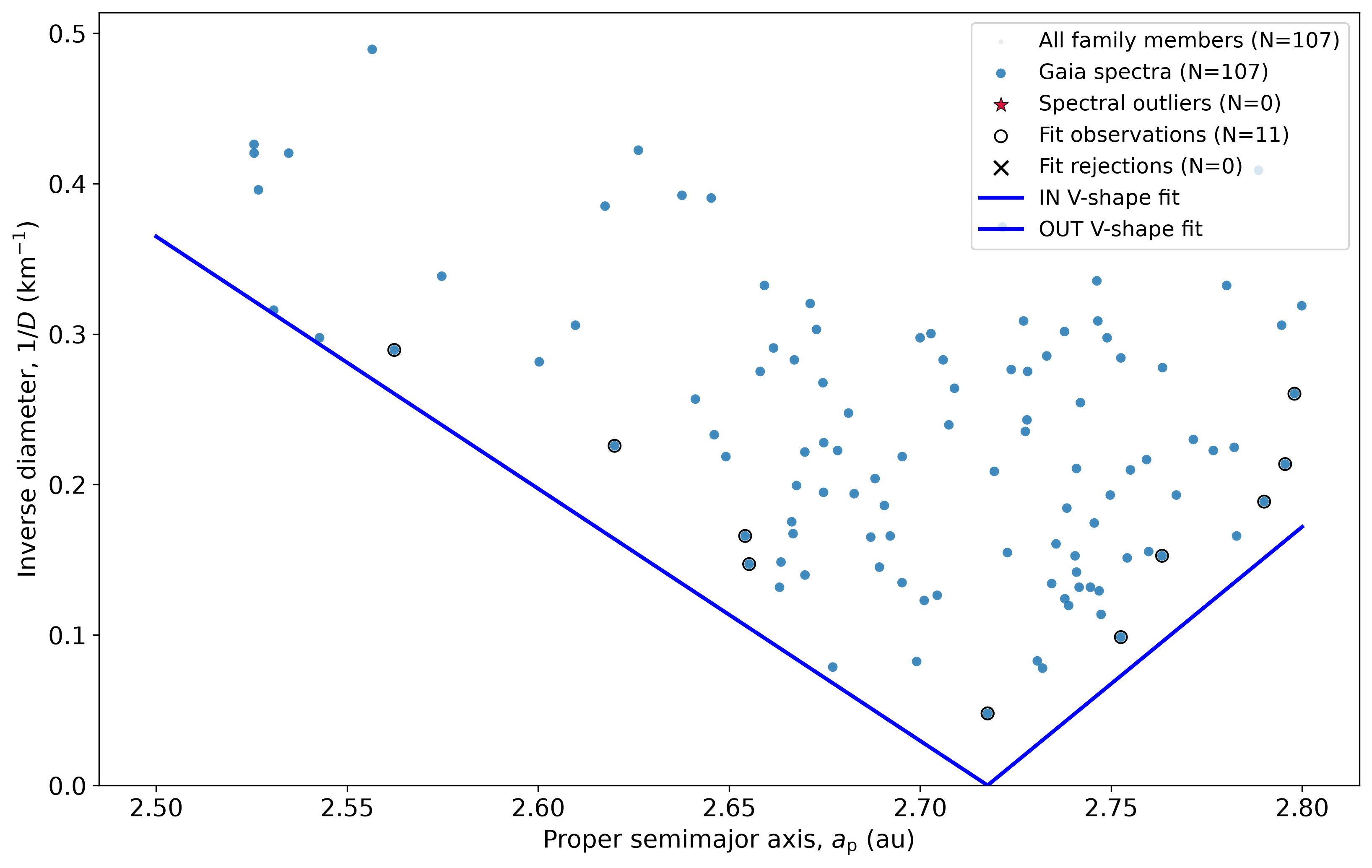}
    \caption{V-shape of the Scania family in proper semi-major axis, \(a_{\rm p}\), and inverse diameter, \(1/D\). Grey points show all family members, while blue circles identify objects with \gaia spectra. Red stars mark confident spectral outliers, defined as objects whose two most probable classes fall outside the adopted Scania-compatible class (13,5). Open black circles indicate the boundary observations retained in the iterative V-shape fit, and black crosses indicate rejected observations. The blue lines show the fitted inner and outer V-shape boundaries. Diameters were calculated using the common family albedo derived from the available WISE/NEOWISE measurements.}
    \label{fig:scania_vshape}
\end{figure}

Figure~\ref{fig:scania_vshape} shows the resulting V-shape fit. The best-fitting boundaries correspond to a combined age of $1.68 \pm 0.66$ Gyr, where the uncertainty includes both the statistical uncertainty of the fit and the calibration uncertainty associated with the Yarkovsky drift rate (Tables~\ref{tab:calibration_parameters}, \ref{tab:ages}). This value is consistent, within the uncertainties, with the age of $1.1 \pm 0.6$ Gyr estimated by \citet{Balossi2025}, while supporting the interpretation of the Scania L-type population as an old and highly dispersed collisional family. Such an age is compatible with the absence of a persistent HCM family, as long-term Yarkovsky drift and dynamical evolution can erase the compact clustering in proper-element space with a dense background, while preserving the family's V-shape and common spectral properties.

\section{Conclusions}
\label{sec:conclusions}

In this work we combined \gaia DR4 astrometry and reflectance spectra with all available ground- and space-based astrometry to recompute homogeneous orbital solutions and synthetic proper elements for four representative asteroid-family regions. We then combined the resulting dynamical information with \gaia DR4 taxonomic classifications, WISE/NEOWISE albedos, and V-shape analyses to investigate how physical information complements the traditional identification of asteroid families based on proper elements.

Our main results can be summarized as follows:

\begin{itemize}
\item We computed a homogeneous set of orbital solutions and synthetic proper elements using \gaia DR4 astrometry combined with all available observations, providing a consistent dynamical framework for the analysis of all four regions.
\item  \gaia DR4 spectrophotometry significantly improves the interpretation of asteroid families, although its role depends on the dynamical complexity of each region. For Eos, the spectra efficiently identify interlopers and produce cleaner V-shape boundaries. For Koronis, they confirm the remarkable compositional homogeneity of the family and have only a minor effect on the age determination. In the Massalia region, spectrophotometry separates overlapping collisional populations that cannot be distinguished using orbital information alone.
\item The Scania–Henan region provides the clearest demonstration of the complementarity between dynamical and physical information. While different HCM analyses recover different compact structures, the \gaia DR4 L-type classifications~\citep{DR4-DPACP-271} independently recover the dispersed population previously proposed by \citet{Balossi2025}. The statistically significant V-shape and the derived age of $1.68 \pm 0.66$ Gyr support the interpretation of this population as an old and dynamically dispersed collisional family whose compact clustering has largely disappeared.
\end{itemize}

These results demonstrate that asteroid family identification is becoming a multidimensional problem. Proper orbital elements remain the fundamental tool for identifying collisional families, but in dynamically evolved or overlapping regions they are no longer sufficient by themselves. Spectrophotometric classifications, geometric albedoes, rotational information, and V-shape analyses each provide independent constraints that together allow a more reliable reconstruction of collisional structures than any single dataset alone.

\gaia DR4 represents an important step toward this multidimensional approach. The homogeneous spectrophotometric observations obtained by a single instrument provide a level of consistency that is difficult to achieve using heterogeneous ground-based surveys, allowing physical information to be incorporated systematically into family analyses.

Looking ahead, this approach will become increasingly important as the Legacy Survey of Space and Time at the Vera C. Rubin Observatory dramatically expands the known asteroid population. The combination of \gaia’s homogeneous physical characterization with the much larger inventory of small asteroids discovered by Rubin will enable the identification of older, more dispersed, and lower-mass collisional families, leading to a more complete reconstruction of the collisional history and dynamical evolution of the main asteroid belt.

\clearpage

\begin{acknowledgements}
This work presents results from the European Space Agency (ESA) space mission {\it Gaia}. {\it Gaia} data are being processed by the {\it Gaia} Data Processing and Analysis Consortium (DPAC). Funding for the DPAC is provided by national institutions, in particular the institutions participating in the {\it Gaia} Multilateral Agreement (MLA). The {\it Gaia} mission website is \url{https://www.cosmos.esa.int/gaia}. The {\it Gaia} archive website is \url{https://archives.esac.esa.int/gaia}. The detailed list of acknowledgements for the {\it Gaia} mission and data processing can be found in \citet{DR4-DPACP-297} and at \url{https://gea.esac.esa.int/archive/documentation/GDR4/Miscellaneous/sec_acknowl}. Instructions for how to acknowledge the use of {\it Gaia} data are given at \url{https://www.cosmos.esa.int/web/gaia-users/credits}.\\
This research has made use of data and/or services provided by the International Astronomical Union's Minor Planet Center. \\
L. Liberato and P. Tanga acknowledge support by the project \gaia~Moons of the Agence Nationale de Recherche (France), grant ANR-22-CE49-0002.
\\ This research has made use of LTE's SsODNet VO service (https://ssp.imcce.fr/webservices/ssodnet/). It was supported by the Programme Nationale de Planétologie (of INSU, France), by the BQR program of Observatoire de la Côte d'Azur and Laboratoire Lagrange UMR7293/CNRS. AC acknowledges support by the Agenzia Spaziale Italiana (ASI) through contract 2025-10-HH.0 to the Italian Istituto Nazionale di Astrofisica (INAF),  and the Italian Ministry of Education, University, and Research.
\end{acknowledgements}

\bibliographystyle{aa} 
\bibliography{dpac, dr4-papers, families}

\begin{appendix}
\nolinenumbers
\label{sec:appendix}
\section{Parameters selection}
\label{sec:parameter_selection}
The following tables provide the intermediate quantities used in the identification and characterization of the four asteroid families. They summarize the adopted albedo selection, the V-shape fitting parameters, and the physical and orbital properties used in the Yarkovsky calibration, together with the resulting family ages and their uncertainties. These data are included for completeness and to enable the reproduction of the analysis presented in the main text.

The family ages are calibrated using the measured Yarkovsky drift of the near-Earth asteroid (99942) Apophis as the reference object. Apophis was selected because its nongravitational acceleration has been measured with high precision from optical and radar astrometry \citep{Farnocchia2013Apophis,PerezHernandez2022}. The reference semi-major axis drift and its uncertainty are taken from the current JPL Small-Body Database solution \footnote{\url{https://ssd.jpl.nasa.gov/tools/sbdb_lookup.html\#/?sstr=apophis}}. The adopted physical and orbital properties are listed below and were used to scale the reference drift to each family according to Eq.~(\ref{eq:uncertainties}). The adopted values are $D=0.34\pm0.04$ km, $a=0.9227\pm1.57\times10^{-9}$ au, $e=0.19144\pm1.84\times10^{-9}$. A bulk density of $2.7 \pm 0.4\ {\rm g\,cm^{-3}}$ was adopted for Apophis, consistent with values commonly assumed in previous dynamical studies, as no direct density measurement is currently available. The spin-axis obliquity $\phi=176^\circ\pm10^\circ$ comes from \citep{Pravec2014Apophis} and since Apophis is in a non-principal-axis (tumbling) rotation state, this value is an approximation to represent an almost purely retrograde orientation. The geometric albedo was adopted from thermophysical analysis~\citet{Muller2014Apophis} and the bond albedo $1-A=0.87\pm0.04$ was computed from the reported geometric albedo. The reference semi-major axis drift is ${da/dt}=(-13.31\pm0.085)\times10^{-4}$ au\,Myr$^{-1}$.

For each family, we use the proper orbital elements of the main parent body, together with their associated uncertainties. In cases where the parent body is a fragment rather than the original progenitor, we nevertheless use its proper elements provided that it lies close to the center of the V-shape, otherwise we use the median point of the V-shape. We assume a common bulk density for all members of a given taxonomic complex, following the average values reported by \citet{Carry2012}. For example, S-complex families are assigned a density of $\rho = 2.275 \pm 0.69~\mathrm{g\,cm^{-3}}$. The Bond albedo is estimated from the family mean geometric albedo $p_V$ through $A=q*p_V$, where $q$ is the phase integral and it is approximated by $q=0.290+0.684*G$ and $G=0.15$ is the slope parameter in the $IAU^{H,G}$ system~\citep{Bowell1989}.

\begin{table*}
\centering
\caption{Albedo selection for the four asteroid family regions. The table lists the family designation, the geometric albedo of the parent body, the number of objects with available WISE/NEOWISE albedo measurements within the selected region, the albedo interval adopted to remove interlopers, and the resulting mean geometric albedo and its standard deviation used for the family age determination.}
\label{tab:mean_albedo}
\begin{tabular}{llrll}
\hline
Family &
Mean albedo &
$\#$ of objects &
Interval &
Albedo \\
&
of the family &
in WISE dataset &
used &
of the parent body\\
\hline
$(221)$ Eos &
0.162 $\pm$ 0.037 &
$2\,813$ &
[0.10, 0.30] &
0.168 $\pm$ 0.011 \\
$(158)$ Koronis &
0.233 $\pm$ 0.065 &
$1\,287$ &
[0.00, 0.50] &
0.271 $\pm$ 0.029 \\
$(20)$ Massalia &
0.241 $\pm$ 0.064 &
228 &
[0.08, 0.40] &
0.241 $\pm$ 0.018 \\
$(460)$ Scania &
0.202 $\pm$ 0.061 &
82 &
[0.00, 0.50] &
Not available \\
\hline
\end{tabular}
\end{table*}

\begin{table*}
\centering
\caption{V-shape fitting parameters for the four asteroid families. For each family, the table reports the $(a_p,1/D)$ fitting region, the fitted slopes of the inner (IN) and outer (OUT) boundaries, and the corresponding inverse slopes and their formal uncertainties.}
\label{tab:slopes}
\begin{tabular}{llllll}
\hline
Family &
Fit &
Inner Slope &
Outer Slope &
Inner inverse slope &
Outer inverse slope \\
&
region &
(IN) &
(OUT) &
(IN) &
(OUT) \\
\hline
$(221)$ Eos &
\begin{tabular}{@{}r@{\;}c@{\;}c@{\;}l@{}}
$a_p\;(\mathrm{au})$ & = & $[2.96,\,3.15]$ \\
$1/D_{inner}\;(1/km)$        & = & $[0.00,\,0.20]$ \\
$1/D_{outer}\;(1/km)$        & = & $[0.00,\,0.35]$ 
\end{tabular} &
-2.527 $\pm$ 0.229  &
1.736 $\pm$ 0.112 &
-0.396 $\pm$ 0.036 &
0.576 $\pm$ 0.039\\
$(158)$ Koronis &
\begin{tabular}{@{}r@{\;}c@{\;}c@{\;}l@{}}
$a_p\;(\mathrm{au})$ & = & $[2.82,\,2.96]$ \\
$1/D_{inner}\;(1/km)$        & = & $[0.00,\,0.13]$ \\
$1/D_{outer}\;(1/km)$        & = & $[0.00,\,0.20]$ 
\end{tabular} &
-1.862 $\pm$ 0.283  &
1.851 $\pm$ 0.261 &
-0.537 $\pm$ 0.082 &
0.540 $\pm$ 0.076\\
$(20)$ Massalia &
\begin{tabular}{@{}r@{\;}c@{\;}c@{\;}l@{}}
$a_p\;(\mathrm{au})$ & = & $[2.34,\,2.48]$ \\
$1/D_{inner}\;(1/km)$        & = & $[0.00,\,1.50]$ \\
$1/D_{outer}\;(1/km)$        & = & $[0.00,\,1.50]$ 
\end{tabular} &
-15.807 $\pm$ 0.678  &
15.808 $\pm$ 0.693 &
-0.064 $\pm$ 0.003 &
0.063 $\pm$ 0.003\\
$(460)$ Scania &
\begin{tabular}{@{}r@{\;}c@{\;}c@{\;}l@{}}
$a_p\;(\mathrm{au})$ & = & $[2.50,\,2.80]$ \\
$1/D_{inner}\;(1/km)$        & = & $[0.00,\,0.30]$ \\
$1/D_{outer}\;(1/km)$        & = & $[0.00,\,0.30]$ 
\end{tabular} &
-1.676 $\pm$ 0.252  &
2.086 $\pm$ 0.314 &
-0.597 $\pm$ 0.089 &
0.479 $\pm$ 0.072\\
\hline
\end{tabular}
\end{table*}

\begin{table*}
\centering
\caption{Representative physical and orbital parameters adopted for the Yarkovsky calibration. For each family, the table lists the adopted semi-major axis, eccentricity, bulk density, Bond albedo, and their associated uncertainties used to scale the reference Yarkovsky drift of (99942) Apophis.}
\label{tab:calibration_parameters}
\begin{tabular}{lllllll}
\hline
Family &
Semi-major axis &
Eccentricity &
Bulk density &
Bond albedo \\
&
au  &
 &
${\rm g\,cm^{-3}}$ &
 \\
\hline
$(221)$ Eos &
$3.0126249 \pm 1.32e^{-4}$ &
$0.0725451 \pm 1.50e^{-3}$ &
$2.275 \pm 0.69$ &
$0.94 \pm 0.01$ \\
$(158)$ Koronis &
$2.8687796 \pm 0.02e^{-5}$ &
$0.0452351 \pm 1.69e^{-5}$ &
$2.275 \pm 0.69$ &
$0.91 \pm 0.03$ \\
$(20)$ Massalia &
$2.4086379 \pm 6.16e^{-6}$ &
$0.1618320 \pm 7.47e^{-5}$ &
$2.275 \pm 0.69$ &
$0.91 \pm 0.02$ \\
$(460)$ Scania &
$2.7176573 \pm 0.03e^{-6}$ &
$0.0661889 \pm 8.56e^{-4}$ &
$2.275 \pm 0.69$ &
$0.92 \pm 0.02$ \\
\hline
\end{tabular}
\end{table*}

\begin{table*}
\centering
\caption{Yarkovsky calibration results and family age determination. The table lists the calibrated maximum semi-major axis drift, the derived family age, and the separate contributions of the V-shape fit and the Yarkovsky calibration to the total age uncertainty.}
\label{tab:ages}
\begin{tabular}{llrrrr}
\hline
Family &
Side &
Calibrated semi-major axis &
Derived family age &
Fit &
Calibration \\
&
Inner / Outer &
au/Myr  &
Myr &
uncertainty (Myr) &
uncertainty (Myr) \\
\hline
$(221)$ Eos &
Inner &
$-3.1058032 e^{-4} \pm 1.12e^{-4}$ &
$1274 \pm 474$ &
$115$ &
$460$ \\
$(221)$ Eos &
Outer &
$3.1058032 e^{-4} \pm 1.12e^{-4}$ &
$1855 \pm 681$ &
$127$ &
$669$ \\
$(158)$ Koronis &
Inner &
$-3.0780202 e^{-4} \pm 1.11e^{-4}$ &
$1745 \pm 685$ &
$265$ &
$631$ \\
$(158)$ Koronis &
Outer &
$3.0780202 e^{-4} \pm 1.11e^{-4}$ &
$1755 \pm 681$ &
$265$ &
$635$ \\
$(20)$ Massalia &
Inner &
$-3.4305704 e^{-4} \pm 1.24e^{-4}$ &
$184 \pm 67$ &
$8$ &
$67$ \\
$(20)$ Massalia &
Outer &
$3.4305704 e^{-4} \pm 1.24e^{-4}$ &
$184 \pm 67$ &
$8$ &
$67$ \\
$(460)$ Scania &
Inner &
$-3.2119116 e^{-4} \pm 1.16e^{-4}$ &
$1858 \pm 727$ &
$279$ &
$672$ \\
$(460)$ Scania &
Outer &
$3.2119116 e^{-4} \pm 1.16e^{-4}$ &
$1492 \pm 585$ &
$225$ &
$540$ \\
\hline
\end{tabular}
\end{table*}

\section{Data tables for proper elements and asteroid families in \gaia DR4} 
\label{A:tables}
Associated with this article, a table containing the newly computed proper elements and the corresponding asteroid family memberships is available in the \gaia archive. The table, named {\tt gaiadr4.asteroid\_family\_proper\_elements}, includes all computed solutions, without applying additional filtering. The Lyapunov exponent is stored as an integer in the archive. In a small number of cases, the computed proper eccentricity exceeds unity ($e_p > 1$). These solutions have been retained in the table for completeness, although they should not be interpreted as physically meaningful proper elements.
\end{appendix}

\end{document}